\documentclass[a4paper,11pt,twoside]{article}
\usepackage[pdftex,hypertexnames=false,colorlinks,bookmarksnumbered,bookmarksopen,citecolor=red,urlcolor=red]{hyperref}
\usepackage{graphicx}\usepackage{a4wide}
\usepackage{amssymb,amsmath,amsthm}
\usepackage{siunitx}
\usepackage{subfigure,color,colordvi,graphicx,xcolor}
\usepackage[only,llbracket,rrbracket,interleave]{stmaryrd}
\SetSymbolFont{stmry}{bold}{U}{stmry}{m}{n}
\usepackage{enumitem}
\usepackage{sidecap, caption}
\usepackage{multirow}

\usepackage{booktabs,mathrsfs}
\newenvironment{keywords}{\begin{quote}\emph{\textbf{Keywords:}}}{\end{quote}}

\RequirePackage{algorithm}[0.1] %Following SIAM cls
\usepackage{algorithmic} %Algorithm style, could alternatively use algpseudocode 

\usepackage[sort&compress]{natbib}

\newcommand{\bm}[1]{\text{\boldmath $#1$\unboldmath}}

\newcommand{\vect}[1]{\mathbf{#1}}
\newcommand{\mat}[1]{\mathbf{#1}}

\newcommand{\Div}{{\bm{\nabla}{\cdot}}}
\newcommand{\grad}{\bm{\nabla}}

\newcommand{\bn}{\bm{n}}
\newcommand{\bx}{\bm{x}}
\newcommand{\bd}{\bm{d}}
\newcommand{\bdObs}{\bm{d}_{\mathrm{obs}}}
\newcommand{\bq}{\bm{q}}
\newcommand{\bw}{\bm{w}}
\newcommand{\bqEl}{\bq_e}

\newcommand{\RR}{\mathbb{R}}
\newcommand{\CC}{\mathbb{C}}

\newcommand{\bA}{\bm{A}}
\newcommand{\bC}{\bm{C}}
\newcommand{\bH}{\bm{H}}
\newcommand{\bD}{\bm{D}}
\newcommand{\Insd}{\mat{I}_{\nsd}}

\newcommand{\uinf}{u_\infty}
\newcommand{\ut}{u^\text{tot}}
\newcommand{\ui}{u^\text{inc}}
\newcommand{\us}{u}
\newcommand{\usEl}{\us_e}
\newcommand{\usS}{u^\star}
\newcommand{\usSEl}{u^\star_e}
\newcommand{\vS}{v^\star}

\newcommand{\OmegaPhys}{\Omega_\text{phys}}
\newcommand{\OmegaPML}{\Omega_\text{PML}}
\newcommand{\Scat}{\mathcal{S}}

\newcommand{\RPhys}{R_\text{phys}}
\newcommand{\RPML}{R_\text{PML}}
\newcommand{\dPML}{d_\text{PML}}

\newcommand{\sRCS}{\sigma_\text{RCS}}

\newcommand{\nsd}{\texttt{n}_{\texttt{sd}}}
\newcommand{\nen}{\texttt{n}_{\texttt{en}}}
\newcommand{\nfn}{\texttt{n}_{\texttt{fn}}}

\newcommand{\numel}{\texttt{n}_{\texttt{el}}}
\newcommand{\nRCS}{\texttt{n}_{\texttt{RCS}}}
\newcommand{\nDOF}{\texttt{n}_{\texttt{DOF}}}

\newcommand{\ipD}[3][]{\left( #2 , #3 \right)_{#1}}
\newcommand{\ipS}[3][]{\left\langle #2 , #3 \right\rangle_{#1}}

\newcommand{\hu}{\hat{u}}
\newcommand{\hv}{\hat{v}}

\newcommand{\brk}[1]{\llbracket #1 \rrbracket}

\newcommand{\eltwo}{\mathcal{L}_2}
\newcommand{\Vh}{\mathcal{V}^h}
\newcommand{\VhHat}{\mathcal{\widehat{V}}^h}
\newcommand{\VhS}{\mathcal{V}^h_{\star}}

\newcommand{\Poly}{\mathcal{P}}

\newcommand{\OmegaT}{\widetilde{\Omega}}
\newcommand{\GammaT}{\widetilde{\Gamma}}
\newcommand{\LambdaT}{\widetilde{\Lambda}}

\newcommand{\chord}{\ell_c}

\newcommand{\bxi}{\bm{\xi}}
\newcommand{\bEta}{\bm{\eta}}
\newcommand{\blambda}{\bm{\lambda}}
\newcommand{\bphi}{\bm{\varphi}}
\newcommand{\bpsi}{\bm{\psi}}
\newcommand{\bPsi}{\bm{\Psi}}

\newcommand{\Nhat}{\widehat{N}}
\newcommand{\NhatPar}{\widehat{N}^{\mathrm{par}}}
\newcommand{\Nphy}{N^{\mathrm{phy}}}

\newcommand{\vecU}{\vect{u}}
\newcommand{\vecQ}{\vect{q}}
\newcommand{\vecHU}{\vect{\hat{u}}}

\newcommand{\matA}[2]{\mat{A}_{#1#2}}
\newcommand{\vecF}[1]{\vect{f}_{#1}}
\newcommand{\matHK}{\mat{\widehat{K}}}
\newcommand{\vecHF}{\vect{\hat{f}}}

\DeclareSymbolFont{txgreek}{OML}{txmi}{m}{it}
\DeclareMathSymbol{\varlambda}{\mathord}{txgreek}{"15}

\graphicspath{{figs/}}

\usepackage{hyphenat}
\usepackage{fancyhdr}

\begin{document}
%__________________________________________________________________________________
\title{High-order HDG--NEFEM for Helmholtz scattering}
\author{\normalsize Mahgol Farazmand\textsuperscript{1,2} , \, Agustina Felipe\textsuperscript{2,3} , \, Matteo Giacomini\textsuperscript{2,3,*} , \, and \, Ruben Sevilla\textsuperscript{1}}
\date{}
\maketitle
\renewcommand{\thefootnote}{\arabic{footnote}}
\footnotetext[1]{Zienkiewicz Centre for Computational Engineering, Swansea University, Swansea, Wales, UK}
\footnotetext[2]{Laboratori de C\`alcul Num\`eric (LaC\`aN), ETS de Ingenier\'ia de Caminos, Canales y Puertos, Universitat Polit\`ecnica de Catalunya--BarcelonaTech (UPC), Barcelona, Spain}
\footnotetext[3]{Centre Internacional de M\`etodes Num\`erics en Enginyeria (CIMNE),  Barcelona, Spain\\
$^*$ Corresponding author: Matteo Giacomini, \textit{E-mail:} \texttt{matteo.giacomini@upc.edu}}

\begin{abstract}
This manuscript presents a high-order hybridisable discontinuous Galerkin (HDG) formulation combined with the NURBS-enhanced finite element method (NEFEM) for the solution of two-dimensional Helmholtz scattering problems.
The NEFEM paradigm retains the exact NURBS representation of the scatterer boundary, eliminating the geometric error introduced by conventional isoparametric approximations. 
Within the computational domain, HDG provides a high-order accurate, non-uniform degree approximation while maintaining the flexibility of polynomial basis functions.
The resulting HDG--NEFEM strategy allows the element size to be selected exclusively according to the physical regime under analysis, while the superconvergence property of HDG is exploited to devise a degree-adaptive procedure on a fixed computational mesh.
Numerical studies demonstrate the robustness of the proposed formulation with respect to the selection of the perfectly matched layer parameters, whereas the choice of the HDG stabilisation parameter is shown to have an influence on the accuracy of the radar cross-section approximation.
Applications involving a circular scatterer, an RAE2822 aerofoil, and a complex satellite profile illustrate the ability of the HDG--NEFEM methodology to decouple the resolution requirements of the physical fields from the complexity of the scatterer representation, while preserving its exact geometry throughout the simulation.
\end{abstract}

\begin{keywords}
wave propagation, Helmholtz, high-order, HDG, NEFEM, degree adaptivity
\end{keywords}

%%%%%%%%%%%%%%%%%%%%%%%%%%%%%%%%%%%%%%%%%%%%%%%%%%%%%%%%%%%%%%%%%%%%%%%%%%
\section{Introduction}\label{sc:intro}
%%%%%%%%%%%%%%%%%%%%%%%%%%%%%%%%%%%%%%%%%%%%%%%%%%%%%%%%%%%%%%%%%%%%%%%%%%

The simulation of wave propagation problems is known to be particularly sensitive to the numerical error introduced by discretisation methods, where small errors can accumulate over many wavelengths and alter the phase of the computed field~\cite{Spence-GS-26}.
Phase accuracy is especially important in scattering problems because the far-field response depends on the interference of contributions from different parts of the scatterer.
Nonetheless, the role of the error due to the discretisation of the geometry of the scatterer itself has often been overlooked in the literature.

High-fidelity and adaptive approximations play a crucial role in this context.
On the one hand, a posteriori and goal-oriented error estimates~\cite{Sarrate-SPP-99,Diez-SD-09,Diez-SPD-11b} have been developed to assess error in the wavenumber introduced by classical low-order finite element methods and drive mesh adaptation~\cite{Diez-SPD-11}.
On the other hand, high-order and degree-adaptive procedures have received increasing attention, owing to their ability to reduce numerical dispersion and improve the accuracy for a given number of degrees of freedom~\cite{Giorgiani-GMFH-13}.
In this context, discontinuous Galerkin (DG) methods are particularly attractive because they combine high-order approximations with the flexibility of unstructured meshes~\cite{Karniadakis-CKS-00,Hesthaven-HW-02,Cangiani-CDGH-17,Antonietti-ABM-22}.
In particular, the employed discretisation spaces allow the polynomial degree to vary locally, while numerical fluxes couple neighbouring elements and impose boundary conditions.

Among DG approaches, the hybridisable discontinuous Galerkin (HDG) method~\cite{cockburn2004characterization,Jay-CGL:09} and closely-related hybrid strategies~\cite{Egger-ES-09,Chung-CCF-14,Ern-DPE-15} introduce a hybrid variable on the mesh faces and eliminate all elemental unknowns by means of a static condensation procedure, significantly reducing the number of globally-coupled degrees of freedom~\cite{Cockburn-16}.
Coupling only the degrees of freedom defined on the mesh faces is particularly attractive in the frequency domain, where the discretisation leads to large complex-valued linear systems~\cite{Cockburn-CNP-16-chapter,Peraire-FCTNP-18}.
For the Helmholtz equation, several HDG formulations have been proposed in the literature, including HDG with degree adaptivity~\cite{Giorgiani-GFH-13}, HDG with locally-enriched approximation spaces using phases derived from geometrical optics~\cite{Nguyen-NPRC-15}, HDG with characteristic variables as hybrid unknowns~\cite{ChaumontFrelet-MC-23,Chaumont-Frelet-PGCM-25}, and closely-related hybrid high-order (HHO) discretisations on polygonal meshes~\cite{Singh-SCJ-27}. 

The indefinite character of the Helmholtz operator complicates the stability and error analysis of the above mentioned HDG discretisations, while numerical dispersion can cause phase errors to accumulate over many wavelengths.
Early analyses established stability and convergence estimates and quantified how the error depends on the wavenumber, mesh size, and polynomial degree~\cite{Monk-GM-11,Lu-CLX-13,Cui-CZ-14}.
More recently, pre-asymptotic error estimates for large wavenumbers~\cite{Zhu-ZW-24} and a posteriori error indicators based on local residual-minimising postprocessing~\cite{Vega-CRV-25} have been proposed.
The choice of stabilisation also affects the discrete approximation of the wavenumber, as shown by the dispersion analyses in~\cite{Jay-GLOP-15,Jay-GSV-18}.
Following the work on HDG stabilisation inspired by Riemann solvers~\cite{JVP_HDG-VGSH:20}, the recent work~\cite{Barucq-BRT-23} proposes to solve a local Riemann problem to derive an upwind stabilisation parameter informed by the wave speeds of the system.

Whilst in some regimes geometric error can be smaller than pollution error~\cite{ChaumontFrelet-CS-26} and mesh resolution is to be selected according to the physics of the problem under analysis, in other applications an accurate description of the boundary of the scatterer is paramount to achieve physically-meaningful results~\cite{RS-SFH-11}.
When polynomial approximations of the geometry are introduced, small geometric features can yield local mesh refinement even where the scattered field is already adequately resolved.
Refinement can be avoided by performing a geometric de-featuring, but the features to be removed depend upon the frequency and it is not a trivial task to decide which features are influential and which features can be removed without altering the solution.
Superparametric approximations allow to reduce the geometric error by using a higher polynomial degree for the geometry~\cite{Giorgiani-GFH-13} but the resulting approximation can still limit the accuracy attainable by increasing the degree of the field approximation~\cite{MG-GS-19}.

The NURBS-enhanced finite element method (NEFEM)~\cite{RS-SFH-08,RS-SFH-11,RS-SFH-11-review,Sevilla-PSSE-26} separates the representation of the geometry from the approximation of the physical fields.
It retains the exact CAD boundary through its non-uniform rational B-spline (NURBS) parametrisation --which supplies the boundary coordinates, normals and quadrature measures--, while approximating the elemental fields using polynomial functions in the physical coordinates.

This work develops a high-order HDG--NEFEM method for two-dimensional exterior Helmholtz scattering by sound-soft and sound-hard obstacles.
The proposed method combines: (i) the exact boundary description of the geometry of the scatterer provided by NURBS; (ii) the flexible approximation of the solution and its flux inside the domain using standard high-order polynomial functions; (iii) the reduced number of degrees of freedom of HDG with respect to DG approximations, owing to static condensation; (iv) the seamless integration of numerical stabilisation and PML in the HDG formulation; and (v) the degree-adaptive procedure to achieve user-required accuracy on a fixed mesh.
The resulting methodology thus allows to decouple the needs arising from the physics of the problem from the specific geometry of the scatterer.
This leads to a mesh generation step in which geometric de-featuring is not needed and the selection of the mesh size is only influenced by the regime under analysis (i.e., the wavelength) and not by the local features of the geometry.
Moreover, the mesh is fixed throughout the simulation and target accuracy is achieved by adapting the local degree of approximation, resulting in a high-fidelity description of the scattered field without remeshing.

These contributions are rooted on two sets of works.
On the one hand, NEFEM mesh generation techniques allow element faces to span multiple CAD entities, circumventing the need for refinement solely to accommodate short curves or small surface patches~\cite{RS-SRH-16,Zou-ZLSHM-24-surf,Zou-ZLSHM-24-vol}.
On the other hand, the works on DG--NEFEM for Euler and Maxwell equations~\cite{RS-SFH-08-Euler,RS-DSM-18} and HDG--NEFEM for Stokes and linear elasticity~\cite{RS-SH-18,RS-19-elast} form the basis for the flexible functional approximation and the corresponding degree-adaptive procedure.
Finally, the possibility of decoupling geometric resolution from functional resolution embedding NURBS in non-conforming Cartesian grids has been explored in~\cite{Marco-MSZRT-15,Navarro-NSNR-21,Piccardo-PGH-24}, leading to unfitted methods with exact geometry description and integration performed using NEFEM.

The remainder of this manuscript is organised as follows.
Section~\ref{sc:equations} introduces the scattering problem, the perfectly matched layer (PML) truncation, and the definition of the radar cross-section (RCS).
Starting from the HDG formulation for the Helmholtz equation, Section~\ref{sc:HDG} describes the HDG--NEFEM framework, the isoparametric and NEFEM discretisations, the HDG postprocessing, and the resulting degree-adaptive procedure.
Section~\ref{sc:studies} presents numerical studies on the effects of the HDG stabilisation and PML parameters on the accuracy and robustness of the approximation.
Numerical experiments involving a circular scatterer, an RAE2822 aerofoil, and a satellite profile are discussed in Section~\ref{sc:isoNEFEM}, whereas Section~\ref{sc:conclusion} summarises the conclusions of the study.

%%%%%%%%%%%%%%%%%%%%%%%%%%%%%%%%%%%%%%%%%%%%%%%%%%%%%%%%%%%%%%%%%%%%%%%%%%
\section{Governing equations}\label{sc:equations}
%%%%%%%%%%%%%%%%%%%%%%%%%%%%%%%%%%%%%%%%%%%%%%%%%%%%%%%%%%%%%%%%%%%%%%%%%%

This section presents the Helmholtz equation as the frequency-domain formulation of time-harmonic wave propagation and considers its application to exterior scattering problems.
The governing equation and associated boundary conditions are first introduced. 
This is followed by the scattered field formulation and the treatment of the unbounded domains through a perfectly matched layer (PML) supplemented by an absorbing boundary condition.
Finally, the quantity of interest, namely, the radar cross section (RCS), is introduced.

%%%%%%%%%%%%%%%%%%%%%%%%%%%%%%%%%%%%%%%%%%%%%%%%%%%%%%%%%%%%%%%%%%%%%%%%%%
\subsection{Helmholtz equation}\label{sc:helmhotz}
%%%%%%%%%%%%%%%%%%%%%%%%%%%%%%%%%%%%%%%%%%%%%%%%%%%%%%%%%%%%%%%%%%%%%%%%%%

Exterior scattering problems describe the interaction of an incident wave with a bounded scatterer or obstacle~\cite{TafloveBook:95}. Let it be denoted by $\Scat\subset\RR^{\nsd}$, where $\nsd$ is the number of spatial dimensions. Assuming no external source term and homogeneous boundary conditions, the Helmholtz scattering problem can be written as
\begin{equation}\label{eq:helmholtzStrong}
	\left\{\!\begin{aligned}
		-\Div (\bA \grad \ut)  - \beta \kappa^2 \ut  	&= 0    	&&  \text{in $\RR^{\nsd} \setminus \Scat$},  \\
		\alpha \ut + (1-\alpha)  \bA \nabla \ut \cdot \bn                            		&= 0  		&&  \text{on $\partial \Scat$},
	\end{aligned}\right.\\
\end{equation}
where $\ut(\bx)$ is a complex-valued function representing the spatial amplitude of the total time-harmonic wave field, $\bA\in\CC^{\nsd\times\nsd}$ is a coefficient matrix, $\beta \in \CC$ is a scalar coefficient, $\kappa \in \RR^+$ is the wave number, and $\bn$ denotes the outward unit normal to the boundary. 
In a homogeneous medium with wave speed $c$, the wavenumber is related to the angular frequency $\omega$ through $\kappa=\omega/c$.
On the scatterer boundary $\partial\Scat$, $\alpha=0$ and $\alpha=1$ describe a sound-hard and sound-soft scatterer, respectively.

%%%%%%%%%%%%%%%%%%%%%%%%%%%%%%%%%%%%%%%%%%%%%%%%%%%%%%%%%%%%%%%%%%%%%%%%%%
\subsection{Scattered field formulation and domain truncation}\label{sc:scattering}
%%%%%%%%%%%%%%%%%%%%%%%%%%%%%%%%%%%%%%%%%%%%%%%%%%%%%%%%%%%%%%%%%%%%%%%%%%

The total field can be decomposed into the prescribed incident field, $\ui$, and the unknown scattered field, $\us$, according to $\ut = \ui + \us$. The incident field represents the wave in the absence of the scatterer and is assumed to be known. In the homogeneous exterior medium, it satisfies the Helmholtz equation, while the scattered field accounts for the perturbation induced by the presence of the obstacle.

For numerical computations, the unbounded domain, $\RR^{\nsd} \setminus \bar{\Scat}$ is truncated by introducing a bounded physical domain. A spherical (circular, in 2D) truncation is considered, leading to the physical domain $\OmegaPhys = \{ \bx \in \RR^{\nsd} : \| \bx \|_2 < \RPhys \} \setminus \bar{\Scat}$, where $\RPhys$ denotes the radius of the artificial outer boundary. Its value is selected sufficiently far from the scatterer, relative to the wavelength of the incident field, to ensure that the truncation does not adversely affect the computed scattering response.

\begin{figure}[!htb]
	\centering
	\includegraphics[width=0.5\textwidth]{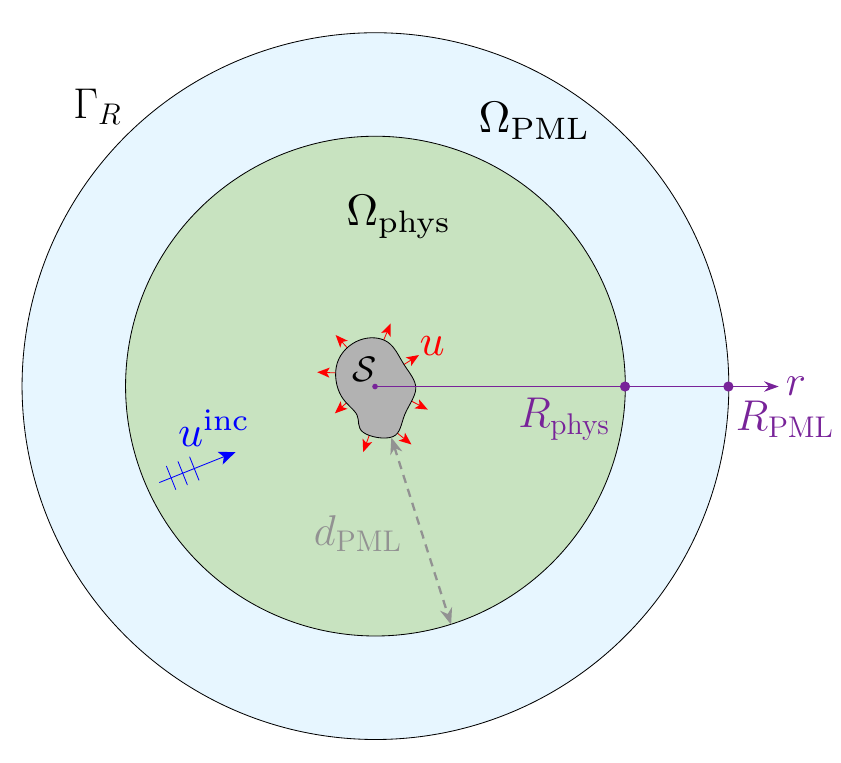}	
	\caption{Sketch of an exterior scattering problem on an artificially truncated domain with a PML.}
	\label{fig:scattering}
\end{figure}

The artificial outer boundary can be treated using an absorbing boundary condition or, alternatively, surrounded by a perfectly matched layer (PML)~\cite{berenger1994perfectly}. In this work, a PML layer is considered and finalised with a first-order absorbing boundary condition to minimise the non-physical reflections on the artificial boundary. The physical domain is therefore extended by an annular PML defined as $\OmegaPML = \{ \bx \in \RR^{\nsd} : \RPhys < \| \bx \|_2 < \RPML \}$. The resulting computational domain is $\Omega = \{ \bx \in \RR^{\nsd} : \| \bx \|_2 < \RPML \} \setminus \bar{\Scat}$, with the external boundary defined as $\Gamma_R = \{ \bx \in \partial\Omega  : \| \bx \|_2 = \RPML \}$. Moreover, the minimum distance from the scatterer to the PML is given by
\begin{equation}\label{eq:dPML}
\dPML = \RPhys - \max_{\bx \in \partial\Scat} \| \bx \|_2.
\end{equation}
Figure~\ref{fig:scattering} shows a typical setup of an exterior scattering problem.

Introducing the decomposition of the total field in equation~\eqref{eq:helmholtzStrong}, leads to the following problem for the unknown scattered field
\begin{equation}\label{eq:helmholtzStrongScattered}
	\left\{\!\begin{aligned}
		-\Div (\bA \grad \us)  - \beta \kappa^2 \us  	&= 0    					&&  \text{in $\Omega$},  \\
		\alpha \us + (1 - \alpha) \bA \nabla \us \cdot \bn                              		&= -\alpha \ui  -(1-\alpha) \bA\nabla \ui \cdot \bn					&&  \text{on $\partial \Scat$}, \\
		\bA \nabla \us \cdot \bn -i\kappa \beta \us 		&= 0    					&&  \text{on $\Gamma_R$}.
	\end{aligned}\right.\\
\end{equation}
The Robin boundary condition on $\Gamma_R$ corresponds to a first-order approximation of the Sommerfeld radiation condition, which applies to the scattered field, not as a physical boundary condition on the total field.

In two dimensions, see, e.g.~\cite{Li-LW-25}, the coefficient matrix $\bA$ and the parameter $\beta$ are defined in polar coordinates as
\begin{equation}\label{eq:PML_A}
	\bA(r,\theta) =
	\begin{cases}
		\Insd 			& 	\text{if $r < \RPhys$} , \\
		\bH \bD \bH^\top 	& 	\text{otherwise} ,
	\end{cases} 
	\qquad
	\beta(r) = 
	\begin{cases}
		1					& 	\text{if $r < \RPhys$} , \\
		s_r(r) s_\theta(r) 	& 	\text{otherwise} ,
	\end{cases} 	
\end{equation}
where $r=\| \bx \|_2$, $\Insd$ is the identity matrix,
\begin{equation}\label{eq:PML_H}
	\bH(\theta) = \begin{bmatrix}
		\cos\theta & -\sin\theta\\
		\sin\theta & \cos\theta
	\end{bmatrix}
\end{equation}
is a rotation matrix, and the diagonal stretching matrix is given by
\begin{equation}\label{eq:PML_D}
	\bD(r) = \begin{bmatrix}
		\dfrac{s_\theta(r)}{s_r(r)} & 0 \\
		0 & \dfrac{s_r(r)}{s_\theta(r)}
	\end{bmatrix}.
\end{equation}
The diagonal terms of $\bD$ and the coefficient $\beta$ are defined in terms of the functions $s_r(r)=d\tilde{r}/dr$ and $s_\theta(r)=\tilde{r}/r$, based on the complex stretched coordinate
\begin{equation} \label{eq:stretchingCoord}
	\tilde{r}(r) = r+\frac{i}{\kappa} \int_{\RPhys}^r \sigma_\text{PML}(s) ds ,
\end{equation}
with
\begin{equation} \label{eq:sigmaPML}
	\sigma_\text{PML}(r)= \sigma_0 \left( \dfrac{r-\RPhys}{\RPML-\RPhys} \right)^m.
\end{equation}
In the above expression, $\sigma_0 \in \RR^+$ and $m \in \mathbb{Z}^+$ are numerical parameters that define the maximum absorption and the polynomial profile of $\sigma_\text{PML}$, respectively. These parameters are selected to ensure the absorption of the waves entering into the PML and numerical studies are presented in Section~\ref{sc:PML} to illustrate their effect.

The scattering response is quantified in terms of the radar cross-section (RCS), which characterises the strength of the field scattered by the obstacle in a given observation direction~\cite{peterson2001computational}. For a two-dimensional problem, the RCS is defined in terms of the far-field amplitude of the scattered field as
\begin{equation} \label{eq:RCS}
	\sRCS(\phi)= \lim_{r \rightarrow \infty} 2 \pi r \frac{|\us(r,\phi)|^2}{|\ui|^2} ,
\end{equation}
$\phi$ being the observation angle.

%%%%%%%%%%%%%%%%%%%%%%%%%%%%%%%%%%%%%%%%%%%%%%%%%%%%%%%%%%%%%%%%%%%%%%%%%%
\section{HDG--NEFEM formulation}\label{sc:HDG}
%%%%%%%%%%%%%%%%%%%%%%%%%%%%%%%%%%%%%%%%%%%%%%%%%%%%%%%%%%%%%%%%%%%%%%%%%%

The computational domain $\Omega$ is partitioned into a set of $\numel$ non-overlapping mesh elements $\Omega_e, \ e=1,\ldots,\numel$ such that
\begin{equation}\label{eq:brokenDom}
    \overline{\Omega} = \bigcup_{e=1}^{\numel} \overline{\Omega}_e ,
    \qquad
    \Omega_i \cap \Omega_j = \emptyset
    \quad \text{for } i \neq j ,
\end{equation}
with the \emph{internal mesh skeleton} defined as
\begin{equation}\label{eq:skeleton}
\Gamma := \left[\bigcup_{e=1}^{\numel} \partial\Omega_e\right]
\setminus
\left(\partial\Scat \cup \Gamma_R \right) .
\end{equation}

The HDG formulation of the Helmholtz equation for the scattered field is obtained by:
\begin{itemize}
\item introducing the mixed variable $\bq = -\bA \grad \us$ to derive a mixed formulation of problem~\eqref{eq:helmholtzStrongScattered};
\item constructing its discontinuous Galerkin approximation element-by-element on $\Omega_e, \ e=1,\ldots,\numel$; 
\item introducing a hybrid variable $\hu$ representing the trace of $u$ on the mesh faces to perform a hybridisation procedure and eliminate all elemental unknowns;
\item weakly enforcing continuity of the solution and the normal fluxes across the mesh skeleton $\Gamma$ to derive the system for the globally-coupled unknowns of the problem.
\end{itemize}
In particular, let the pair $(\usEl,\bqEl)$ be the elemental scattered field and its flux defined in the element $\Omega_e, \ e=1,\ldots,\numel$. Moreover, denote by $\hu$ the face-based approximation of the scattered field.
The problem can be rewritten element-by-element as 
\begin{subequations}\label{eq:mixedStrong}
\begin{equation}\label{eq:mixedStrongElem}
\left\{
\begin{aligned}
\Div \bqEl - \beta \kappa^2 \usEl &= 0 && \text{in } \Omega_e,\ e=1,\ldots,\numel,\\
\bA^{-1} \bqEl + \grad \usEl &= \bm{0} && \text{in } \Omega_e,\ e=1,\ldots,\numel,\\
\usEl  &= -\alpha \ui + (1-\alpha)\hu && \text{on } \partial\Omega_e \cap \partial\Scat , \\
\usEl  &= \hu && \text{on } \partial\Omega_e \setminus \partial\Scat .
\end{aligned}
\right.
\end{equation}
While the boundary condition for the sound-soft scatterer ($\alpha=1$) is imposed in~\eqref{eq:mixedStrongElem}, for the sound-hard scatterer ($\alpha=0$) and the Robin boundary, the hybrid variable $\hu$ needs to be determined enforcing the additional conditions
\begin{equation}\label{eq:mixedStrongBC}
\left\{
\begin{aligned}
(1 - \alpha) \bq \cdot \bn &= (1-\alpha) \bA\nabla \ui \cdot \bn &&  \text{on $\partial \Scat$}, \\
\bq \cdot \bn + i \kappa \beta \hu &= 0 &&  \text{on $\Gamma_R$} .
\end{aligned}
\right.
\end{equation}
Moreover, on the internal mesh skeleton, the transmission conditions impose continuity of the solution and the normal flux, namely, 
\begin{equation}\label{eq:mixedStrongSkeleton}
\left\{
\begin{aligned}
\brk{\us\,\bm n} &= \bm{0} && \text{on } \Gamma,\\
\brk{\bq \cdot \bn} &= 0 && \text{on } \Gamma,
\end{aligned}
\right.
\end{equation}
\end{subequations}
where $\brk{\odot} = \odot_i + \odot_j$ denotes the jump operator across the face $\Gamma_{ij}$ shared by two neighbouring elements $\Omega_i$ and $\Omega_j$~\cite{AdM-MFH:08}.

The solution of equation~\eqref{eq:mixedStrongElem} can be performed independently element-by-element and leads to expressing $(\usEl,\bqEl)$ as a function of the face unknown $\hu$. This step, known as HDG \emph{local problem}, corresponds to the classical static condensation operation in continuous Galerkin methods~\cite{Guyan-65} or hybridisation of mixed formulations~\cite{Fraeijs-65}.

Once the elemental unknowns are eliminated, the HDG \emph{global problem} determines $\hu$ by enforcing~\eqref{eq:mixedStrongBC} and~\eqref{eq:mixedStrongSkeleton} on $\partial\Scat \cup \Gamma_R \cup \Gamma$ and $\Gamma_R \cup \Gamma$ for the sound-hard and sound-soft case, respectively.
Note that the continuity of the solution in~\eqref{eq:mixedStrongSkeleton} is automatically fulfilled owing to the condition $\usEl=\hu$ imposed on the internal skeleton by the local problem~\eqref{eq:mixedStrongElem} and to the uniqueness of the hybrid variable $\hu$ on each mesh face.

%%%%%%%%%%%%%%%%%%%%%%%%%%%%%%%%%%%%%%%%%%%%%%%%%%%%%%%%%%%%%%%%%%%%%%%%%%
\subsection{Weak formulation}\label{sc:HDGweak}
%%%%%%%%%%%%%%%%%%%%%%%%%%%%%%%%%%%%%%%%%%%%%%%%%%%%%%%%%%%%%%%%%%%%%%%%%%

For any subdomain $D \subseteq \Omega$ and any set of faces $S \subseteq \partial\Scat \cup \Gamma_R \cup \Gamma$, let us define the discrete functional spaces
\begin{subequations}\label{eq:Spaces}
\begin{align}
\Vh(D) &:=
\big\{
v \in \eltwo(D;\CC)
\ : \ 
v|_{\Omega_e} \in \Poly^p(\Omega_e;\CC) \ \forall \Omega_e \subset D, \ e = 1,\ldots,\numel
\big\} , \\
\VhHat(S) &:=
\big\{
\hv \in \eltwo(S;\CC)
\ : \
\hv|_{\Gamma_i} \in \Poly^p(\Gamma_i;\CC) \ \forall \Gamma_i \subset S \subseteq \partial\Scat \cup \Gamma_R \cup \Gamma
\big\} ,
\end{align}
\end{subequations}
where $\Poly^p(\Omega_e;\CC)$ and $\Poly^p(\Gamma_i;\CC)$ denote the spaces of complex-valued polynomial functions of complete degree at most $p$ in $\Omega_e$ and on $\Gamma_i$, respectively.

The complex $\eltwo$ inner products on $D$ and on $S$ are defined as conjugate-linear in the first argument (the test function) and linear in the second argument (the trial function), namely,
\begin{subequations}\label{eq:innerProd}
\begin{equation}\label{eq:innerProdScalar}
\ipD[D]{v}{u} = \int_D \overline{v} \, u \,d\Omega ,
\qquad
\ipS[S]{v}{u} = \int_S \overline{v} \, u \,d\Gamma ,
\end{equation}
for scalar functions and
\begin{equation}\label{eq:innerProdVect}
\ipD[D]{\bw}{\bq} = \int_D \overline{\bw} \cdot \bq \, d\Omega,
\qquad
\ipS[S]{\bw}{\bq} = \int_S \overline{\bw} \cdot \bq\,d\Gamma ,
\end{equation}
for vector-valued functions.
\end{subequations}

The weak form of the HDG local problem~\eqref{eq:mixedStrongElem} is obtained by integrating by parts twice the term involving $\Div\bqEl$ and once the remaining terms. For $e=1,\ldots,\numel$, it reads: find $(\usEl,\bqEl)\in \Vh(\Omega_e)\times[\Vh(\Omega_e)]^{\nsd}$ satisfying
\begin{subequations}\label{eq:WeakLoc1}
\begin{align}
\ipD[\Omega_e]{v}{\Div \bqEl}
&- \ipD[\Omega_e]{v}{\beta \kappa^2 \usEl}
+ \ipS[\partial\Omega_e]{v}{\widehat{\bqEl {\cdot} \bn} - \bqEl {\cdot} \bn} 
= 0 ,
\label{eq:WeakLoc1gov}\\
\ipD[\Omega_e]{\bw}{\bA^{-1}\bqEl}
&- \ipD[\Omega_e]{\Div \bw}{\usEl} \notag \\
&+ \ipS[\partial\Omega_e \cap \partial\Scat]{\bw \cdot \bn}{-\alpha \ui + (1-\alpha)\hu} 
+ \ipS[\partial\Omega_e \setminus \partial\Scat]{\bw \cdot \bn}{\hu} 
=0 ,
\end{align}
\end{subequations}
for all $(v,\bw) \in \Vh(\Omega_e)\times[\Vh(\Omega_e)]^{\nsd}$, where the trace of the numerical flux is defined as
\begin{equation}\label{eq:Flux}
\widehat{\bqEl {\cdot} \bn} :=
\begin{cases}
\bqEl {\cdot} \bn + \tau [\usEl - (-\alpha \ui + (1-\alpha)\hu)] & \text{on } \partial\Omega_e \cap \partial\Scat,\\
\bqEl {\cdot} \bn + \tau [\usEl - \hu] & \text{elsewhere} .
\end{cases}
\end{equation}
In~\eqref{eq:Flux}, $\tau$ denotes a stabilisation parameter that is known to influence stability, convergence, and accuracy of the method~\cite{Jay-CGL:09,Cockburn-CDG:08,RS-SH:16,Tutorial-GSH:2020}. Its role in the case of the Helmholtz equation has been studied in~\cite{Jay-GLOP-15,Jay-GSV-18} and is numerically analysed in Section~\ref{sc:stabilisation}.

Substituting~\eqref{eq:Flux} into~\eqref{eq:WeakLoc1gov} yields the HDG local problem: find $(\usEl,\bqEl)\in \Vh(\Omega_e)\times[\Vh(\Omega_e)]^{\nsd}$ such that it holds
\begin{subequations}\label{eq:WeakLoc}
\begin{align}
&\ipD[\Omega_e]{v}{\Div \bqEl}
- \ipD[\Omega_e]{v}{\beta \kappa^2 \usEl}
+ \ipS[\partial\Omega_e]{v}{\tau \usEl}
= \notag \\
& \hspace{30pt}
-\alpha \ipS[\partial\Omega_e \cap \partial\Scat]{v}{\tau \ui} 
+ (1-\alpha)\ipS[\partial\Omega_e \cap \partial\Scat]{v}{\tau \hu}  
+ \ipS[\partial\Omega_e \setminus \partial\Scat]{v}{\tau \hu} ,
\\
&-\ipD[\Omega_e]{\bw}{\bA^{-1}\bqEl}
+ \ipD[\Omega_e]{\Div \bw}{\usEl} 
=  \notag \\
& \hspace{30pt}
-\alpha \ipS[\partial\Omega_e \cap \partial\Scat]{\bw \cdot \bn}{\ui} 
+ (1-\alpha)\ipS[\partial\Omega_e \cap \partial\Scat]{\bw \cdot \bn}{\hu} 
+ \ipS[\partial\Omega_e \setminus \partial\Scat]{\bw \cdot \bn}{\hu} ,
\end{align}
\end{subequations}
for all $(v,\bw) \in \Vh(\Omega_e)\times[\Vh(\Omega_e)]^{\nsd}$.

The weak form of the HDG global problem is obtained by weakly enforcing~\eqref{eq:mixedStrongBC} and~\eqref{eq:mixedStrongSkeleton}. 
Note that the hybrid variable $\hu$ is defined on $\partial\Scat$ only for $\alpha=0$, that is, in the sound-hard case. This leads to the following variational problem:
\begin{equation}\label{eq:WeakGlob1}
\begin{aligned}
& \text{Find } \hu \in
\begin{cases}
\VhHat(\partial\Scat \cup \Gamma_R \cup \Gamma) & \alpha=0 ,\\
\VhHat(\Gamma_R \cup \Gamma) & \alpha=1 ,
\end{cases}
\quad \text{ such that }  \\
& \sum_{e=1}^{\numel}
\Biggl\{
(1-\alpha) \ipS[\partial\Omega_e \cap \partial\Scat]{\hv}{\widehat{\bqEl {\cdot} \bn} - \bA\grad\ui \cdot\bn} \\
& \hspace{60pt}
+ \ipS[\partial\Omega_e \cap \Gamma_R]{\hv}{\widehat{\bqEl {\cdot} \bn} + i \kappa \beta \hu}
+ \ipS[\partial\Omega_e \cap \Gamma]{\hv}{\widehat{\bqEl {\cdot} \bn}}
\Biggr\}
= 0 , \\
& \hspace{160pt}
\text{for all } \hv \in
\begin{cases}
\VhHat(\partial\Scat \cup \Gamma_R \cup \Gamma) & \alpha=0 ,\\
\VhHat(\Gamma_R \cup \Gamma) & \alpha=1 .
\end{cases}
\end{aligned}
\end{equation}

Upon introducing the definition~\eqref{eq:Flux} of the numerical flux into~\eqref{eq:WeakGlob1}, the weak form of the HDG global problem is obtained:
\begin{equation}\label{eq:WeakGlob}
\begin{aligned}
& \text{Find } \hu \in
\begin{cases}
\VhHat(\partial\Scat \cup \Gamma_R \cup \Gamma), & \alpha=0,\\
\VhHat(\Gamma_R \cup \Gamma), & \alpha=1,
\end{cases}
\quad \text{such that}\\
& \sum_{e=1}^{\numel} \Biggl\{
(1-\alpha)\ipS[\partial\Omega_e \cap \partial\Scat]{\hv}{\bqEl {\cdot} \bn}
+ \ipS[\partial\Omega_e \setminus \partial\Scat]{\hv}{\bqEl {\cdot} \bn} \\
& \hspace{25pt}
+ (1-\alpha)\ipS[\partial\Omega_e \cap \partial\Scat]{\hv}{\tau \usEl}
+ \ipS[\partial\Omega_e \setminus \partial\Scat]{\hv}{\tau \usEl} \\
& \hspace{25pt}
- (1-\alpha)\ipS[\partial\Omega_e \cap \partial\Scat]{\hv}{\tau \hu}
- \ipS[\partial\Omega_e \setminus \partial\Scat]{\hv}{\tau \hu}
+ \ipS[\partial\Omega_e \cap \Gamma_R]{\hv}{i \kappa \beta \hu}
\Biggr\} \\
& \hspace{165pt}
= (1-\alpha)\ipS[\partial\Omega_e \cap \partial\Scat]{\hv}{\bA \grad \ui \cdot \bn} ,
\\
& \hspace{170pt}
 \text{for all } \hv \in
\begin{cases}
\VhHat(\partial\Scat \cup \Gamma_R \cup \Gamma), & \alpha=0,\\
\VhHat(\Gamma_R \cup \Gamma), & \alpha=1.
\end{cases}
\end{aligned}
\end{equation}

\begin{figure}[!htb]
	\centering
	\includegraphics[width=\textwidth]{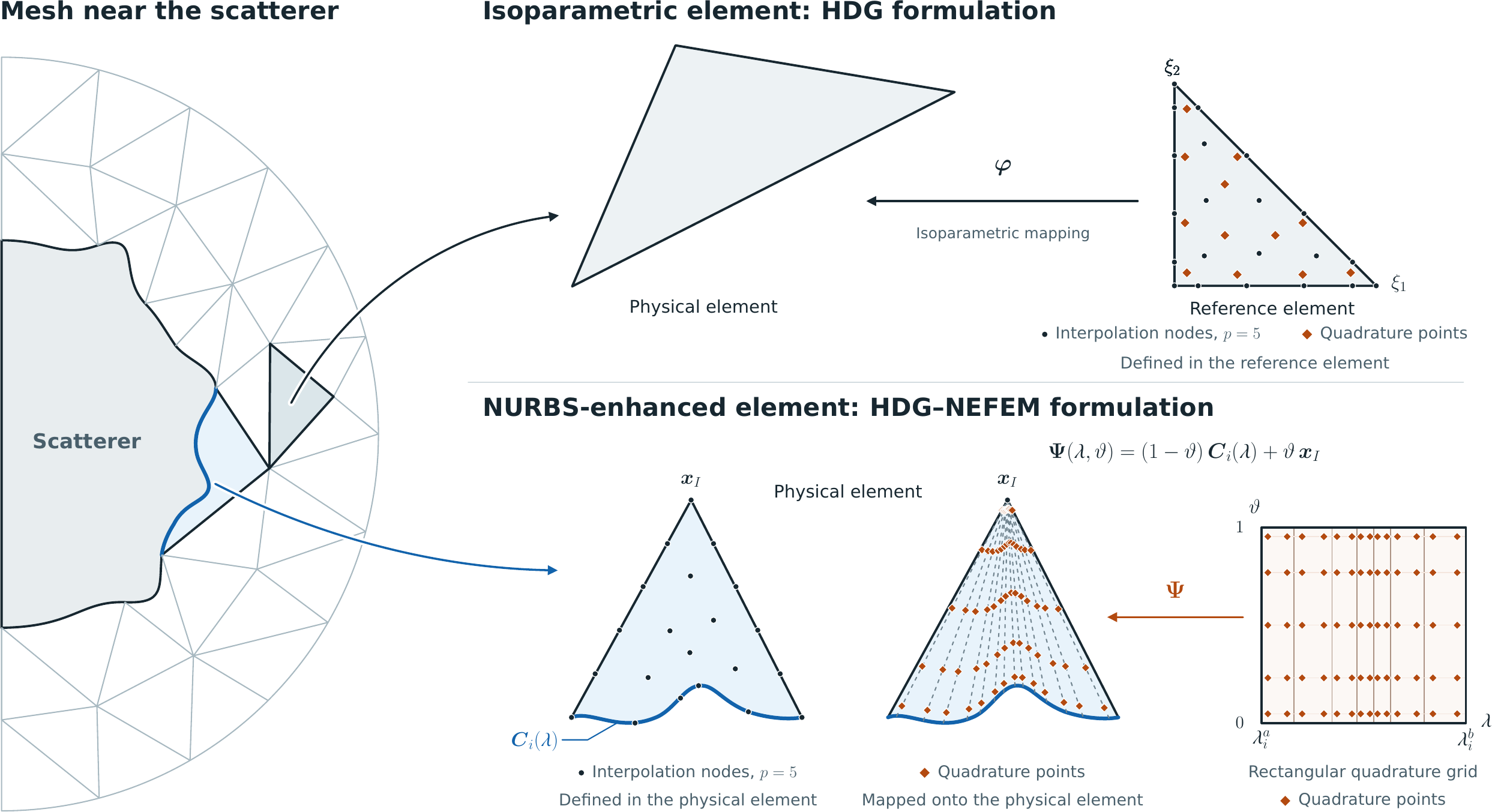}
	\caption{Rationale of HDG--NEFEM - Discretisation in a standard isoparametric element (top) and with NEFEM (bottom).}
	\label{fig:HDG_NEFEM_rationale}
\end{figure}

Starting from the above weak forms of the HDG local and global problems, the following subsections discuss the details of HDG--NEFEM, specifically highlighting the differences between the HDG discretisation with isoparametric elements and with NEFEM.
Figure~\ref{fig:HDG_NEFEM_rationale} reports a sketch of the key aspects of the two approaches.

%%%%%%%%%%%%%%%%%%%%%%%%%%%%%%%%%%%%%%%%%%%%%%%%%%%%%%%%%%%%%%%%%%%%%%%%%%
\subsection{Spatial discretisation with isoparametric elements}\label{sc:isoparametric}
%%%%%%%%%%%%%%%%%%%%%%%%%%%%%%%%%%%%%%%%%%%%%%%%%%%%%%%%%%%%%%%%%%%%%%%%%%

For mesh elements with faces not in contact with curved domain boundaries, the discrete counterpart of equations~\eqref{eq:WeakLoc} and~\eqref{eq:WeakGlob} is obtained using the isoparametric mapping from finite element methods, leading to a standard isoparametric HDG formulation.
In particular, let $\OmegaT$ and $\GammaT$ be the reference element and reference face, respectively.
The isoparametric mapping $\bphi : \OmegaT \rightarrow \Omega_e$ transforms the reference element into the mesh element $\Omega_e$, while the isoparametric mapping $\bpsi : \GammaT \rightarrow \Gamma_i$ transforms the reference face into the mesh face $\Gamma_i$, namely,
\begin{subequations}\label{eq:IsoMapping}
\begin{align}
\bphi(\bxi)
&= \sum_{j=1}^{\nen} \bx_j \, N_j(\bxi), \quad \bxi \in \OmegaT,\\
\bpsi(\bEta) &= \sum_{j=1}^{\nfn} \bx_j \, \Nhat_j(\bEta), \quad \bEta \in \GammaT,
\end{align}
\end{subequations}
where $\bxi$ and $\bEta$ are the nodal coordinates in the reference space and $\bx_j$ are the corresponding nodal coordinates in the computational domain. 
In~\eqref{eq:IsoMapping}, $N_j$ and $\Nhat_j$ represent the Lagrange shape functions of degree $p$ defined on the reference element and reference face, respectively, and $\nen$ and $\nfn$ are the corresponding numbers of element nodes and face nodes.

The approximations of the physical variables, that is, the elemental scattered field $\us$, its flux $\bq$, and the face-based scattered field $\hu$ are defined as
\begin{subequations}\label{eq:IsoApprox}
\begin{align}
\us(\bx) \simeq \us^h(\bphi(\bxi)) &= \sum_{j=1}^{\nen} \vecU_j \, N_j(\bxi),\\
\bq(\bx) \simeq \bq^h(\bphi(\bxi)) &= \sum_{j=1}^{\nen} \vecQ_j \, N_j(\bxi),\\
\hu(\bx) \simeq \hu^h(\bpsi(\bEta)) &= \sum_{j=1}^{\nfn} \vecHU_j \, \Nhat_j(\bEta),
\end{align}
\end{subequations}
where $\vecU_j$, $\vecQ_j$, and $\vecHU_j$ are the nodal values of the primal, mixed, and hybrid variables.

Exploiting the mappings~\eqref{eq:IsoMapping}, the integrals in the local problem~\eqref{eq:WeakLoc} are transformed into integrals over the reference elements and faces.
Similarly, the integrals in the global problem~\eqref{eq:WeakGlob} are mapped to the integrals over the reference face.
It is worth noting that, when the boundary of the mesh element $\Omega_e$ is curved, the isoparametric mapping is nonlinear and the polynomials defined in the reference coordinates $\bxi$ and $\bEta$ do not induce a polynomial interpolation in the coordinates $\bx$ of the computational domain.

Introducing the nodal interpolations~\eqref{eq:IsoApprox} and performing standard Gauss quadrature leads to the following linear system of equations for each local problem in element $\Omega_e, \ e=1,\ldots,\numel$:
\begin{subequations}\label{eq:DiscretePb}
\begin{equation}\label{eq:DiscreteLoc}
\begin{bmatrix}
\matA{u}{u} & \matA{u}{q} \\
\matA{u}{q}^{\top} & \matA{q}{q}
\end{bmatrix}_{\!e}
\begin{Bmatrix}
\vecU_e \\
\vecQ_e
\end{Bmatrix}
=
\begin{Bmatrix}
\vecF{u} \\
\vecF{q}
\end{Bmatrix}_{\!e}
+
\begin{bmatrix}
\matA{u}{\hu} \\
\matA{q}{\hu}
\end{bmatrix}_{\!e}
\vecHU_e .
\end{equation}
Similarly, the discrete counterpart of the global problem yields
\begin{equation}\label{eq:DiscreteGlob}
\sum_{e=1}^{\numel}
\left(
\begin{bmatrix}
\matA{u}{\hu}^{\top} & \matA{q}{\hu}^{\top}
\end{bmatrix}_{\!e}
\begin{Bmatrix}
\vecU_e \\
\vecQ_e
\end{Bmatrix}
+
[\matA{\hu}{\hu}]_e \,\vecHU_e
\right)
=
\sum_{e=1}^{\numel}
[\vecF{\hu}]_e .
\end{equation}
\end{subequations}
Finally, introducing the solution of~\eqref{eq:DiscreteLoc} into~\eqref{eq:DiscreteGlob} yields the hybrid system 
\begin{subequations}\label{eq:HybridSys}
\begin{equation}\label{eq:LinearSys}
\matHK \vecHU = \vecHF ,
\end{equation}
that involves only the globally-coupled unknowns $\vecHU$, with the matrix $\matHK$ and the vector $\vecHF$ assembled from the elemental contributions
\begin{align}
 [\matHK]_e 
& := 
\begin{bmatrix}
\matA{u}{\hu}^{\top} & \matA{q}{\hu}^{\top}
\end{bmatrix}_{\!e}
\begin{bmatrix}
\matA{u}{u} & \matA{u}{q} \\
\matA{u}{q}^{\top} & \matA{q}{q}
\end{bmatrix}_{\!e}^{-1}
\begin{bmatrix}
\matA{u}{\hu} \\
\matA{q}{\hu}
\end{bmatrix}_{\!e}
+
[\matA{\hu}{\hu}]_e ,
\label{eq:MatSys} \\
[\vecHF]_e
& := 
[\vecF{\hu}]_e
-
\begin{bmatrix}
\matA{u}{\hu}^{\top} & \matA{q}{\hu}^{\top}
\end{bmatrix}_{\!e}
\begin{bmatrix}
\matA{u}{u} & \matA{u}{q} \\
\matA{u}{q}^{\top} & \matA{q}{q}
\end{bmatrix}_{\!e}^{-1}
\begin{Bmatrix}
\vecF{u} \\
\vecF{q}
\end{Bmatrix}_{\!e} .
\label{eq:VecSys}
\end{align}
\end{subequations}
The resulting HDG discrete problem is complex-valued and, in general, non-Hermitian.

On a curved element, the geometry mapping~\eqref{eq:IsoMapping} only provides a polynomial approximation of the exact boundary, introducing an intrinsic numerical error in the discretisation~\cite{Sevilla-PSSE-26}.
This can be circumvented using the NEFEM paradigm that allows to retain the exact boundary description by means of NURBS, while preserving the flexibility of a polynomial functional approximation inside the mesh elements.
The HDG--NEFEM framework for the NURBS-enhanced elements is presented in the following subsection, while interested readers are referred to~\cite{RS-SFH-11-review} for a general introduction to NEFEM.

%%%%%%%%%%%%%%%%%%%%%%%%%%%%%%%%%%%%%%%%%%%%%%%%%%%%%%%%%%%%%%%%%%%%%%%%%%
\subsection{Spatial discretisation with NURBS-enhanced elements}\label{sc:NEFEM}
%%%%%%%%%%%%%%%%%%%%%%%%%%%%%%%%%%%%%%%%%%%%%%%%%%%%%%%%%%%%%%%%%%%%%%%%%%

When a mesh element features a face in contact with a curved boundary of the domain, its exact geometric representation is provided by the NURBS parametrisation $\bC_i : \LambdaT \rightarrow \RR^{\nsd}$.
This transformation describes the coordinates of a curve in 2D (respectively, a surface in 3D) as a function of a one-dimensional parametric interval (respectively, two-dimensional region) $\LambdaT$, namely,
\begin{equation}\label{eq:NURBSbdry}
\Gamma_i = \bC_i(\blambda),  \quad \blambda \in \LambdaT.
\end{equation}
For two-dimensional problems, $\bC_i$ represents a curve and the parametric coordinate assumes scalar values within the interval $[\varlambda_i^a,\varlambda_i^b]$.

In HDG--NEFEM, the elemental approximation of the scattered field $u$ and its flux $\bq$ inside an element adjacent to a NURBS boundary is constructed using polynomial finite element functions directly defined on the computational domain, namely,
\begin{subequations}\label{eq:NEFEMapprox}
\begin{align}\label{eq:NEFEMapproxElem}
\us(\bx) \simeq \us^h(\bx) &= \sum_{j=1}^{\nen} \vecU_j \, \Nphy_j(\bx),\\
\bq(\bx) \simeq \bq^h(\bx) &= \sum_{j=1}^{\nen} \vecQ_j \, \Nphy_j(\bx),
\end{align}
where $\Nphy_j$ are the Lagrange shape functions of degree $p$ defined on the physical element with Cartesian coordinates $\bx$.

The face-based approximation of the scattered field $\hu$ in HDG--NEFEM is given by
\begin{equation}\label{eq:NEFEMapproxFace}
\hu(\bx) \simeq \hu^h(\bC_i(\blambda)) = \sum_{j=1}^{\nfn} \vecHU_j \NhatPar_j(\blambda) ,
\end{equation}
with $\NhatPar_j$ being the Lagrange shape functions of degree $p$ defined on the NURBS parameter $\blambda$.
\end{subequations}

The discrete version of the HDG--NEFEM local and global problems is obtained combining the exact description of the geometry in~\eqref{eq:NURBSbdry}, the approximations defined in~\eqref{eq:NEFEMapprox}, and specifically designed numerical quadrature rules~\cite{RS-SFH-11-comparison}.
Consider the two-dimensional case of a triangular element $\Omega_e$ with one NURBS edge parametrised by $\Gamma_i=\bC_i(\varlambda)$, $\varlambda \in [\varlambda_i^a,\varlambda_i^b]$.
Denote by $\bx_I$ the element vertex opposite to the NURBS edge and let $\vartheta \in [0,1]$ be an additional parameter.
The position of the integration points is initially defined as a Cartesian distribution on the rectangular domain $R=[\varlambda_i^a,\varlambda_i^b]\times[0,1]$.
Then, their location within the element $\Omega_e$ in the computational domain is determined through the mapping $\bPsi : R \rightarrow \Omega_e$ such that
\begin{equation}\label{eq:quadratureMap}
\bPsi(\varlambda,\vartheta) = (1-\vartheta)\bC_i(\varlambda) + \vartheta\bx_I,
\quad (\varlambda,\vartheta) \in [\varlambda_i^a,\varlambda_i^b]\times[0,1].
\end{equation}
Finally, integrals over curved edges are evaluated using the NURBS parameter with line measure $\|\bC_i'(\varlambda)\|\,d\varlambda$.

It is worth noting that the HDG--NEFEM approximations in~\eqref{eq:NEFEMapprox} feature the same number of degrees of freedom of the corresponding isoparametric approximations~\eqref{eq:IsoApprox}, allowing HDG--NEFEM to preserve the usual HDG nodal interpolation properties.
Moreover, in the case of planar faces, straight-sided mesh elements, and curved elements with at most one node on the boundary, the HDG--NEFEM approximation falls back into the standard HDG discretisation.
Hence, the resulting local and global problems retain the form introduced in~\eqref{eq:DiscretePb}.
The isoparametric and NEFEM formulations only affect the technical steps performed to construct the spatial discretisation, not modifying the size, the connectivity, nor the assembly of the discrete problem~\eqref{eq:HybridSys}.

%%%%%%%%%%%%%%%%%%%%%%%%%%%%%%%%%%%%%%%%%%%%%%%%%%%%%%%%%%%%%%%%%%%%%%%%%%
\subsection{Superconvergent postprocess and degree adaptivity}\label{sc:adaptivity}
%%%%%%%%%%%%%%%%%%%%%%%%%%%%%%%%%%%%%%%%%%%%%%%%%%%%%%%%%%%%%%%%%%%%%%%%%%

Let us introduce the space
\begin{equation}\label{eq:SpacePost}
\VhS(D) :=
\big\{
\vS \in \eltwo(D;\CC)
\ : \ 
\vS|_{\Omega_e} \in \Poly^{p+1}(\Omega_e;\CC) \ \forall \Omega_e \subset D, \ e = 1,\ldots,\numel
\big\} , 
\end{equation}
where $\Poly^{p+1}(\Omega_e;\CC)$ denotes the space of complex-valued polynomial functions of complete degree at most $p+1$ in $\Omega_e$.
For an isoparametric element $\Omega_e$, $\VhS(\Omega_e)$ is defined by polynomials on the reference element $\OmegaT$ mapped to the computational element using~\eqref{eq:IsoMapping}.
For NEFEM elements, the polynomials are defined directly using the physical coordinates $\bx \in \Omega_e$ in the computational domain.

HDG allows to compute a superconvergent approximation $\usS$ of the scattered field $\us$ by solving an additional problem independently element-by-element, namely,
\begin{subequations}\label{eq:postprocess}
\begin{equation}\label{eq:postprocessEq}
\left\{\!\begin{aligned}
-\Div(\bA \grad \usSEl) &= \Div \bqEl && \text{in $\Omega_e$}, \\
\bA \grad \usSEl \cdot \bn &= -\bqEl \cdot \bn && \text{on $\partial\Omega_e$},
\end{aligned}\right.
\end{equation}
with a constraint on the mean value of the solution:
\begin{equation}\label{eq:postprocessConst}
\ipD[\Omega_e]{1}{\usSEl} = \ipD[\Omega_e]{1}{\usEl}.
\end{equation}
\end{subequations}

For each element $\Omega_e$, $e=1,\ldots,\numel$, the weak form of the postprocessing step is: find $\usSEl \in \VhS(\Omega_e)$ that satisfies
\begin{subequations}\label{eq:WeakPost}
\begin{align}
\ipD[\Omega_e]{\grad \vS}{\bA\grad \usSEl} &= -\ipD[\Omega_e]{\grad \vS}{\bqEl}  ,\\
\ipD[\Omega_e]{1}{\usSEl} &= \ipD[\Omega_e]{1}{\usEl} ,
\end{align}
\end{subequations}
for all $\vS \in \VhS(\Omega_e)$.

Whilst the primal scattered field $\us$ converges with order $p+1$ when an approximation of degree $p$ is employed, the postprocessed counterpart $\usS$ converges with order $p+2$~\cite{Cockburn-CDG:08}.
This accuracy gain provides the inexpensive local error indicator 
\begin{equation}\label{eq:ErrInd}
E_e = \| \usSEl-\usEl \|_{\eltwo(\Omega_e)} ,
\end{equation}
that can be independently computed element-by-element and used to drive a degree adaptivity procedure.

Following the work on elliptic problems in~\cite{Diez-DH-99}, the \emph{a priori} estimate 
\begin{equation}\label{eq:ErrBound}
\| u - \usEl \|_{\eltwo(\Omega_e)} \leq C h_e^{p_e+1+\nsd/2}
\end{equation}
for the error in element $\Omega_e$ can be derived, with $C$ being a mesh-independent constant, while $h_e$ and $p_e$ respectively denote the characteristic mesh size and the degree of approximation employed in the element.

For a fixed mesh size $h_e$ and sufficiently smooth solutions, the a priori estimate~\eqref{eq:ErrBound} motivates the assumption of an exponential decay of the local error indicator~\eqref{eq:ErrInd}, namely,
\begin{equation}\label{eq:ErrDecay}
E_e(p_e)\simeq \widetilde{C}_e \, e^{-\beta_e p_e} ,
\end{equation}
where $\widetilde{C}_e$ and $\beta_e$ are positive constants assumed to be independent of the polynomial degree $p_e$.
Hence, increasing the local polynomial degree by a non-negative integer $\Delta p_e$ yields
\begin{equation}\label{eq:errIncrement}
E_e(p_e+\Delta p_e) \simeq E_e(p_e) e^{-\beta_e \Delta p_e}.
\end{equation}

A degree-adaptive procedure is devised by imposing that the error indicator~\eqref{eq:errIncrement} fulfils a user-defined local tolerance $\varepsilon$.
It follows that the local degree increment $\Delta p_e$ is computed as
\begin{equation}\label{eq:degIncrement}
\Delta p_e=
\begin{cases}
\displaystyle\left\lceil \frac{1}{\beta_e} \ln\left(\frac{E_e}{\varepsilon}\right) \right\rceil,& E_e>\varepsilon,\\
0,& E_e\leq\varepsilon,
\end{cases}
\end{equation}
where \(\lceil\cdot\rceil\) denotes the ceiling function.
In this work, a uniform decay rate $\beta_e=\ln 10$ is adopted, corresponding to an error reduction of one order of magnitude when the polynomial degree is increased by one unit.

It follows that, at iteration $\nu$, the local polynomial degree $p_e^{\nu}$ is updated according to the relation
\begin{subequations}\label{eq:degUpdate}
\begin{equation}
p_e^{\nu+1} =  \min \{ p_e^\nu + \Delta p_e^\nu , p_{\max} \} ,
\end{equation}
with
\begin{equation}
\Delta p_e^\nu=
\begin{cases}
\displaystyle\left\lceil \log_{10}\left(\frac{E_e^\nu}{\varepsilon}\right) \right\rceil,& E_e^\nu>\varepsilon,\\
0,& E_e^\nu\leq\varepsilon .
\end{cases}
\end{equation}
\end{subequations}
The scattered field $\us$, its postprocessed version $\usS$, and the error indicators are recomputed after each degree update. In this work, the maximum admissible polynomial degree is set to $p_{\max}=10$.

With isoparametric elements, it has been shown that a fixed polynomial approximation of the geometry can limit the accuracy attainable by increasing the solution degree~\cite{RS-SH-18,RS-19-elast,MG-GS-19}.
The HDG--NEFEM strategy employed in this work circumvents this issue, guaranteeing that the exact NURBS boundary is retained throughout the process and that the error indicators provide reliable information on the exact error.

%%%%%%%%%%%%%%%%%%%%%%%%%%%%%%%%%%%%%%%%%%%%%%%%%%%%%%%%%%%%%%%%%%%%%%%%%%
\subsection{Numerical evaluation of the RCS}\label{sc:RCSeval}
%%%%%%%%%%%%%%%%%%%%%%%%%%%%%%%%%%%%%%%%%%%%%%%%%%%%%%%%%%%%%%%%%%%%%%%%%%

Equation~\eqref{eq:RCS} defines the radar cross-section (RCS) in terms of the scattered field at infinity.
To evaluate it from the solution on the truncated computational domain, consider the expansion
\begin{equation}
\us(r,\phi) = r^{-1/2} \, e^{i \kappa r}\,\uinf(\phi) + \mathcal{O}(r^{-3/2}),
\end{equation}
where $\uinf$ denotes the far-field amplitude and $\phi$ is the observation angle.
Since the incident plane wave has unit amplitude, that is, $| \ui |^2=1$, and $r | u(r,\phi) |^2 \to |\uinf(\phi)|^2$ as $r\to\infty$, equation~\eqref{eq:RCS} reduces to
\begin{equation}\label{eq:RCScomp}
\sRCS(\phi)= 2\pi | \uinf(\phi) |^2 .
\end{equation}
Hence, evaluating the RCS amounts to recovering the far-field amplitude from the computed scattered field by means of a near-to-far-field transformation on the scatterer boundary $\partial\Scat$.

Recall that $\bn$ is the outward unit normal to the boundary of the computational domain. Thus, on the scatterer boundary $\partial\Scat$, $-\bn$ points into $\Omega$.
Exploiting Green's representation, the far-field amplitude $| \uinf(\phi) |$ is expressed in terms of the scattered field $\us$ and its derivative along the negative normal direction to the scatterer boundary, that is, $\bq\cdot\bn$.
It follows that the near-to-far-field transformation is computed as an integral over the boundary of the scatterer $\partial\Scat$ as
\begin{equation}\label{eq:Ufarfield}
\uinf(\phi) =
\frac{e^{i \pi/4}}{\sqrt{8\pi\kappa}}
\int_{\partial\Scat}
e^{- i \kappa \bdObs \cdot \bx}
\left[
  \bq\cdot\bn -i \kappa \us \bdObs\cdot\bn
\right] d\Gamma,
\end{equation}
where $\bdObs=(\cos\phi,\sin\phi)$ denotes the observation direction.

The computation of~\eqref{eq:Ufarfield} is performed integrating the approximation $(\usEl^h,\bqEl^h)$ of the local variables $(\us,\bq)$ over the faces of the boundary $\partial\Omega_e$ of the element $\Omega_e$ in contact with $\partial\Scat$.
Let $p_e$ denote the degree of approximation in the element $\Omega_e$.
In standard HDG, the integral is evaluated using $p_e+1$ Gauss--Legendre points on each mesh face $\partial\Omega_e \cap \partial\Scat$, with the isoparametric mapping employed to determine the location of quadrature points, the shape functions, the normal vector, and the line measure.
In HDG--NEFEM, the exact NURBS parametrisation of the face is employed together with the quadrature rule described in Section~\ref{sc:NEFEM}, using $4p_e+1$ Gauss--Legendre points on each knot span within the face parameter interval. The physical quadrature points and normal vectors are computed from the exact NURBS curve, the quadrature weights incorporate the line Jacobian $\| \bC_i'(\varlambda) \|$, and the elemental basis functions are evaluated at the resulting quadrature points in the computational domain.

The resulting discrete value of the RCS, denoted by $\sRCS^h$, is given by
\begin{equation}\label{eq:RCSdiscrete}
\sRCS^h(\phi)= 2\pi | \uinf^h(\phi) |^2 ,
\end{equation}
where $\uinf^h$ stems from the numerical computation described above.
It follows that the relative angular error is measured as
\begin{equation}\label{eq:RCSerror}
E_{\mathrm{RCS}} =
\frac{\| \sRCS^h-\sRCS^\mathrm{ref} \|_{\eltwo(-\pi,\pi)}}{\|\sRCS^\mathrm{ref}\|_{\eltwo(-\pi,\pi)}} ,
\end{equation}
where $\sRCS^h$ and $\sRCS^\mathrm{ref}$ are evaluated at the same observation angles $\phi$ and the angular integrals are approximated by the periodic composite trapezoidal rule using $\nRCS$ equally-spaced samples. In all numerical simulations of this work, $\nRCS$ is set to 3,600, corresponding to intervals of $\Delta\phi = 0.1^{\circ}$.
For the circular benchmark used in Section~\ref{sc:circle}, the reference RCS is computed from the analytical scattered field and flux obtained from the Fourier--Hankel series for the corresponding boundary condition.
For the remaining test cases presented in Sections~\ref{sc:rae} and~\ref{sc:satellite}, $\sRCS^\mathrm{ref}$ is obtained from the fine-mesh solution specified in the corresponding numerical examples.

%%%%%%%%%%%%%%%%%%%%%%%%%%%%%%%%%%%%%%%%%%%%%%%%%%%%%%%%%%%%%%%%%%%%%%%%%%
\section{Numerical studies}\label{sc:studies}
%%%%%%%%%%%%%%%%%%%%%%%%%%%%%%%%%%%%%%%%%%%%%%%%%%%%%%%%%%%%%%%%%%%%%%%%%%

This section presents two studies to numerically evaluate the influence of the HDG stabilisation and the PML parameters on the accuracy of scattering simulations.
The presented method is implemented using the \texttt{HDGlab} library\footnote{\url{https://git.lacan.upc.edu/hybridLab/HDGlab}} described in~\cite{HDGlab-GSH-20}.

The model problem considered is the scattering of a plane wave by a circle of radius $R$. The incident field is described by 
\begin{equation} \label{eq:incident}
	\ui(\bx)=e^{i\kappa \bd \cdot \bx},
\end{equation}
where $\bd=(1,0)^\top$ is the unit vector defining the direction of propagation of the wave. For the examples in this section, a sound-hard obstacle is employed.

A set of unstructured triangular meshes is considered for two scattering configurations, each investigated using different polynomial approximation degrees. The first configuration corresponds to a low-frequency case, in which the incident wavelength, $\lambda=2\pi/\kappa$, is equal to the scatterer radius $R$. The second configuration considers a higher frequency, with $\lambda=R/10$.

\begin{figure}[!tb]
	\centering
	\subfigure[Mesh 1, $\lambda=R$]{\includegraphics[width=0.24\textwidth]{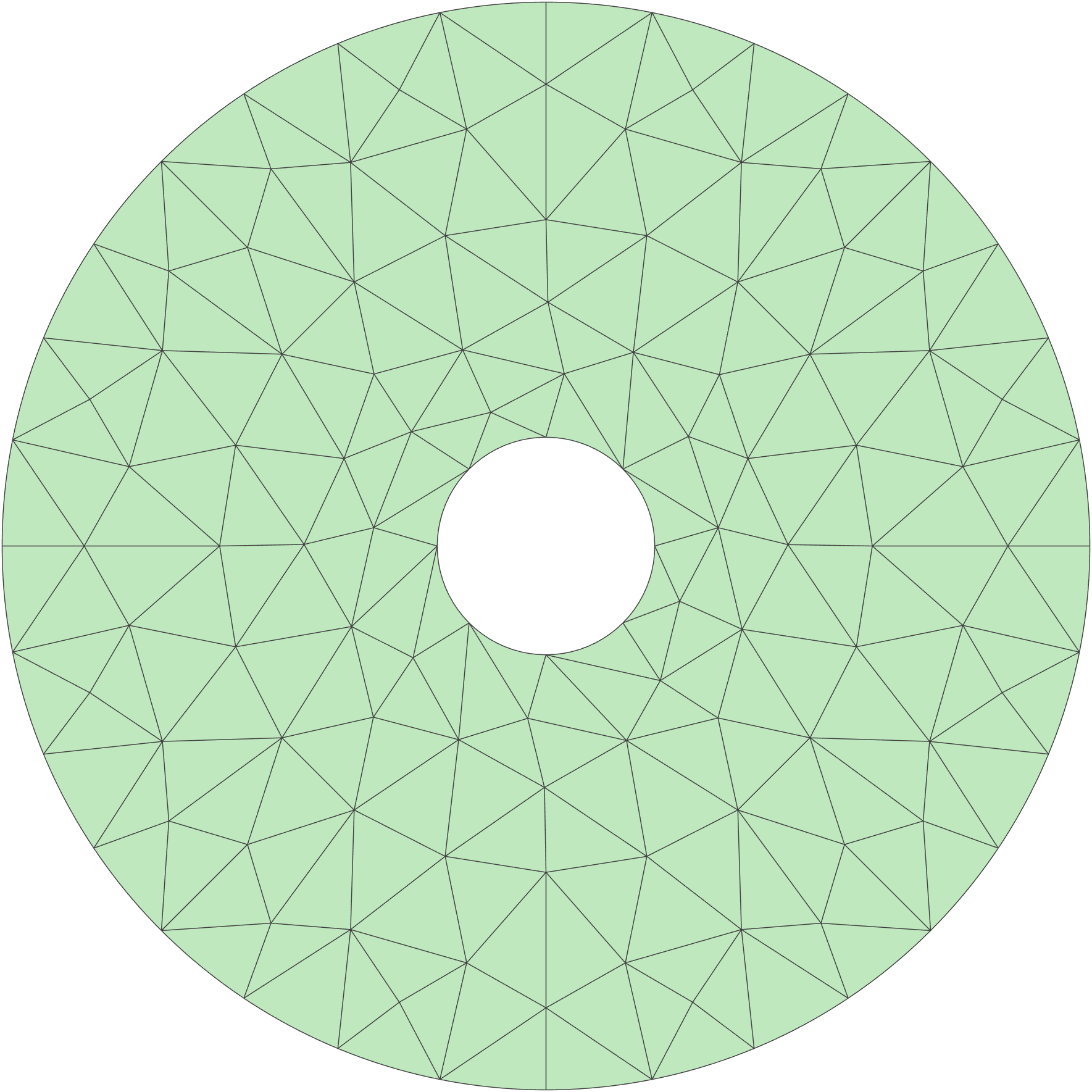}}
	\subfigure[Mesh 2, $\lambda=R$]{\includegraphics[width=0.24\textwidth]{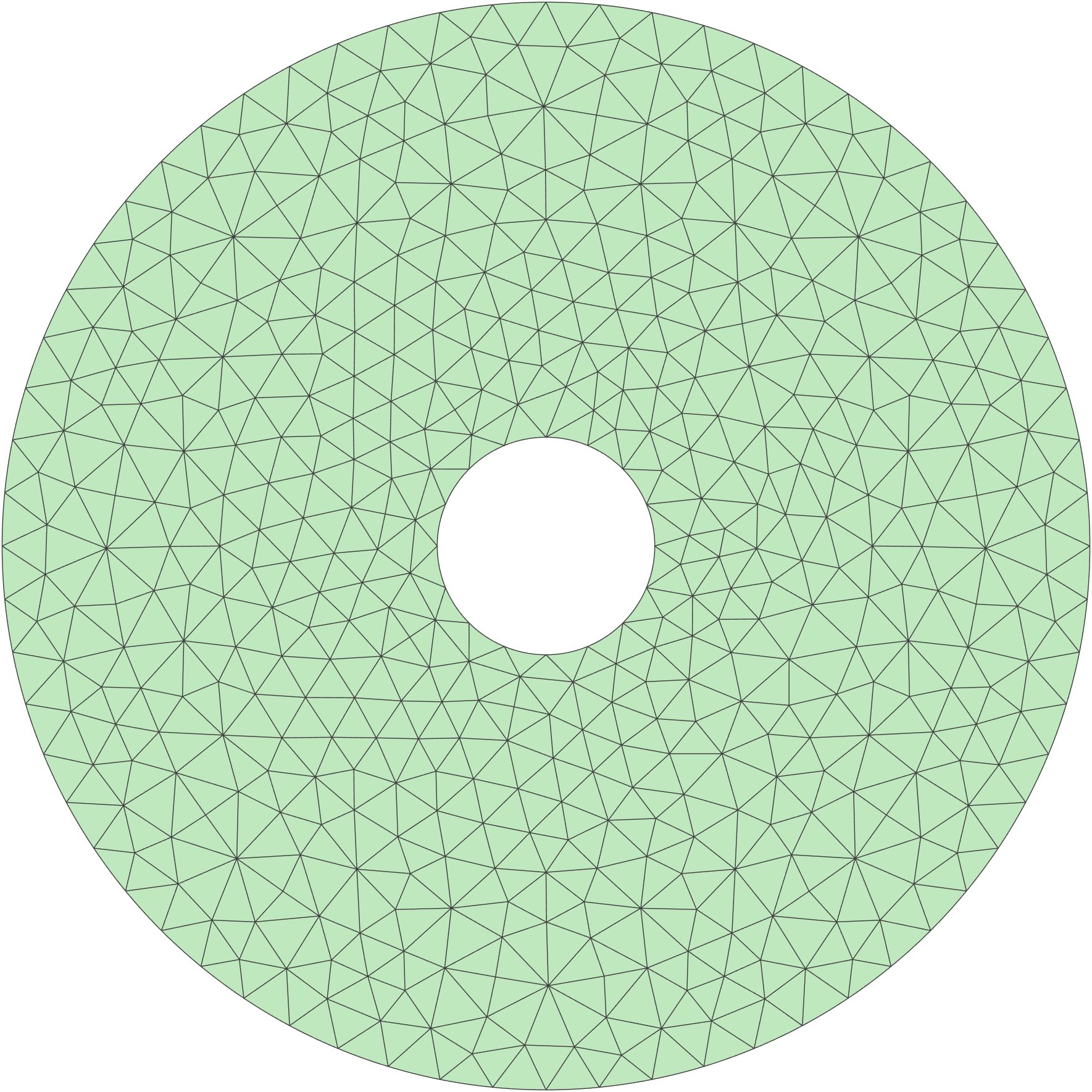}}
	\subfigure[Mesh 1, $\lambda=R/10$]{\includegraphics[width=0.24\textwidth]{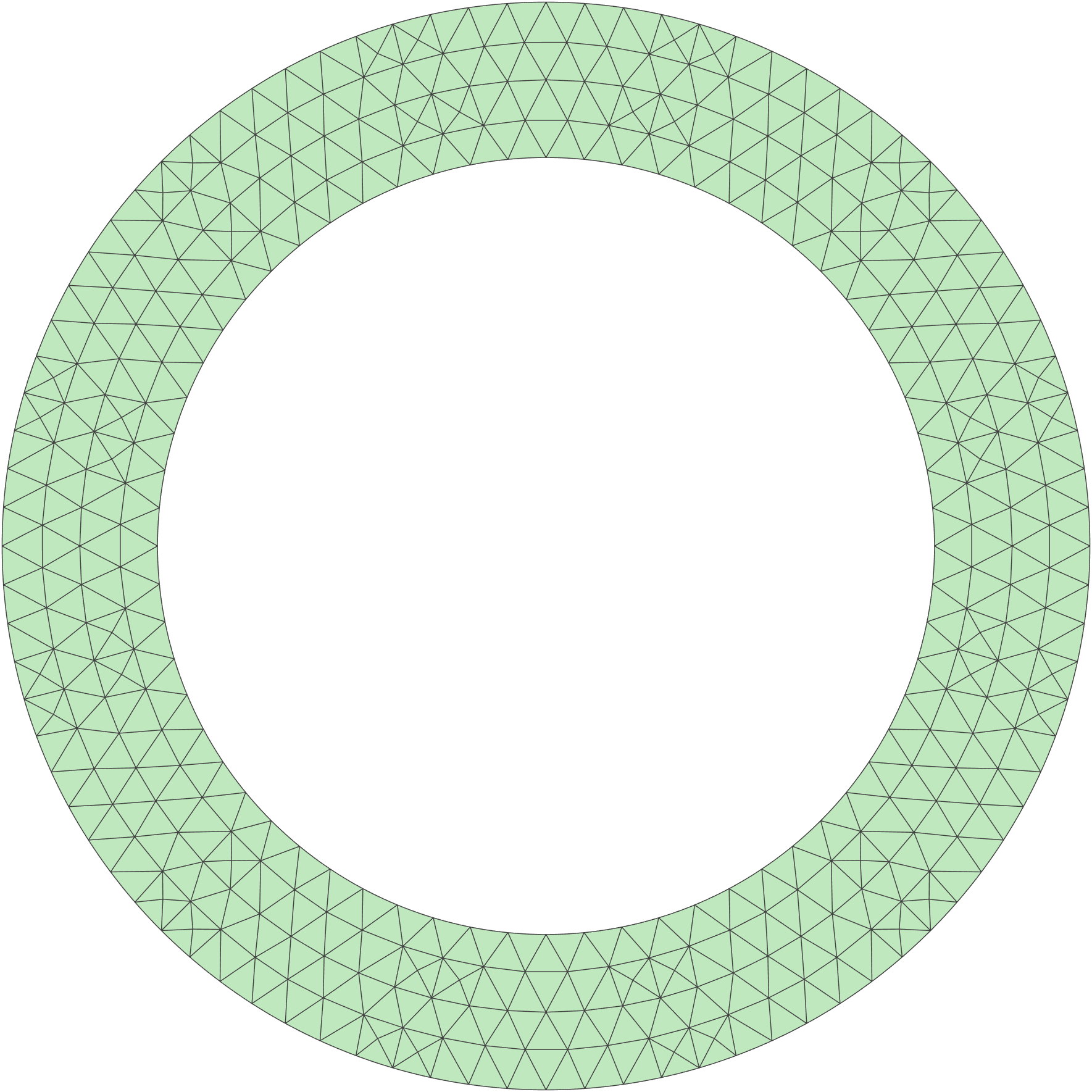}}
	\subfigure[Mesh 2, $\lambda=R/10$]{\includegraphics[width=0.24\textwidth]{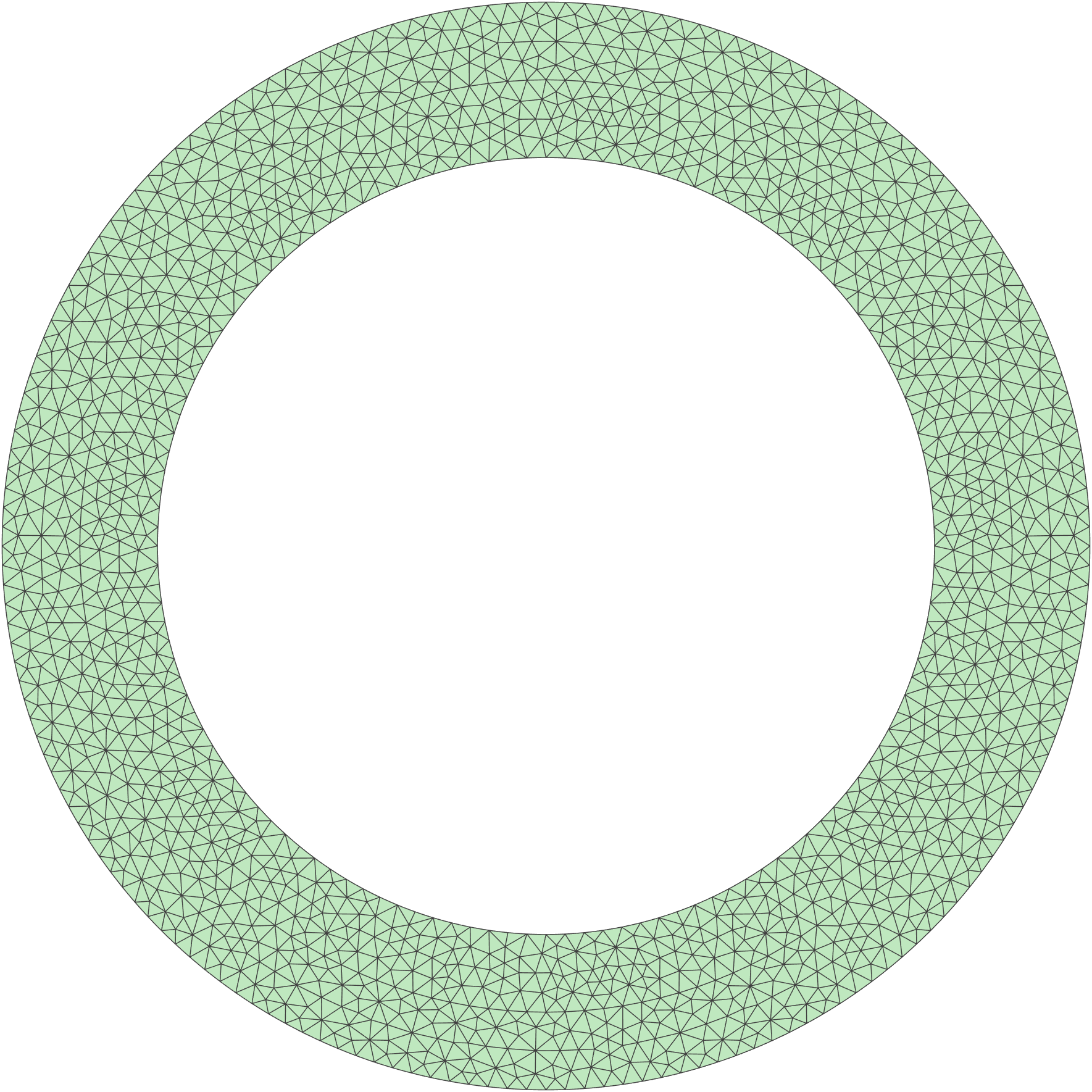}}	
	\caption{Scattering by a circle of radius $R$ - First two computational meshes used for $\lambda=R$ and $\lambda=R/10$.}
	\label{fig:circle meshes}
\end{figure}

The first two meshes shown in Figure~\ref{fig:circle meshes} are used for the low-frequency simulations. They contain 133 and 620 elements, respectively, and were generated using target element sizes of $h=R$ and $h=R/2$, respectively. The latter two meshes in Figure~\ref{fig:circle meshes} are used for the high-frequency simulations. They contain 603 and 2,620 elements, respectively, and were generated using target element sizes of $h=R/10$ and $h=R/20$, respectively. In both cases the coarsest level of mesh refinement introduces only one element per wavelength and the successive refined meshes are generated by halving the target spacing.

\begin{figure}[!tb]
	\centering
	\subfigure[Re($u$)]{\includegraphics[width=0.33\textwidth]{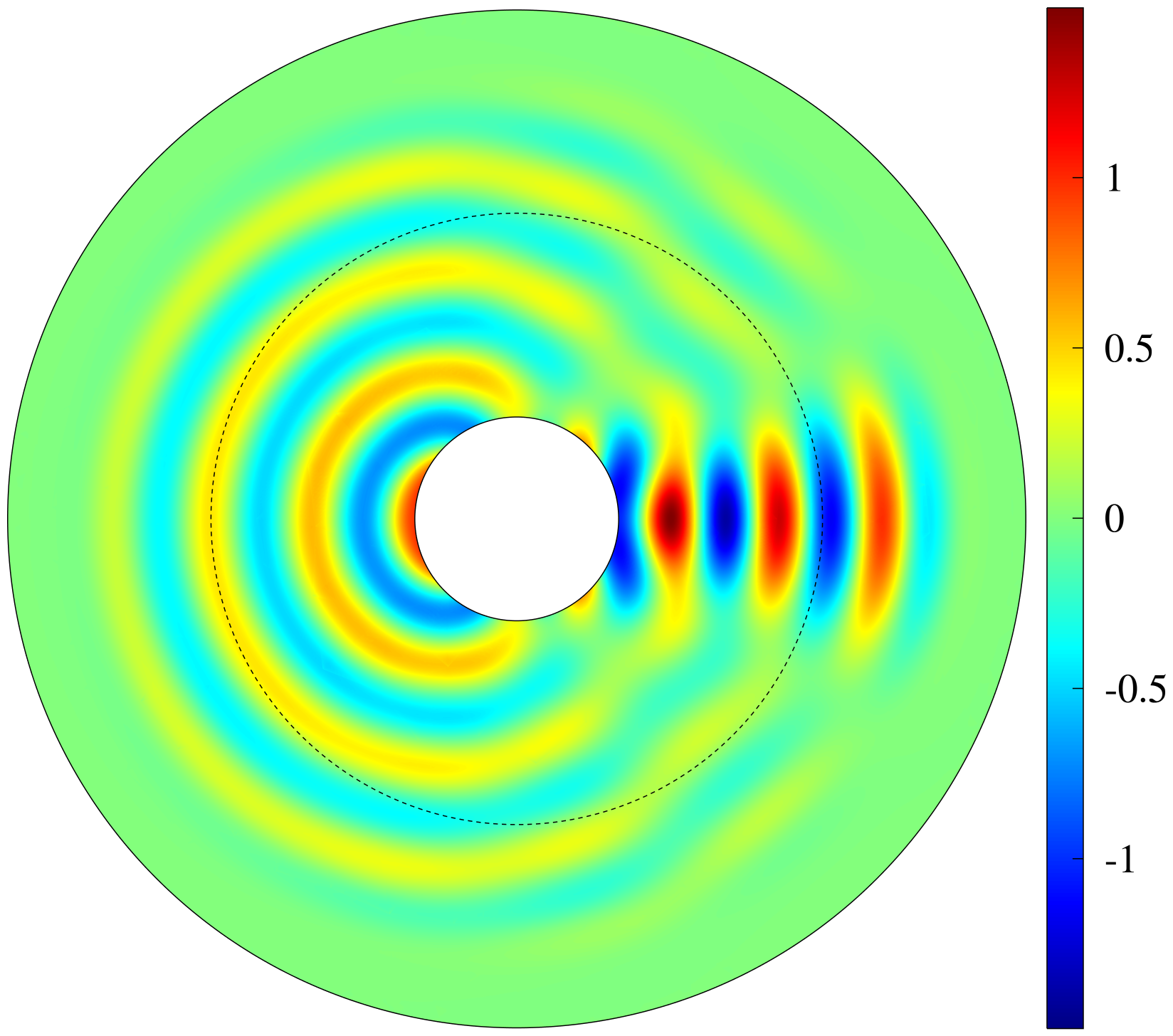}}
	\subfigure[Im($u$)]{\includegraphics[width=0.33\textwidth]{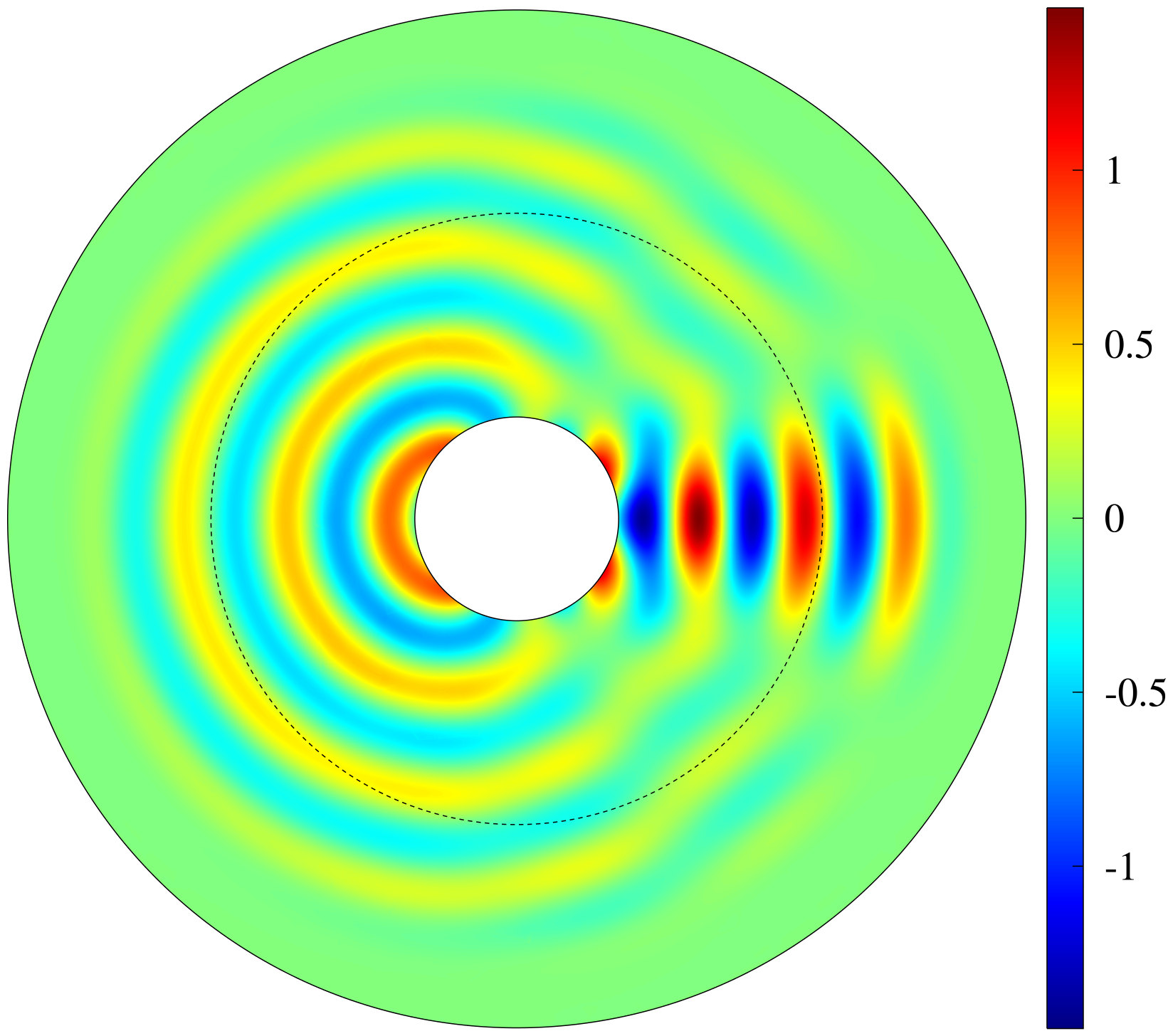}}
	\caption{Scattering by a sound-hard circle of radius $R$ with $\lambda=R$ - Real and imaginary parts of the scattered field using HDG--NEFEM with $p=4$ on the mesh of Figure~\ref{fig:circle meshes} (b).}
	\label{fig:circle solutionsLF}
\end{figure}

\begin{figure}[!tb]
	\centering
	\subfigure[Re($u$)]{\includegraphics[width=0.33\textwidth]{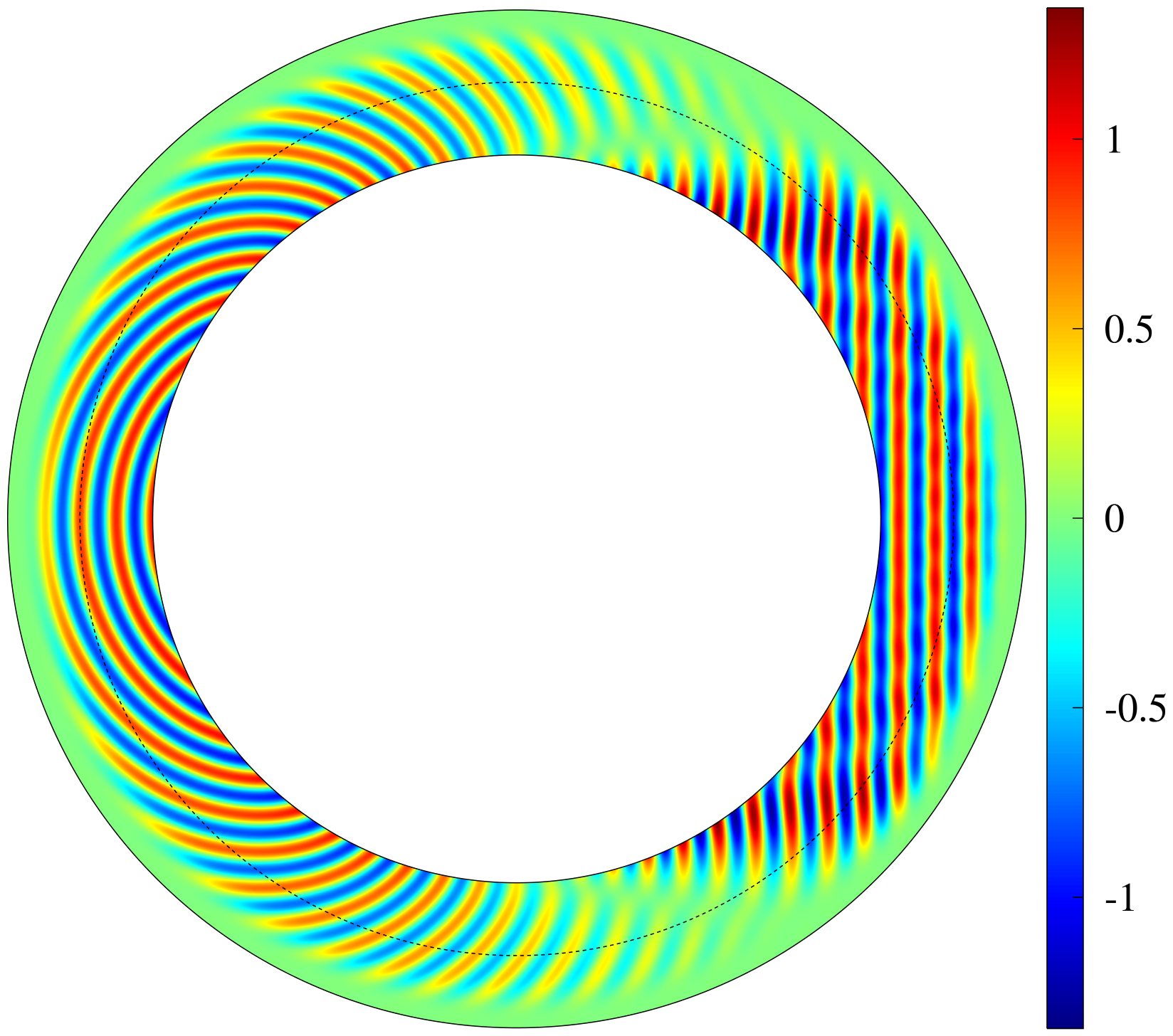}}
	\subfigure[Im($u$)]{\includegraphics[width=0.33\textwidth]{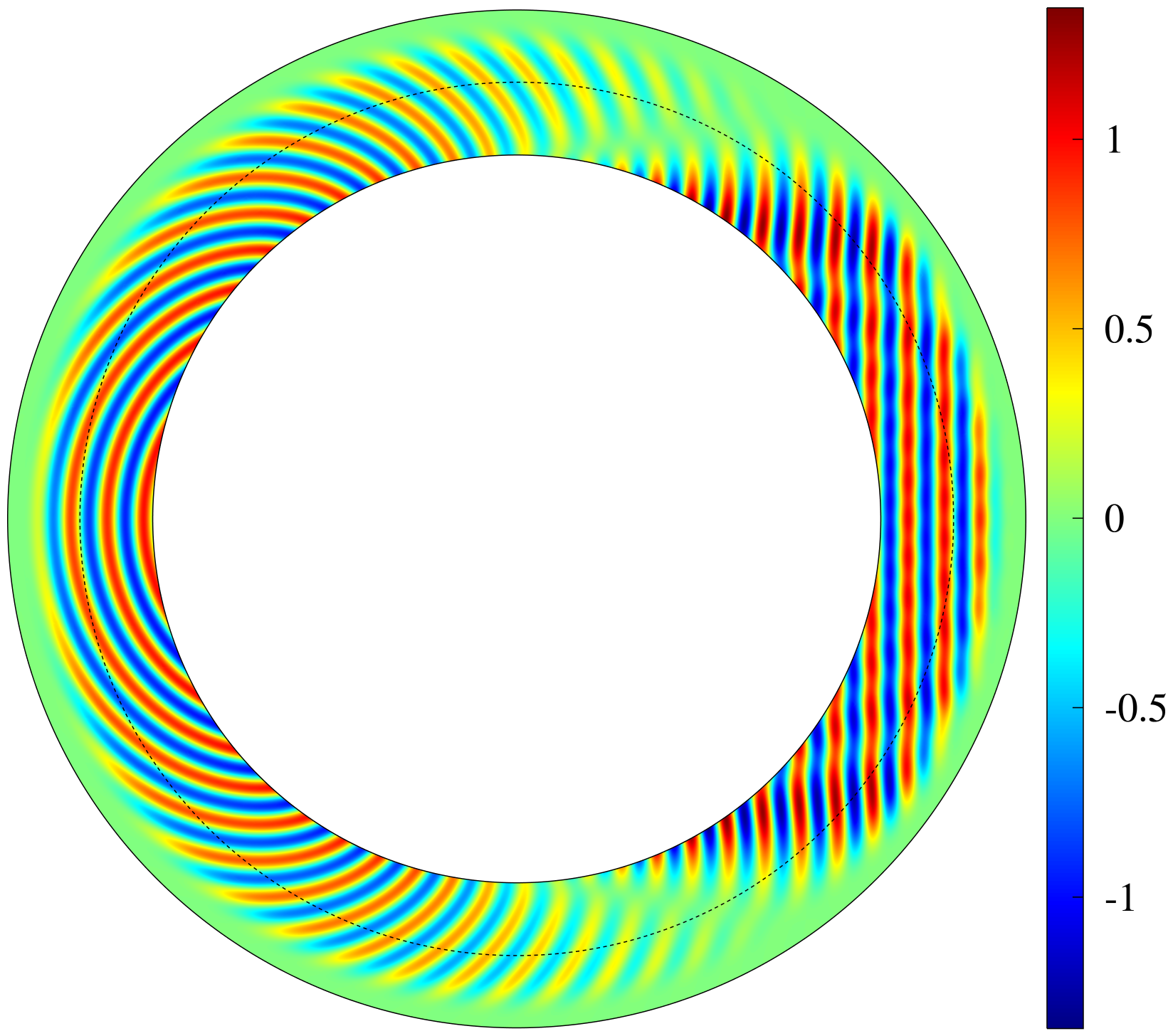}}
	\caption{Scattering by a sound-hard circle of radius $R$ with $\lambda=R/10$ - Real and imaginary parts of the scattered field using HDG--NEFEM with $p=4$ on the mesh of Figure~\ref{fig:circle meshes} (d).}
	\label{fig:circle solutionsHF}
\end{figure}

Figures~\ref{fig:circle solutionsLF} and ~\ref{fig:circle solutionsHF} display the real and imaginary parts of the scattered field for the low- and high-frequency problems, respectively.
In both cases the second level of mesh refinement is used with a uniform degree of approximation $p=4$. The discontinuous line depicts the interface between the physical domain and the PML, illustrating the absorption of the scattered field within the PML that prevents the non-physical reflections in the artificial far-field boundary.

\begin{figure}[!tb]
	\centering
	\subfigure[$\lambda=R$]      {\includegraphics[width=0.4\textwidth]{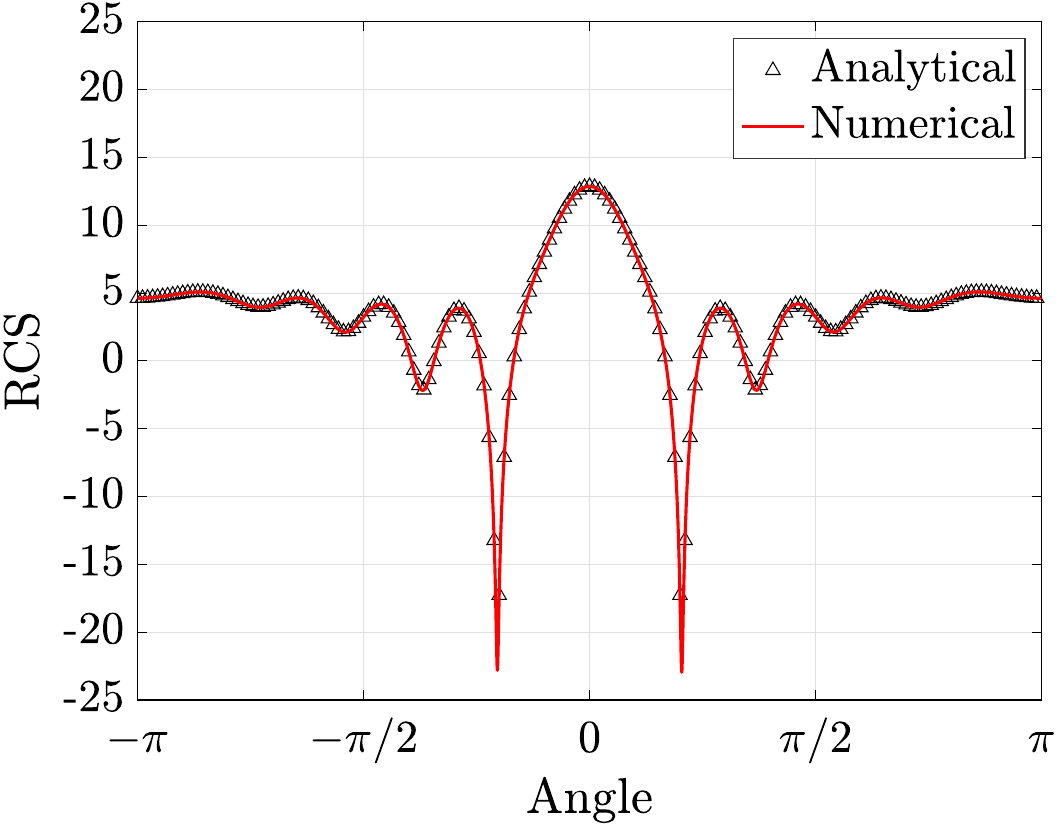}}
	\subfigure[$\lambda=R/10$]      {\includegraphics[width=0.4\textwidth]{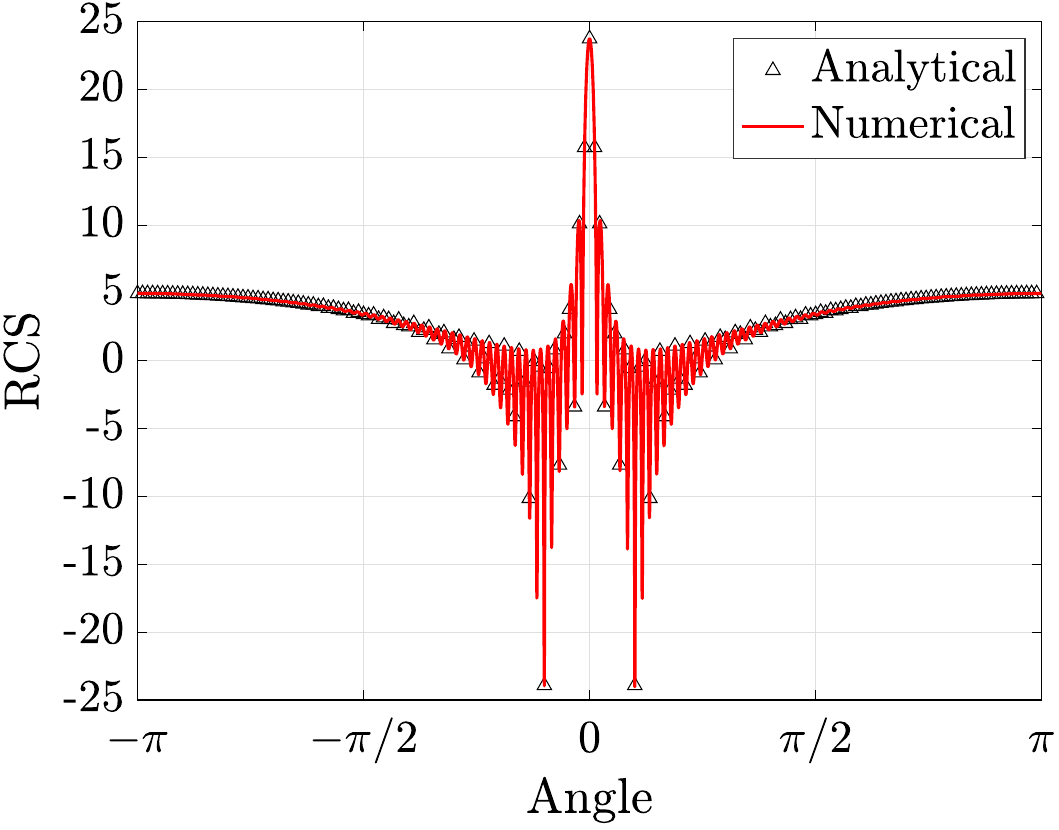}}
	\caption{Scattering by a sound-hard circle of radius $R$ - RCS on the second level of mesh refinement with $p=4$, compared to the exact solution.}
	\label{fig:Circle_RCS}
\end{figure}

The corresponding RCS for both simulations is depicted in Figure~\ref{fig:Circle_RCS} and compared to its exact value, illustrating the agreement between the numerical and analytical results.

%%%%%%%%%%%%%%%%%%%%%%%%%%%%%%%%%%%%%%%%%%%%%%%%%%%%%%%%%%%%%%%%%%%%%%%%%%
\subsection{Influence of the HDG stabilisation}\label{sc:stabilisation}
%%%%%%%%%%%%%%%%%%%%%%%%%%%%%%%%%%%%%%%%%%%%%%%%%%%%%%%%%%%%%%%%%%%%%%%%%%

The stabilisation parameter introduced in the HDG formulation is known to have an important effect on the accuracy and stability of HDG methods~\cite{Jay-CGL:09,Cockburn-CDG:08,RS-SH:16,Tutorial-GSH:2020}. For wave propagation problems governed by the Helmholtz equation, the stabilisation parameter that minimises the HDG error in the wavenumber is known to be a purely imaginary number~\cite{Jay-GLOP-15,Jay-GSV-18}.

In this section, the accuracy of the numerical results is assessed using three metrics, namely the relative $\eltwo(\OmegaPhys)$ norm of the error in the field variables, $u$ and $\bq$, and the relative $\eltwo(-\pi,\pi)$ norm of the error in the RCS. In all cases, the error is computed with respect to the corresponding exact solution~\cite{BalanisBook}.

\begin{figure}[!t]
	\centering
	\subfigure[$u$]     {\includegraphics[width=0.32\textwidth]{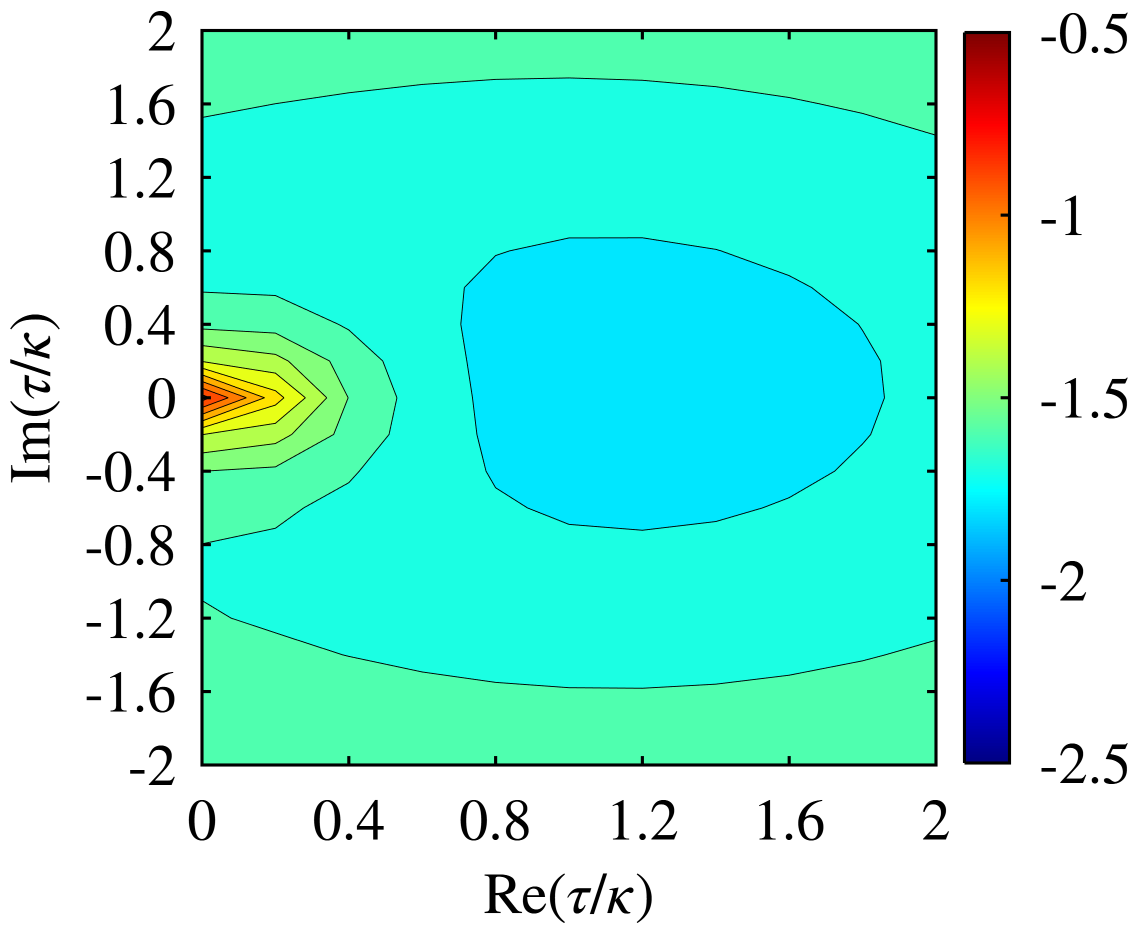}}
	\subfigure[$\bm{q}$]{\includegraphics[width=0.32\textwidth]{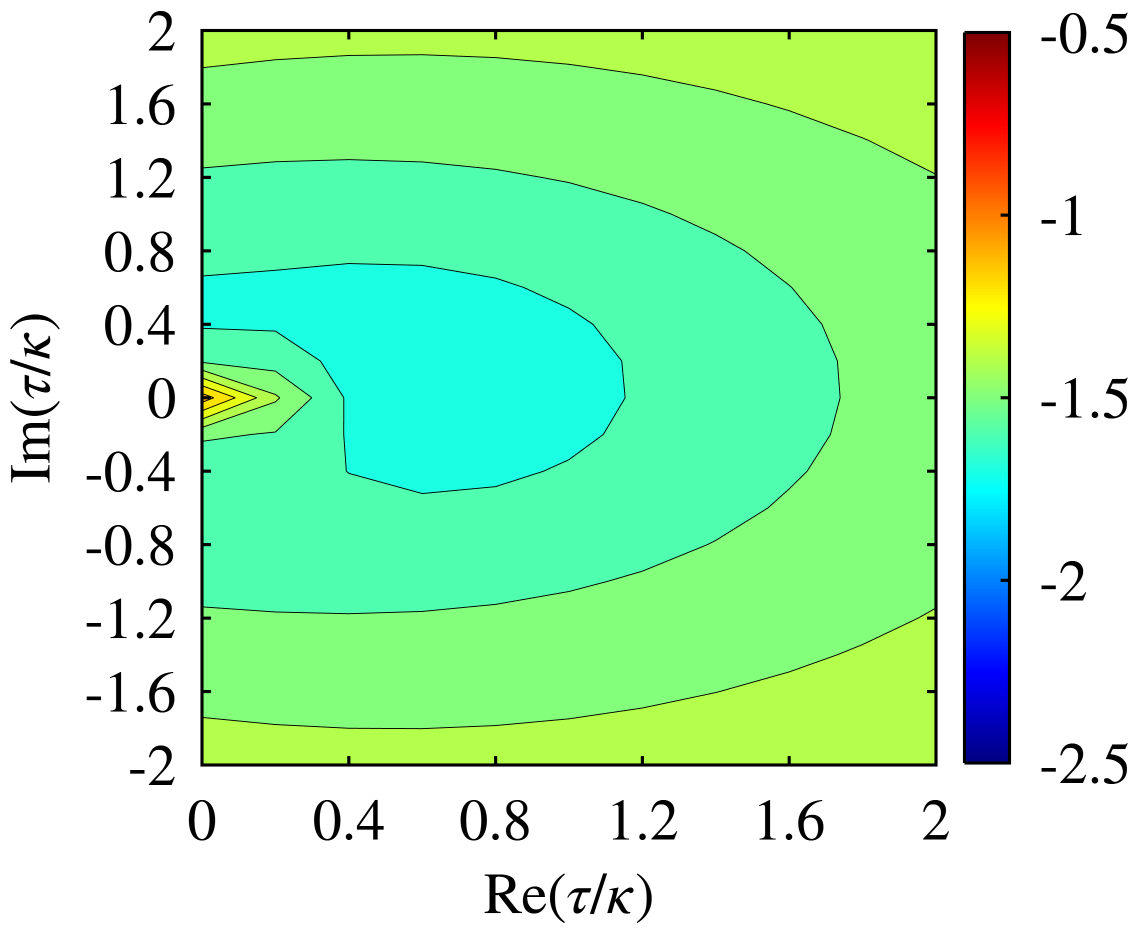}}
	\subfigure[RCS]     {\includegraphics[width=0.32\textwidth]{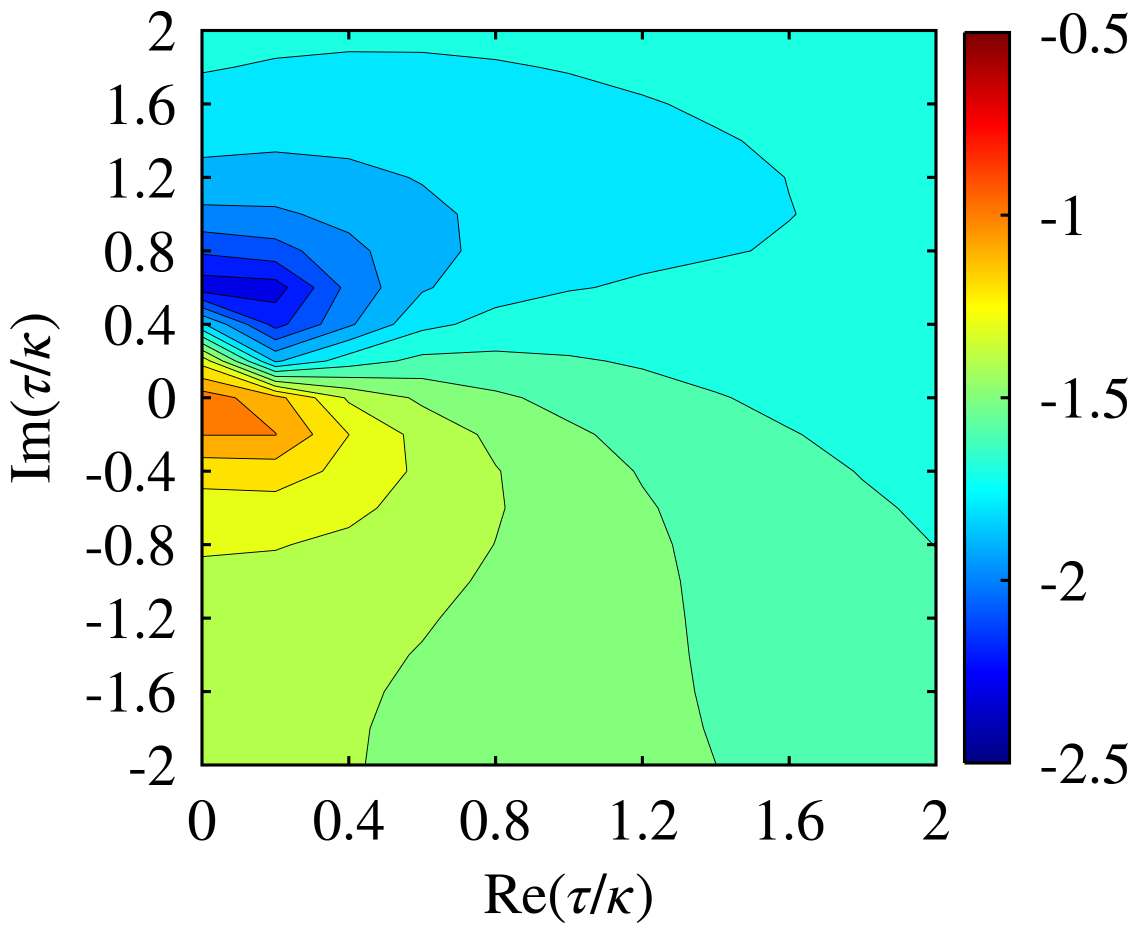}}
	\caption{Scattering by a sound-hard circle of radius  $R$ with $\lambda=R$ - Relative $\eltwo$ error in logarithmic scale, for different values of the stabilisation parameter $\tau$, using the fourth level of mesh refinement and $p=1$.}
	\label{fig:tau_Lambda1_H4P1}
\end{figure}

Figure~\ref{fig:tau_Lambda1_H4P1} shows the relative error of $u$, $\bm{q}$, and the RCS in logarithmic scale, using the fourth level of mesh refinement and $p = 1$.
The results reveal a marked difference between the sensitivity of the field variables and that of the RCS. The errors in $u$ and $\bq$ remain relatively constant over most of the parameter domain, except in the vicinity of $\tau=0$, where the errors increase. This is consistent with the role of the stabilisation parameter that controls the coupling between the primal, mixed, and hybrid variables. When the stabilisation becomes too small, the local problems become poorly conditioned, losing the properties needed for a stable and accurate discretisation~\cite{Jay-CGL:09}.
Moreover, the error maps for $u$ and $\bq$ exhibit an approximately symmetric pattern with respect to the real axis. In contrast, the RCS error exhibits a pronounced asymmetry between the upper and lower half-planes of the complex stabilisation parameter. This difference indicates that the accuracy of the RCS cannot be inferred directly from the errors in the field variables. The imaginary part of $\tau$, including its sign, has a substantial influence on the RCS error. For this example, a purely imaginary stabilisation parameter near $\tau/\kappa=0.6i$ yields an error more than one order of magnitude smaller than that obtained with $\tau/\kappa=-0.6i$. This is attributed to the RCS being strongly dependent on the phase errors over the scatterer boundary.
\begin{figure}[!t]
	\centering
	\subfigure[$u$]     {\includegraphics[width=0.32\textwidth]{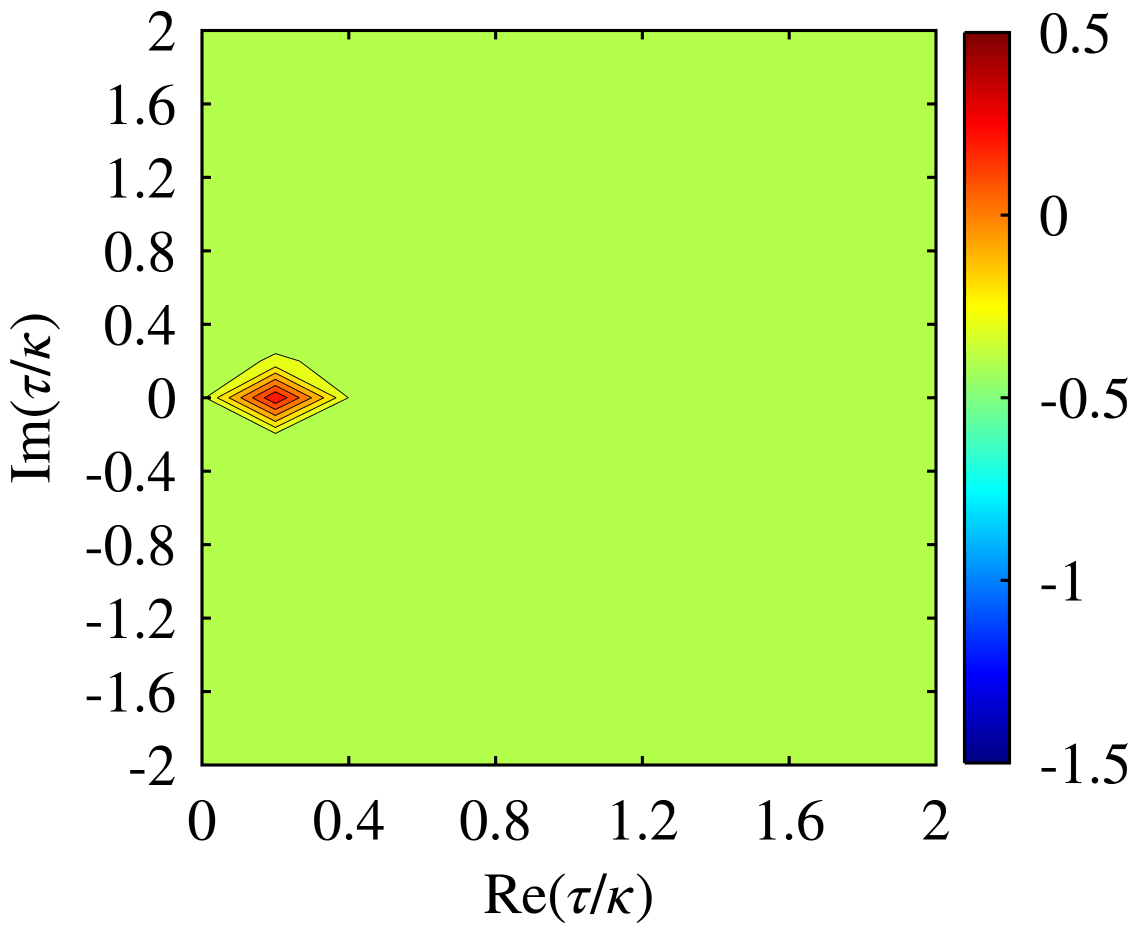}}
	\subfigure[$\bm{q}$]{\includegraphics[width=0.32\textwidth]{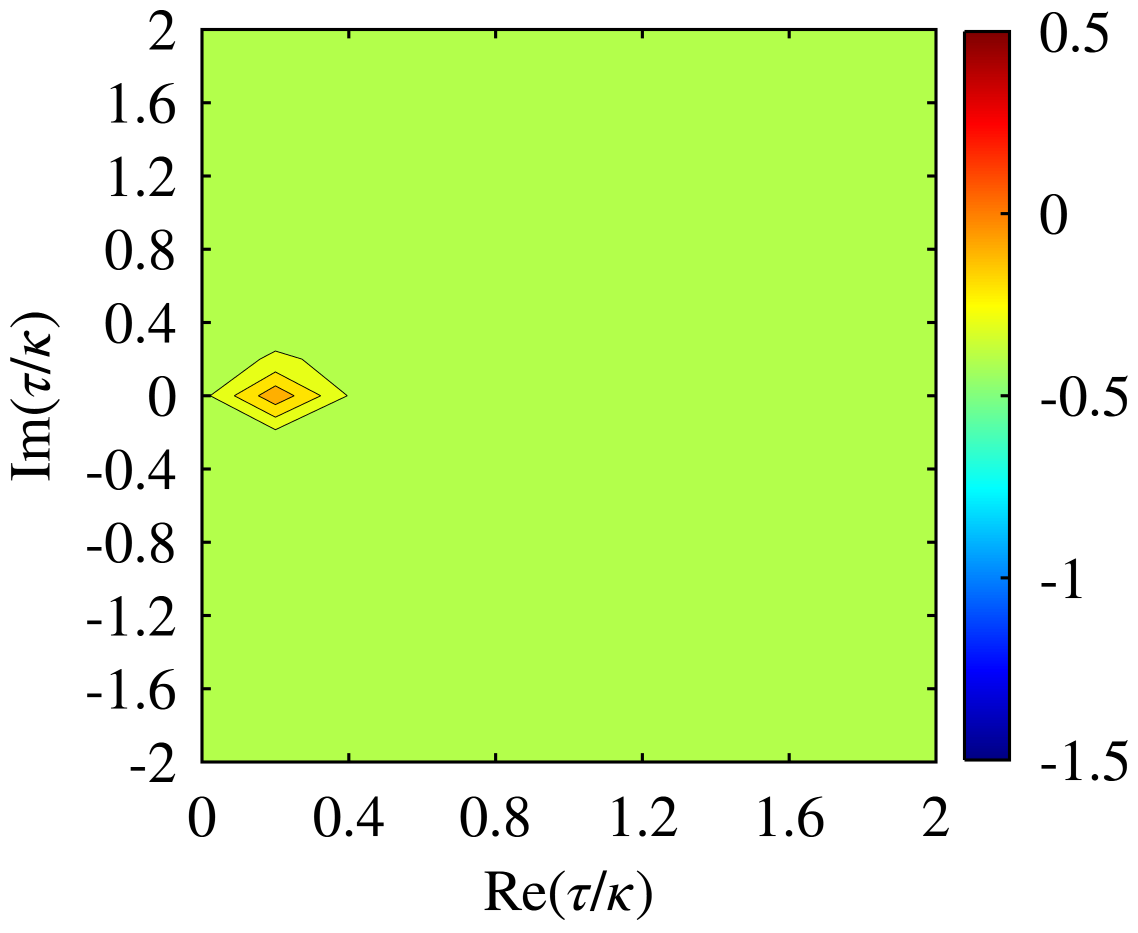}}
	\subfigure[RCS]     {\includegraphics[width=0.32\textwidth]{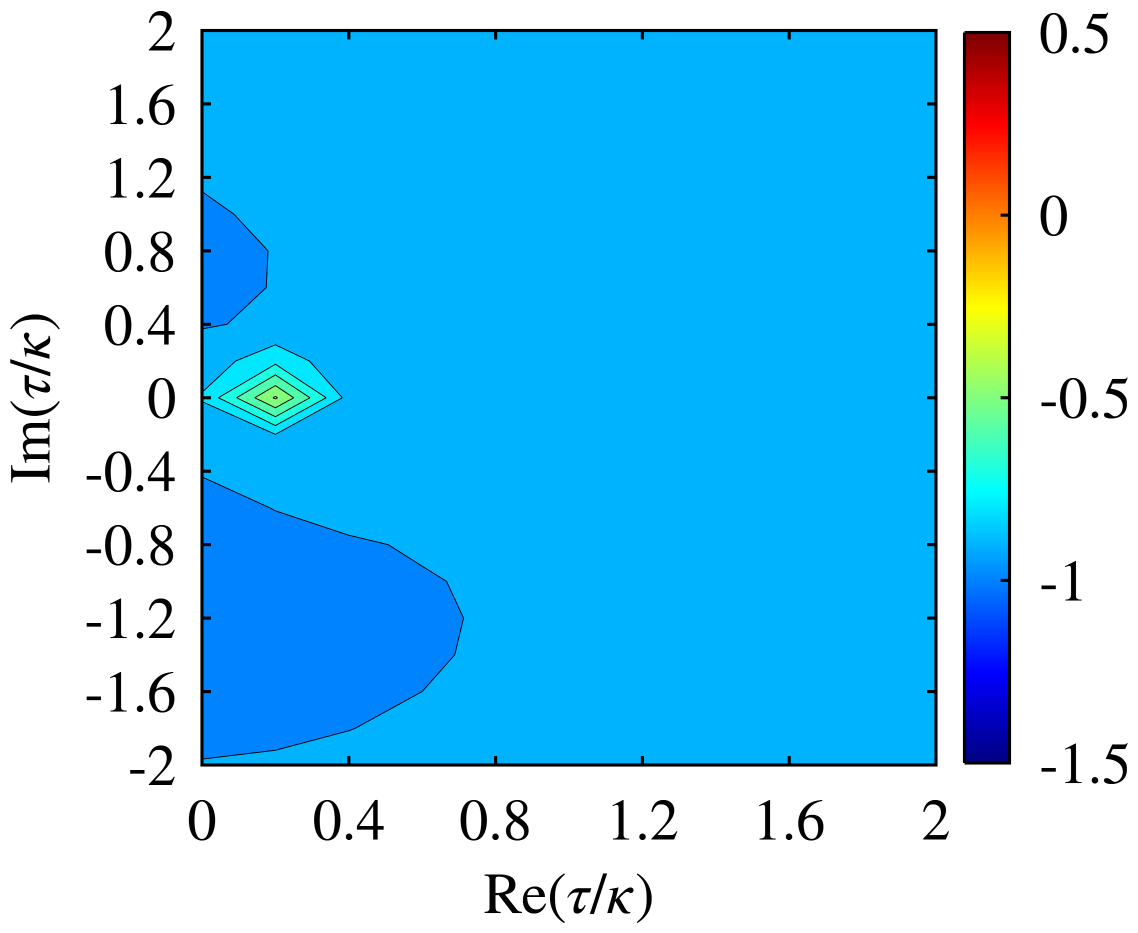}}
	\caption{Scattering by a sound-hard circle of radius $R$ with $\lambda=R$ - Relative $\eltwo$ error in logarithmic scale, for different values of the stabilisation parameter $\tau$, using the first level of mesh refinement and $p=4$.}
	\label{fig:tau_Lambda1_H1P4}
\end{figure}

To assess the influence of the spatial discretisation, the same study is performed on the coarsest mesh with $p=4$. The corresponding results are shown in Figure~\ref{fig:tau_Lambda1_H1P4}.
In this case, the errors in all three quantities increase substantially near the origin, whereas their variation over the remainder of the parameter domain is comparatively small.
These results suggest that the sensitivity of the numerical solution to the stabilisation parameter depends on the interaction between the parameter and the spatial discretisation. In particular, the high-order approximation considered here exhibits a broader region of relative insensitivity to $\tau$. 
It is also worth noting that the RCS error map shows a substantially more symmetric pattern, when compared to the low order approximation case in Figure~\ref{fig:tau_Lambda1_H4P1}. 

\begin{figure}[!tb]
	\centering
	\subfigure[Fourth mesh, $p=1$]{\includegraphics[width=0.32\textwidth]{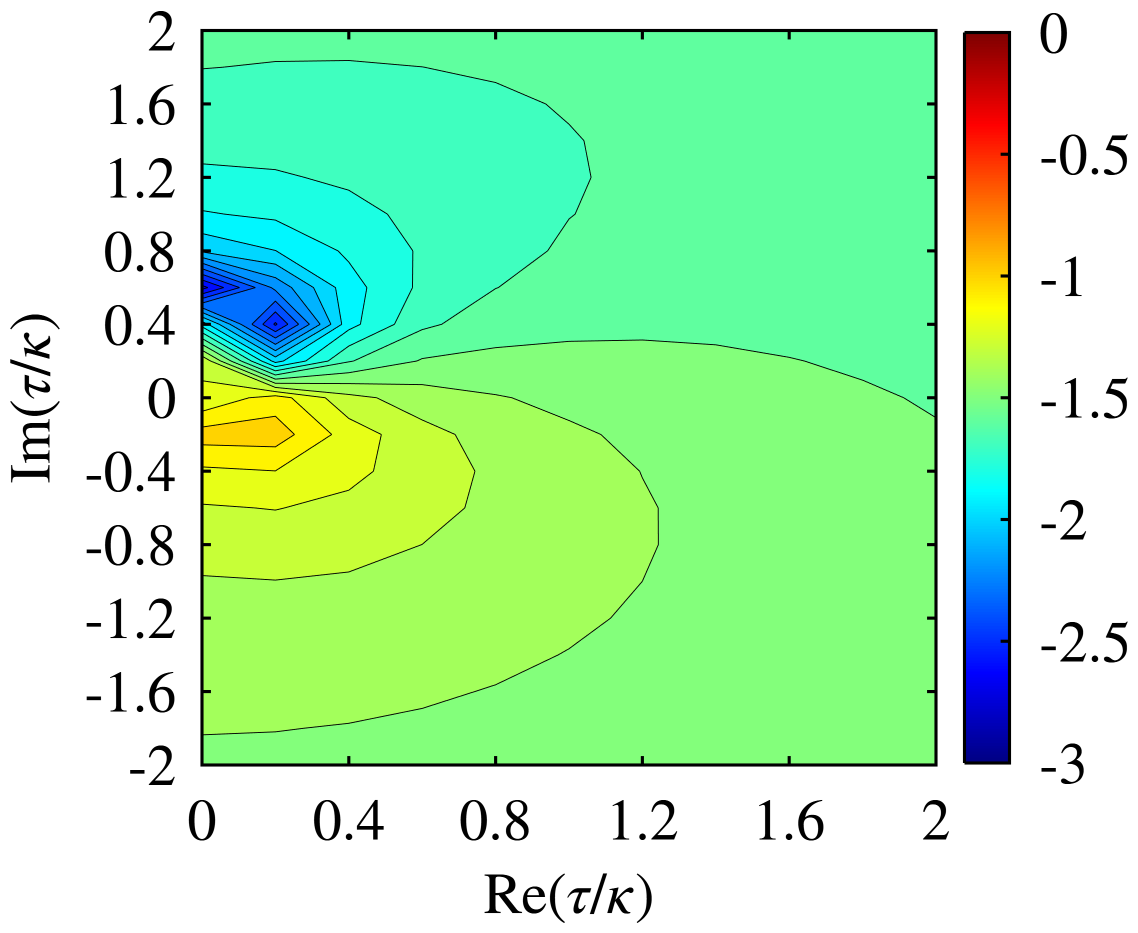}}
	\subfigure[First mesh, $p=4$] {\includegraphics[width=0.32\textwidth]{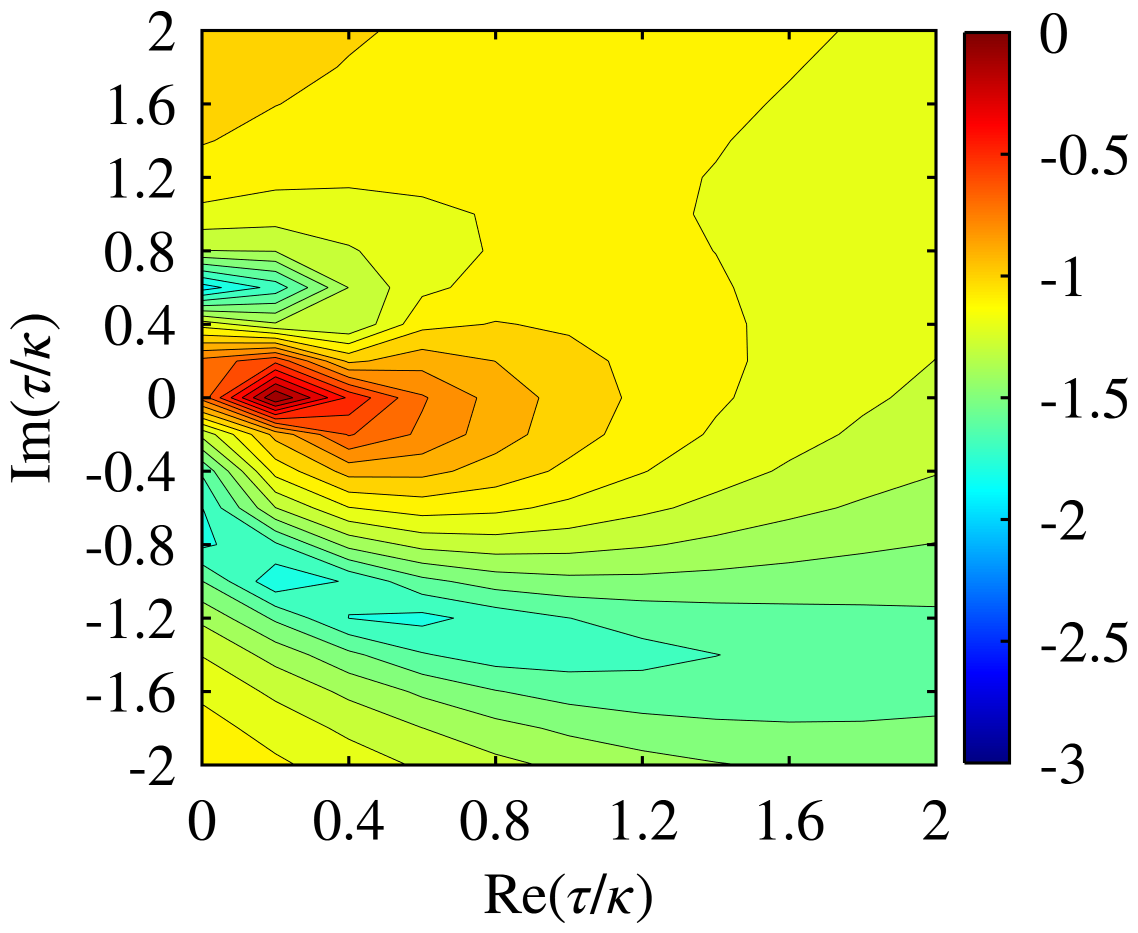}}	
	\caption{Scattering by a sound-hard circle of radius $R$ with $\lambda=R/10$ - Relative $\eltwo(-\pi,\pi)$ error of the RCS in logarithmic scale, for two different spatial discretisations.}
	\label{fig:tau_Lambda0p1}
\end{figure}

The influence of the incident-wave frequency is further examined in Figure~\ref{fig:tau_Lambda0p1}, which compares the RCS error distributions for the two spatial discretisations when the radius of the cylinder is equal to 10 wavelengths. 
The qualitative differences between the low- and high-order approximations persist: the low-order discretisation exhibits a pronounced asymmetry, whereas the high-order discretisation partially reduces such a feature of the error distribution.  Furthermore,  the value of the stabilisation $\tau/\kappa=0.6i$, which provided the most accurate results in the low-frequency case, also provides the most accurate results in this example. This value of the stabilisation is henceforth adopted for all numerical examples in the remaining of this work. 

For brevity, the error distributions for the primal and mixed variables in the second configuration are omitted, as their qualitative behaviour is similar to that observed for the low-frequency example.

%%%%%%%%%%%%%%%%%%%%%%%%%%%%%%%%%%%%%%%%%%%%%%%%%%%%%%%%%%%%%%%%%%%%%%%%%%
\subsection{Influence of the PML parameters}\label{sc:PML}
%%%%%%%%%%%%%%%%%%%%%%%%%%%%%%%%%%%%%%%%%%%%%%%%%%%%%%%%%%%%%%%%%%%%%%%%%%

A critical aspect of scattering problems involving PML is the use of tuned parameters to minimise the reflection of the outgoing waves. This  usually entails choosing the minimum distance from the scatterer to the PML, the thickness of the PML, and the numerical parameters $\sigma_0$ and $m$ that define the absorption function $\sigma_\text{PML}$ in~\eqref{eq:sigmaPML}.

In this section, numerical experiments illustrate the effect of the parameters $\sigma_0$ and $m$, as previous works have shown their dependence on the numerical scheme used for discretisation~\cite{modave2014optimizing}.
In particular, $\sigma_0$ is defined in terms of $\RPML$, $\RPhys$, $m$, and $\gamma$ as
\begin{equation}\label{eq:sigmaZero}
\sigma_0 = \frac{(m+1)\gamma}{2(\RPML-\RPhys)} .
\end{equation}

\begin{figure}[!tb]
	\centering
	\subfigure[Mesh 4, $p{=}1$, $\lambda{=}R$]  {\includegraphics[width=0.24\textwidth]{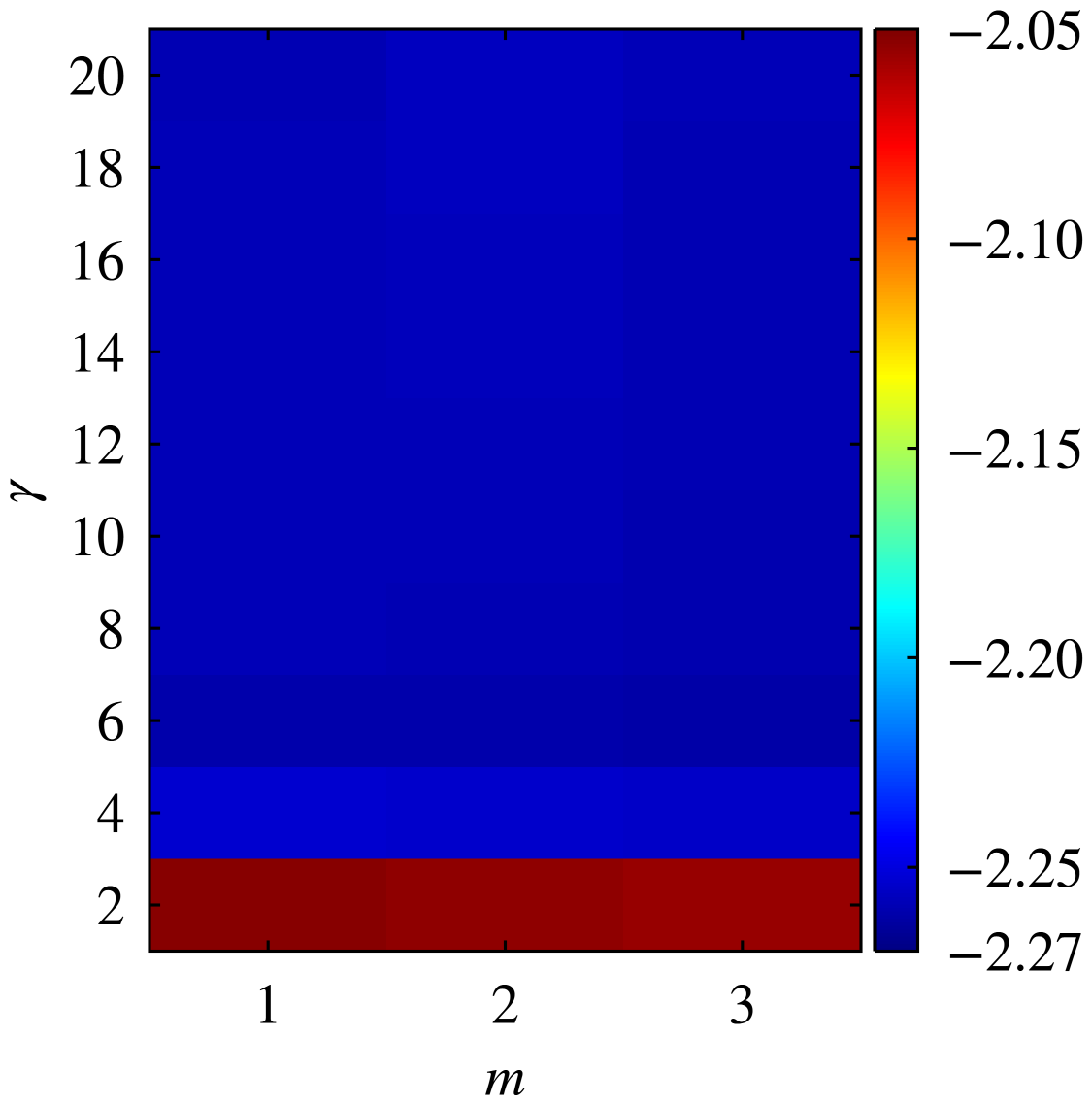}}
	\subfigure[Mesh 1, $p{=}4$, $\lambda{=}R$]   {\includegraphics[width=0.24\textwidth]{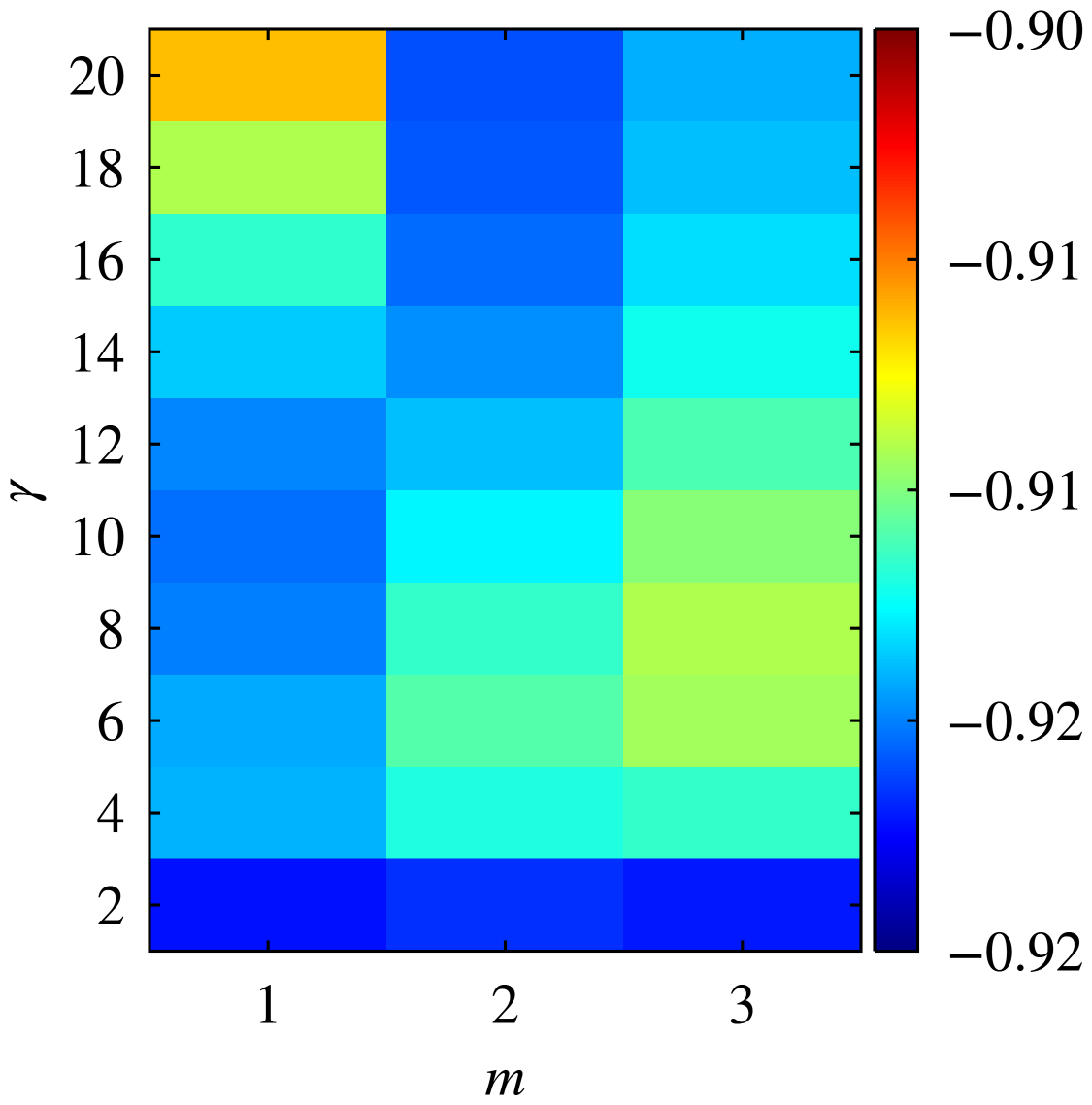}}
	\subfigure[Mesh 4, $p{=}1$, $\lambda{=}R/10$]{\includegraphics[width=0.24\textwidth]{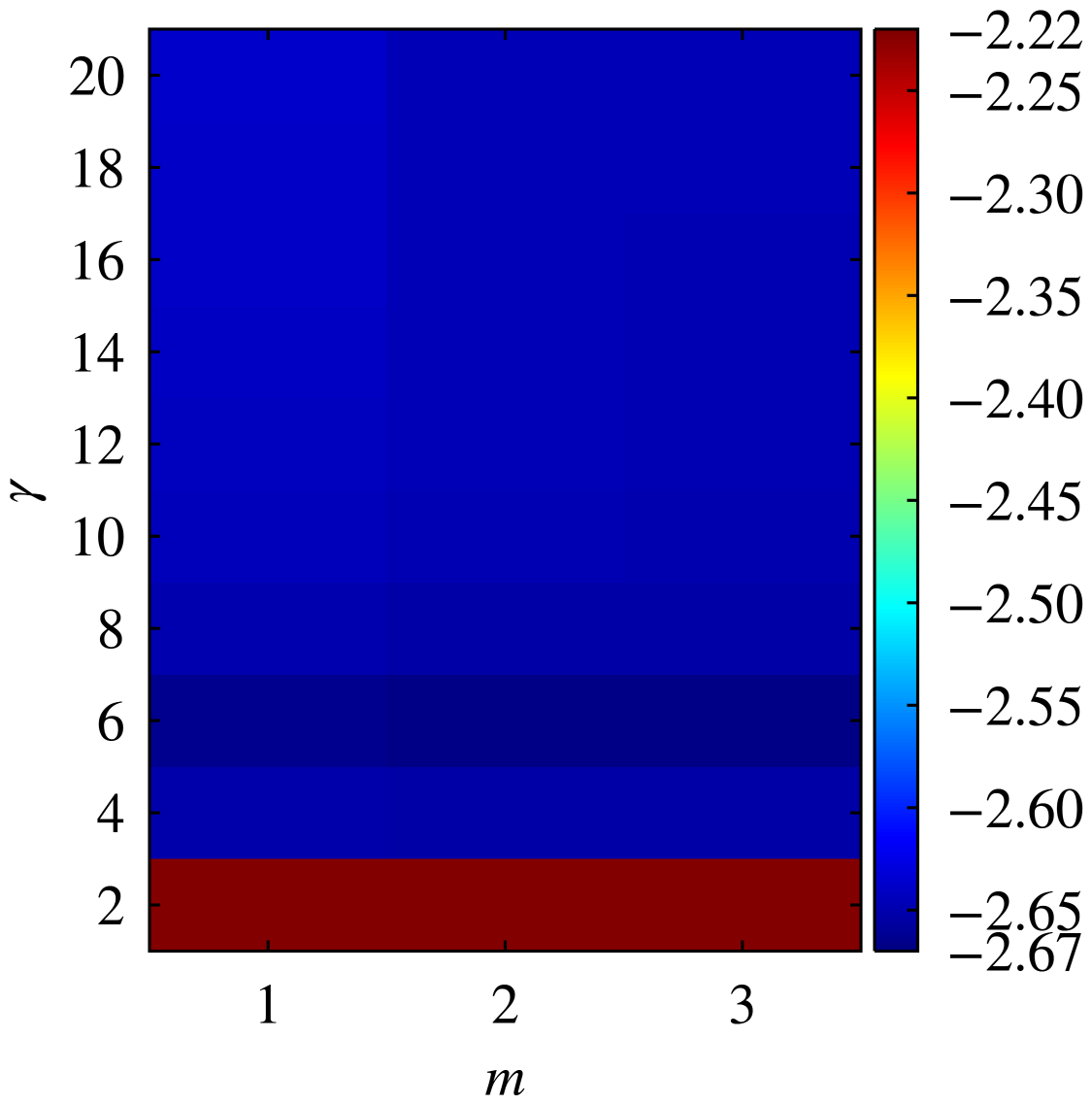}}
	\subfigure[Mesh 1, $p{=}4$, $\lambda{=}R/10$] {\includegraphics[width=0.24\textwidth]{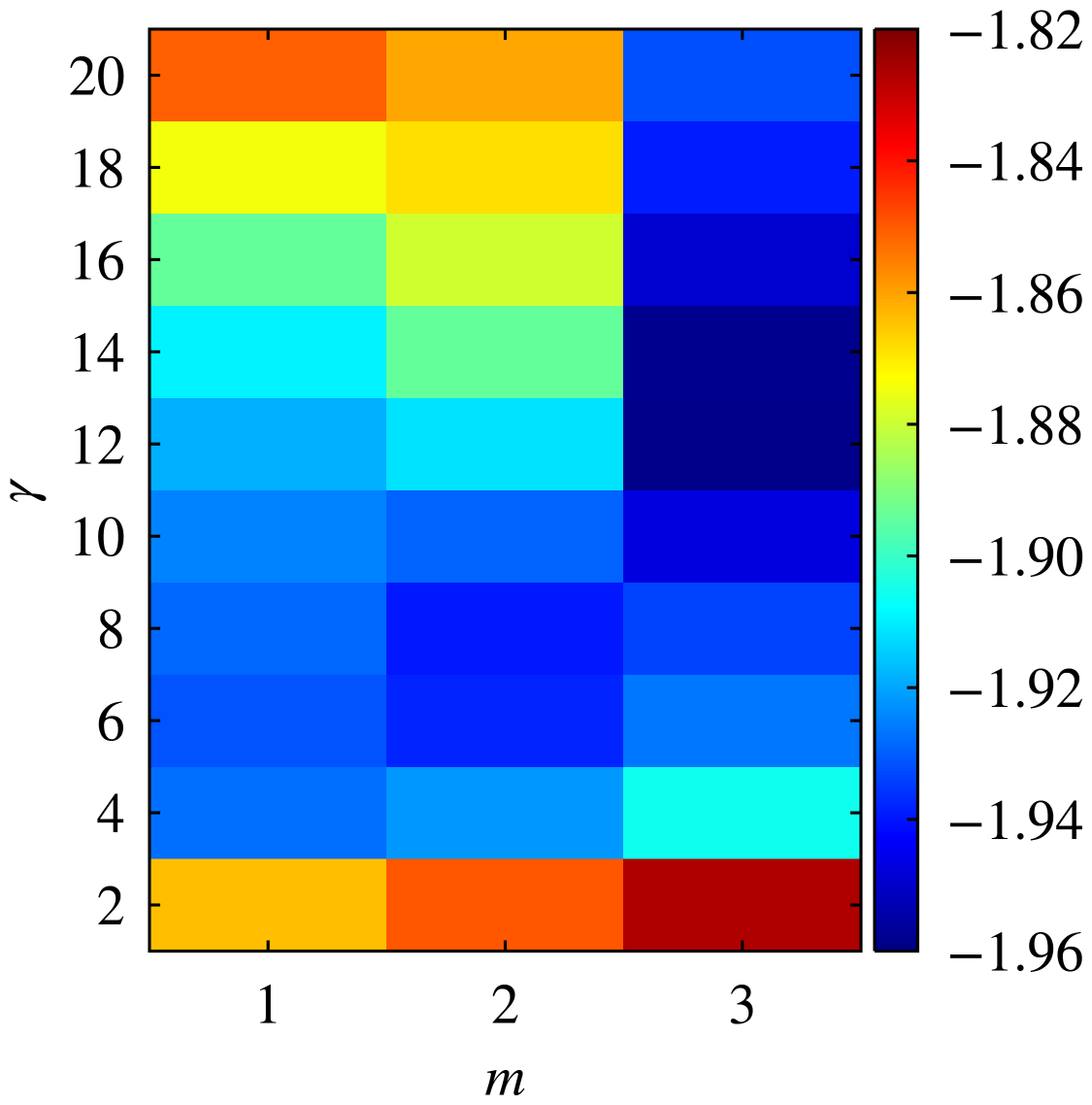}}
	\caption{Scattering by a sound-hard circle of radius $R$ - Relative $\eltwo(-\pi,\pi)$ error of the RCS in logarithmic scale, for different values of the PML parameters $m$ and $\gamma$.}
	\label{fig:PML_parameters}
\end{figure}

Figure~\ref{fig:PML_parameters} displays the relative $\eltwo(-\pi,\pi)$ norm of the RCS error, in logarithmic scale, for different values of the PML parameters $m$ and $\gamma$, for two spatial discretisations and two scattering configurations. 
The colour scales have been selected independently for each panel to highlight variations within each parameter domain as the objective is not to compare the accuracy of the different panels.
For the low-frequency problem, with $\lambda=R$, the error exhibits a relatively weak dependence on the PML parameters for both discretisations, with small variations from $10^{-2.27}$ to $10^{-2.05}$ on the fourth mesh with $p=1$, while remaining approximately constant at $10^{-0.9}$ for the first mesh with $p=4$.
In the high-frequency regime, corresponding to $\lambda=R/10$, the PML parameters have a more noticeable influence on the RCS error when low-order approximations are used, with errors ranging from $10^{-2.67}$ to $10^{-2.22}$. 
In particular, a pronounced increase in the error occurs for the smallest values of $\gamma$, irrespective of $m$. This indicates that avoiding insufficient absorption at the lower end of the tested range is more important than fine-tuning the exponent $m$. For the high-order approximation, the RCS error exhibits a weak dependence on both parameters, similar to the one observed for the low-frequency configuration, with a small variability within the range $[10^{-1.96}, 10^{-1.82}]$.

Additional numerical experiments indicate that the errors in the primal and mixed variables are comparatively insensitive to the PML absorption parameters across the investigated configurations. The dependence on these parameters is therefore more evident in the RCS error than in the errors of the field variables. This reinforces the importance of assessing the accuracy of the quantity of interest directly, since the behaviour of the field-variable errors alone may not fully characterise the sensitivity of the computed scattering response.

Unlike several schemes where careful PML optimisation is essential~\cite{modave2014optimizing}, the HDG discretisation appears relatively robust with respect to PML parameter selection. In the remainder of the paper, the values $m=3$ and $\gamma=20$ are used for all simulations. This choice provides a consistent PML configuration while avoiding the low-absorption regime associated with larger errors in the experiments considered.

%%%%%%%%%%%%%%%%%%%%%%%%%%%%%%%%%%%%%%%%%%%%%%%%%%%%%%%%%%%%%%%%%%%%%%%%%%
\section{Comparison of isoparametric HDG and HDG--NEFEM}\label{sc:isoNEFEM}
%%%%%%%%%%%%%%%%%%%%%%%%%%%%%%%%%%%%%%%%%%%%%%%%%%%%%%%%%%%%%%%%%%%%%%%%%%

In this section, a set of numerical experiments is considered to compare the performance of the HDG formulation with isoparametric elements and NEFEM and illustrate some of the benefits of using an exact geometric description of the domain. 
Table~\ref{tab:dataSim} reports the information on the computational domains used for the test cases, including the characteristic length $L$, the minimum distance $\dPML$ from the scatterer to the PML, and the PML thickness $\RPML-\RPhys$. The latter two are usually selected based on the wavelength $\lambda$ of the incident wave~\cite{sevilla2014use,marchner2024improved}.
\begin{table}[tb]
\centering
\caption{Computational setups - Characteristic length, wavelength, domain radii, minimum distance from the scatterer to the PML, and PML thickness.}
\small
\setlength{\tabcolsep}{2pt}
\begin{tabular*}{\linewidth}{@{\extracolsep{\fill}}lccccccc@{}}
\toprule
Scatterer & $L$ & $\lambda$ & $\RPhys$ & $\RPML$ &
$\dPML$ & $\RPML{-}\RPhys$ & Section \\
\midrule
Circle & $R{=}1$ & $1\;(R)$ & $3$ & $5$ & $2\;(2\lambda)$ & $2\;(2\lambda)$ & \ref{sc:circle} \\
Circle & $R{=}1$ & $0.1\;(R/10)$ & $1.2$ & $1.4$ & $0.2\;(2\lambda)$ & $0.2\;(2\lambda)$ & \ref{sc:circle} \\
\addlinespace
RAE2822 & $\chord{=}1$ & $1\;(\chord)$ & $2.5$ & $4.5$ & $2\;(2\lambda)$ & $2\;(2\lambda)$ & \ref{sc:rae} \\
RAE2822 & $\chord{=}1$ & $0.5\;(\chord/2)$ & $2.5$ & $4.5$ & $2\;(4\lambda)$ & $2\;(4\lambda)$ & \ref{sc:rae} \\
\addlinespace
Satellite & --- & $0.2\;(1/5)$ & $1.3$ & $1.6$ & ${\approx}0.22\;(1.08\lambda)$ & $0.3\;(1.5\lambda)$ & \ref{sc:satellite} \\
\bottomrule
\label{tab:dataSim}
\end{tabular*}
\end{table}

The numerical data corresponding to the RAE2822 aerofoil and satellite examples are available in the accompanying dataset~\cite{Zenodo-FFGS-26-data}.

%%%%%%%%%%%%%%%%%%%%%%%%%%%%%%%%%%%%%%%%%%%%%%%%%%%%%%%%%%%%%%%%%%%%%%%%%%
\subsection{Scattering by a circle}\label{sc:circle}
%%%%%%%%%%%%%%%%%%%%%%%%%%%%%%%%%%%%%%%%%%%%%%%%%%%%%%%%%%%%%%%%%%%%%%%%%%

The first experiment considers the scattering of a plane wave by a sound-hard circle, as detailed in the previous section. The objective is to assess the optimal convergence properties of isoparametric HDG and HDG--NEFEM formulations for a problem with a known analytical solution.
\begin{figure}[!tb]
	\centering
	\subfigure[$u$]      {\includegraphics[width=0.32\textwidth]{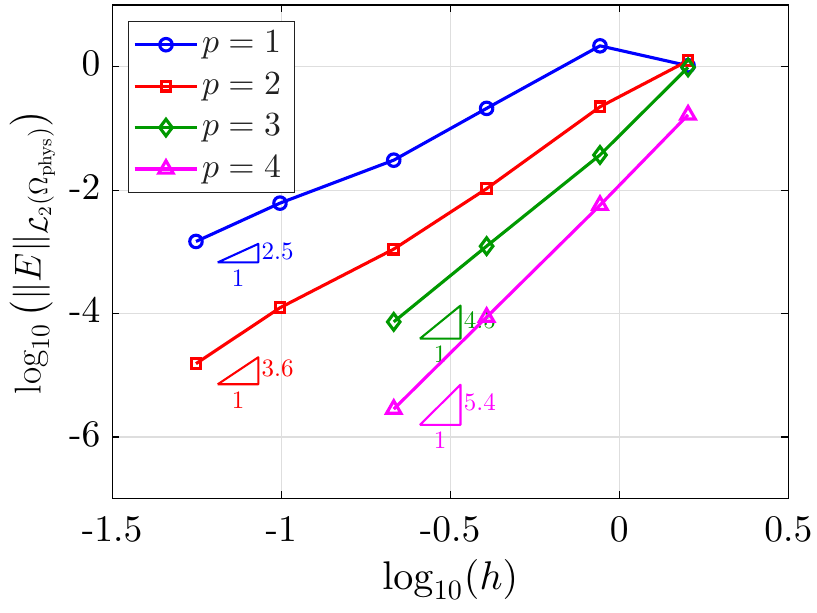}}
	\subfigure[$\bm{q}$] {\includegraphics[width=0.32\textwidth]{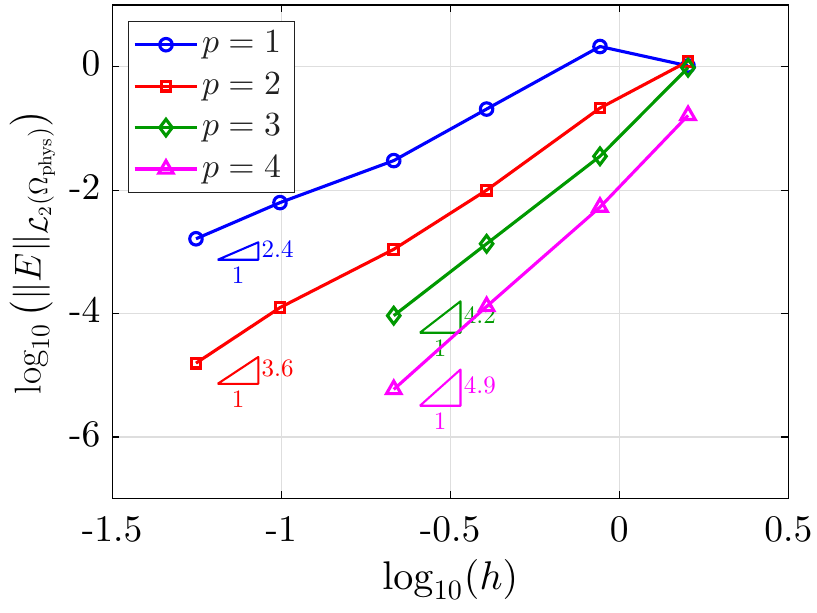}}
	\subfigure[$u^\star$]{\includegraphics[width=0.32\textwidth]{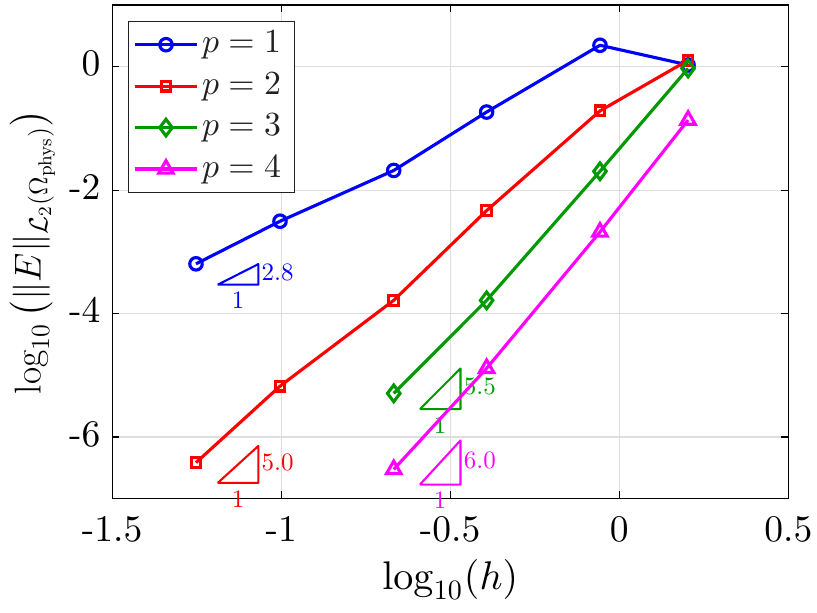}}
	\caption{Scattering by a sound-hard circle of radius $R$ with $\lambda=R$ - $h$-convergence of the relative error, measured in the $\eltwo(\OmegaPhys)$ norm, for isoparametric HDG.}
	\label{fig:hConv_Iso_Lambda1}
\end{figure}
\begin{figure}[!tb]
	\centering
	\subfigure[$u$]      {\includegraphics[width=0.32\textwidth]{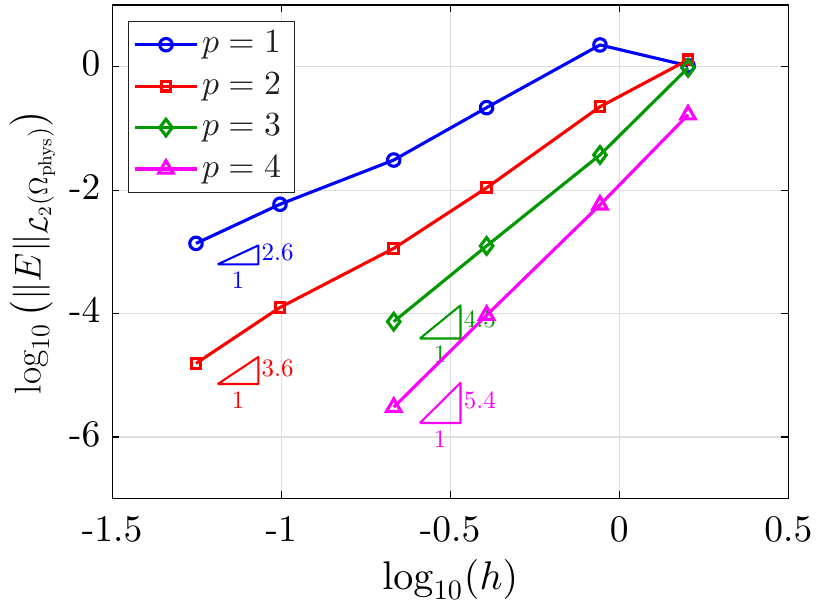}}
	\subfigure[$\bm{q}$] {\includegraphics[width=0.32\textwidth]{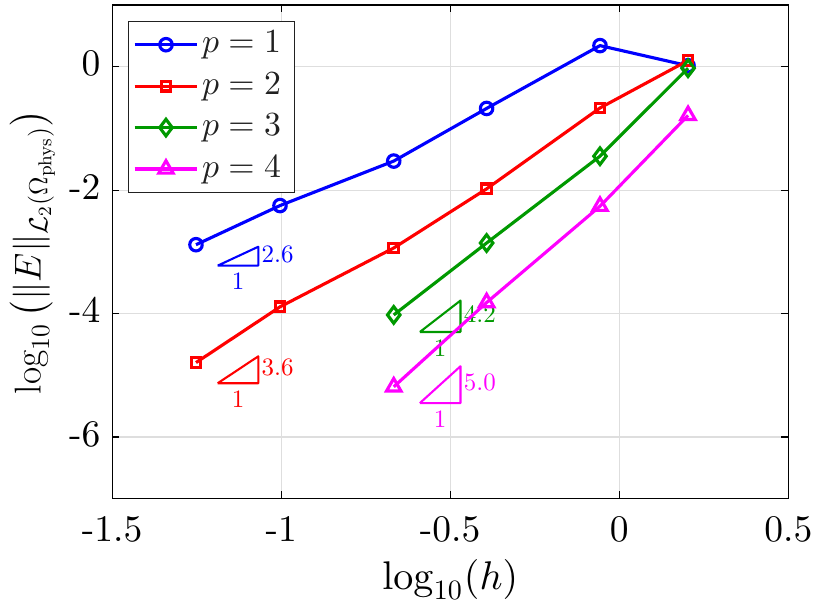}}
	\subfigure[$u^\star$]{\includegraphics[width=0.32\textwidth]{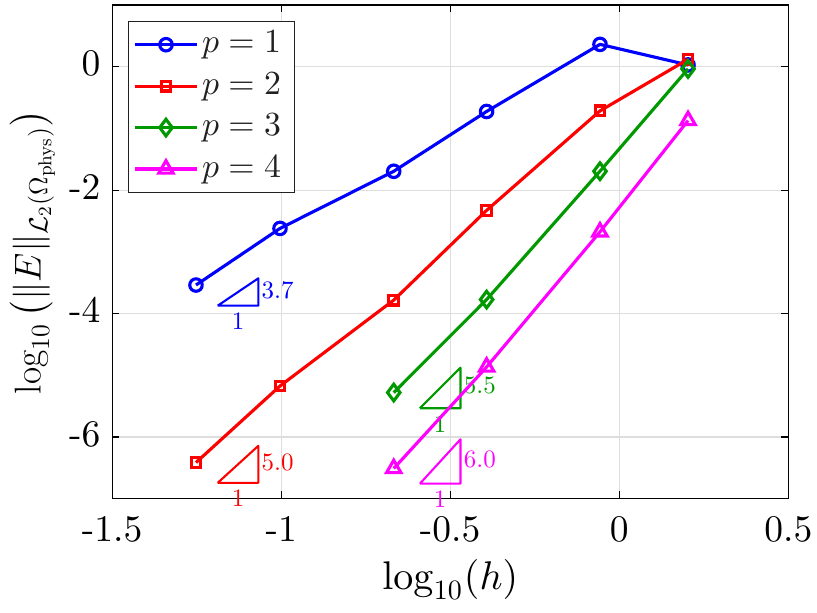}}
	\caption{Scattering by a sound-hard circle of radius $R$ with $\lambda=R$ - $h$-convergence of the relative error, measured in the $\eltwo(\OmegaPhys)$ norm, for HDG--NEFEM.}
	\label{fig:hConv_NEFEM_Lambda1}
\end{figure}

The results of the mesh convergence analysis for the low-frequency case, where the incident wavelength is equal to the radius of the circle, are shown in Figures~\ref{fig:hConv_Iso_Lambda1} and ~\ref{fig:hConv_NEFEM_Lambda1} for isoparametric HDG and HDG--NEFEM, respectively. 
The plots show the relative error of $u$, $\bq$ and $u^\star$ in the $\eltwo(\OmegaPhys)$ norm as a function of the characteristic element size $h$, for a degree of approximation ranging from $p=1$ to $p=4$.  In all cases, the errors associated with $u$ and $\bq$ converge at approximately the optimal rate of $p+1$, with some cases exhibiting a slightly faster rate. The postprocessed solution, $u^\star$, generally achieves the expected superconvergence rate of $p+2$, but a slight deterioration is observed for isoparametric elements with $p=1$.

The most notable difference between isoparametric HDG and HDG--NEFEM is observed for the lowest-order approximation with $p=1$. Isoparametric elements show an optimal rate of convergence for the error of $u$ and $\bq$, with rates 2.5 and 2.4 slightly above the expected rate. However, the rate of convergence of the postprocessed variable $u^\star$ is 2.8, slightly below the expected rate. The results indicate that geometric approximation can become the dominant error source before the asymptotic discretisation regime is reached. By eliminating geometric approximation errors, HDG--NEFEM allows the expected superconvergence properties to be fully realised. 

\begin{figure}[!tb]
	\centering
	\subfigure[$u$]      {\includegraphics[width=0.32\textwidth]{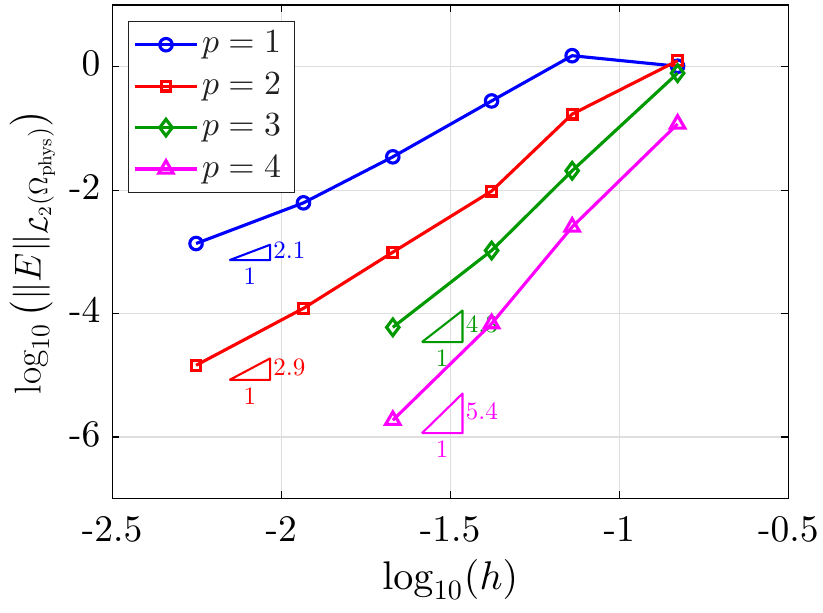}}
	\subfigure[$\bm{q}$] {\includegraphics[width=0.32\textwidth]{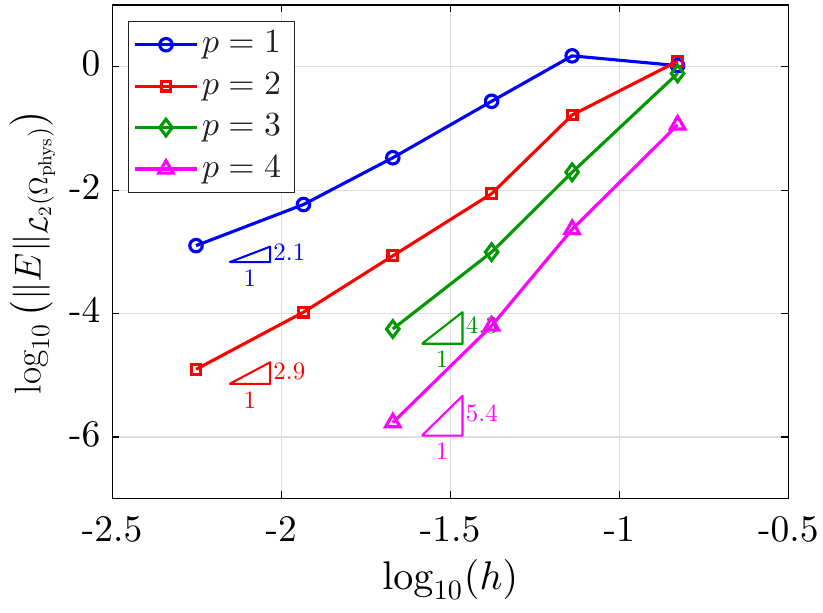}}
	\subfigure[$u^\star$]{\includegraphics[width=0.32\textwidth]{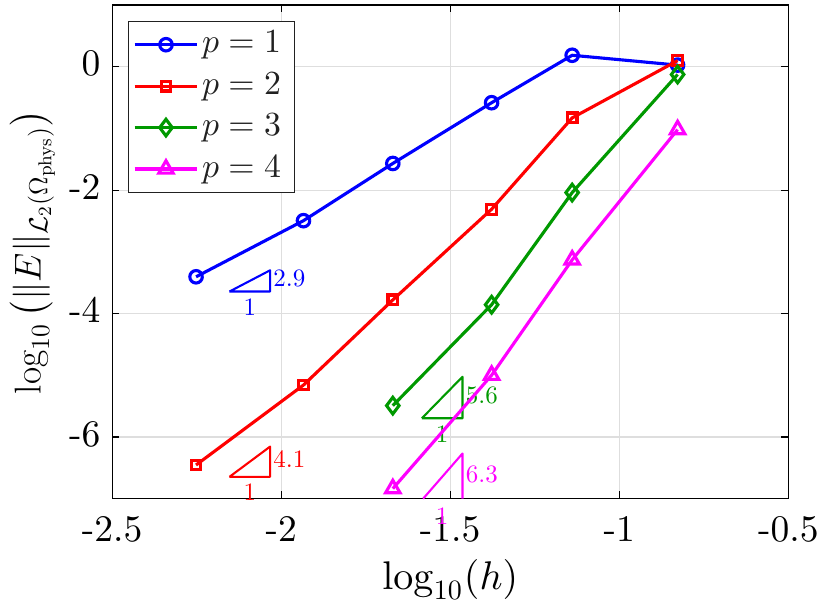}}
	\caption{Scattering by a sound-hard circle of radius $R$ with $\lambda=R/10$ - $h$-convergence of the relative error, measured in the $\eltwo(\OmegaPhys)$ norm, for isoparametric HDG.}
	\label{fig:hConv_Iso_Lambda0p1}
\end{figure}

\begin{figure}[!tb]
	\centering
	\subfigure[$u$]      {\includegraphics[width=0.32\textwidth]{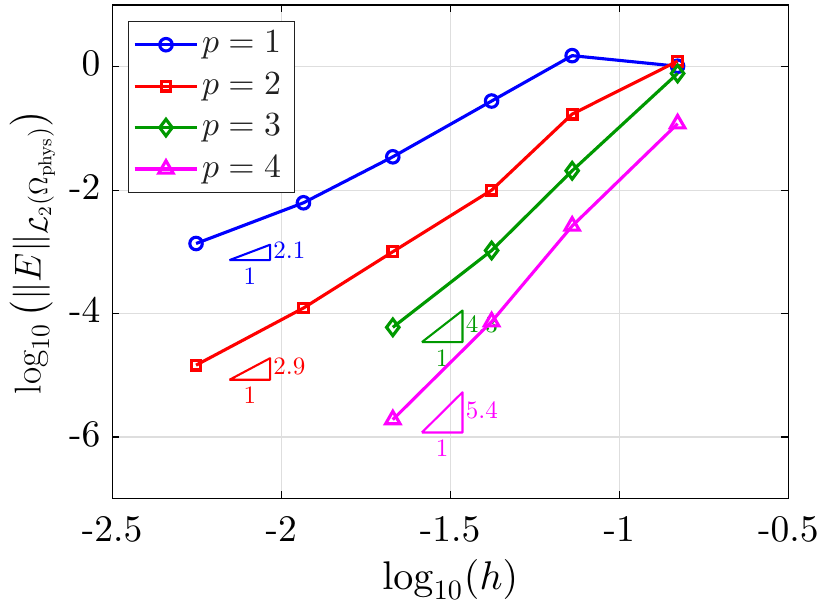}}
	\subfigure[$\bm{q}$] {\includegraphics[width=0.32\textwidth]{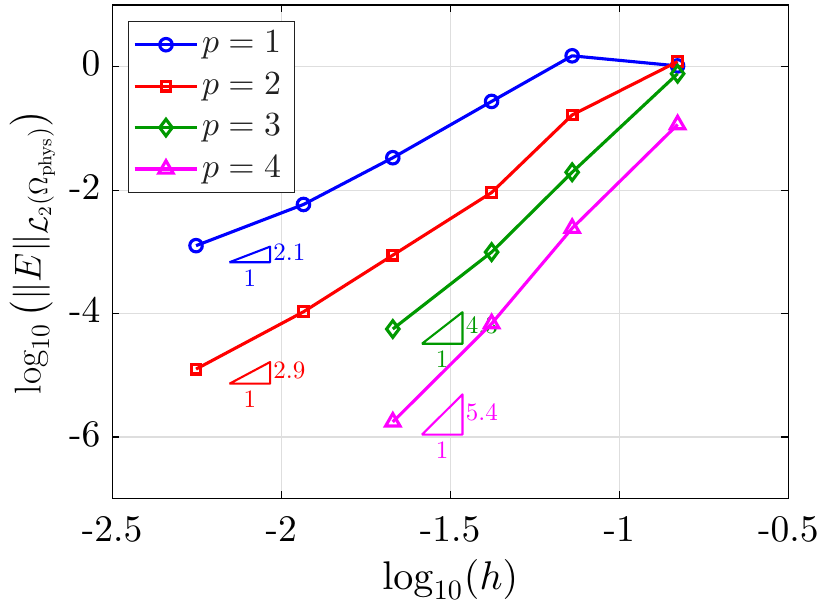}}
	\subfigure[$u^\star$]{\includegraphics[width=0.32\textwidth]{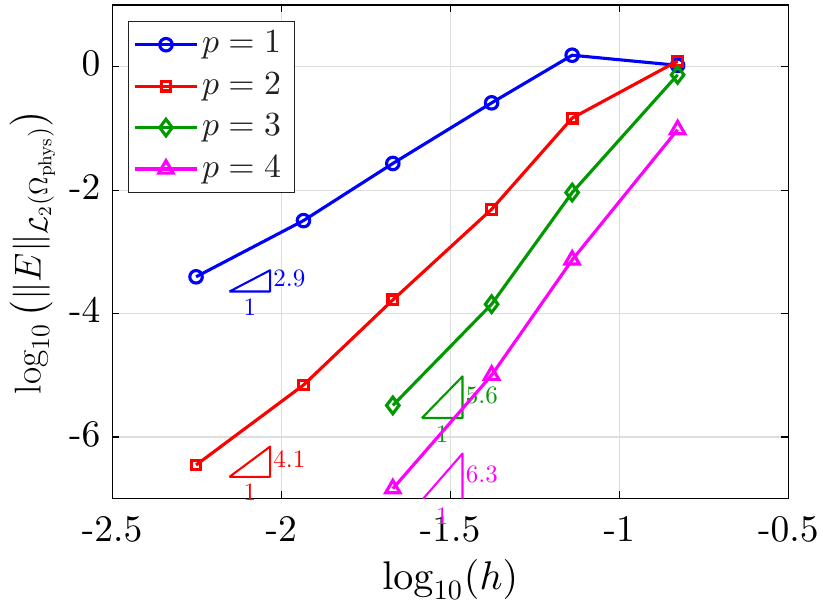}}
	\caption{Scattering by a sound-hard circle of radius $R$ with $\lambda=R/10$ - $h$-convergence of the relative error, measured in the $\eltwo(\OmegaPhys)$ norm, for HDG--NEFEM.}
	\label{fig:hConv_NEFEM_Lambda0p1}
\end{figure}

The results for the high-frequency case are reported in Figures~\ref{fig:hConv_Iso_Lambda0p1} and ~\ref{fig:hConv_NEFEM_Lambda0p1}.
The optimal rate of convergence is observed for all the variables and all degrees of approximation when using both isoparametric HDG and HDG--NEFEM, which achieve almost identical errors. At high frequency, the increased spatial resolution required to capture the wave field makes the spatial discretisation error more influential, reducing the relative advantage of exact geometry representation. It is worth noting that this example considers a simple geometry due to the availability of an exact solution, but is not necessarily representative of the advantages of HDG--NEFEM for realistic engineering geometries as it will be shown in the following subsections.

%%%%%%%%%%%%%%%%%%%%%%%%%%%%%%%%%%%%%%%%%%%%%%%%%%%%%%%%%%%%%%%%%%%%%%%%%%
\subsection{Scattering by an RAE2822 aerofoil}\label{sc:rae}
%%%%%%%%%%%%%%%%%%%%%%%%%%%%%%%%%%%%%%%%%%%%%%%%%%%%%%%%%%%%%%%%%%%%%%%%%%

\begin{figure}[!tb]
	\centering
	\includegraphics[width=0.33\textwidth]{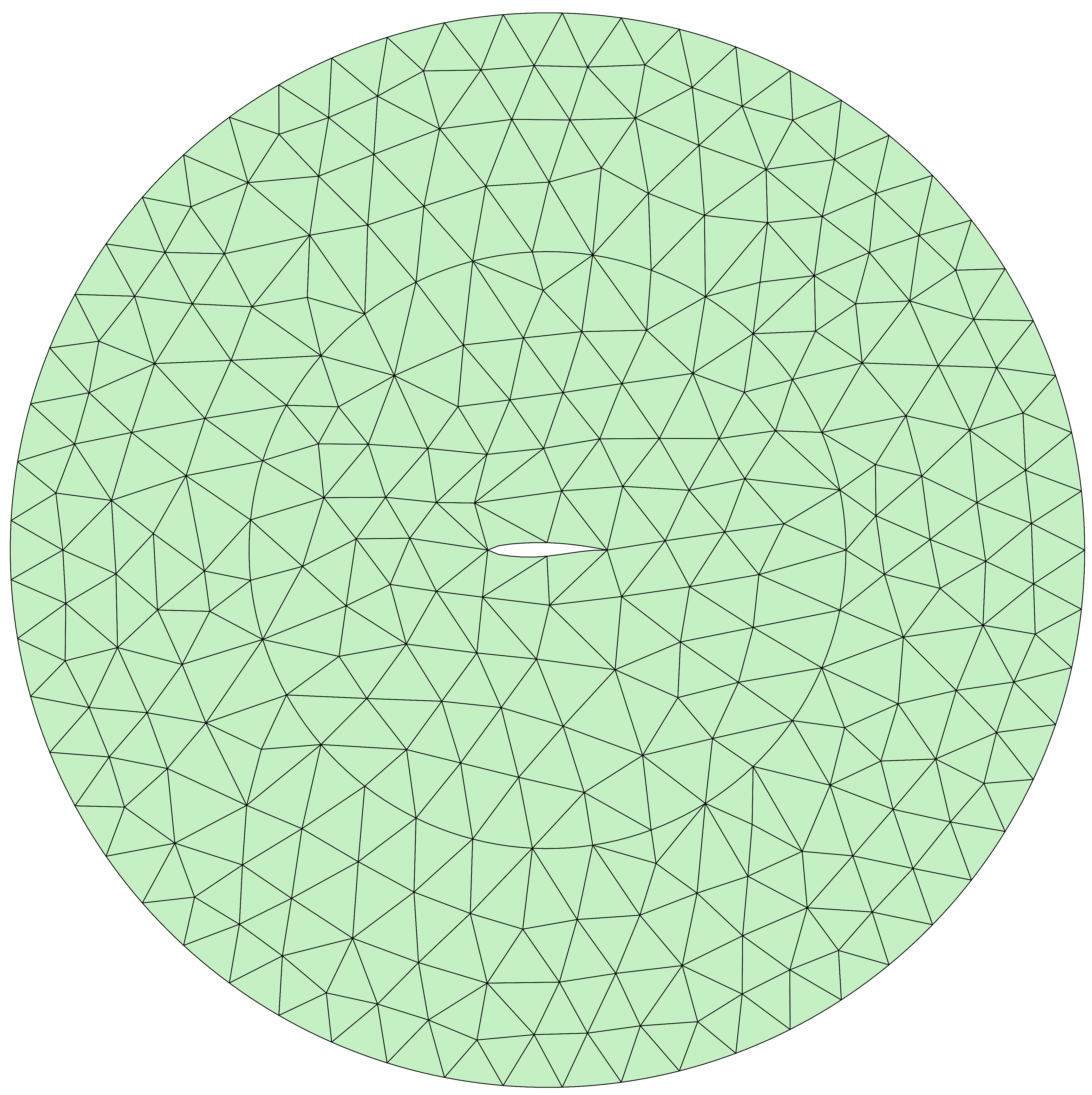}
	\caption{Scattering by an RAE2822 aerofoil - Computational mesh.}
	\label{fig:RAE_mesh}
\end{figure}

The next example considers the scattering by an RAE2822 aerofoil of chord length $\chord$. A single unstructured triangular mesh, shown in Figure~\ref{fig:RAE_mesh}, has been generated and two $p$-convergence studies are considered to compare isoparametric HDG and HDG--NEFEM formulations.
The mesh contains 543 elements. For a degree of approximation $p=1$, the number of equations of the HDG global system is 1,690, whereas for a degree of approximation $p=8$ the size of the HDG global system is 7,605. As no analytical solution is available for this example, a reference solution has been computed using a fine mesh with 14,623 triangles and isoparametric elements of degree $p=5$. The total number of degrees of freedom in the reference simulation is 132,516. 
\begin{figure}[!tb]
	\centering
	\subfigure[Re($u$)]{\includegraphics[width=0.33\textwidth]{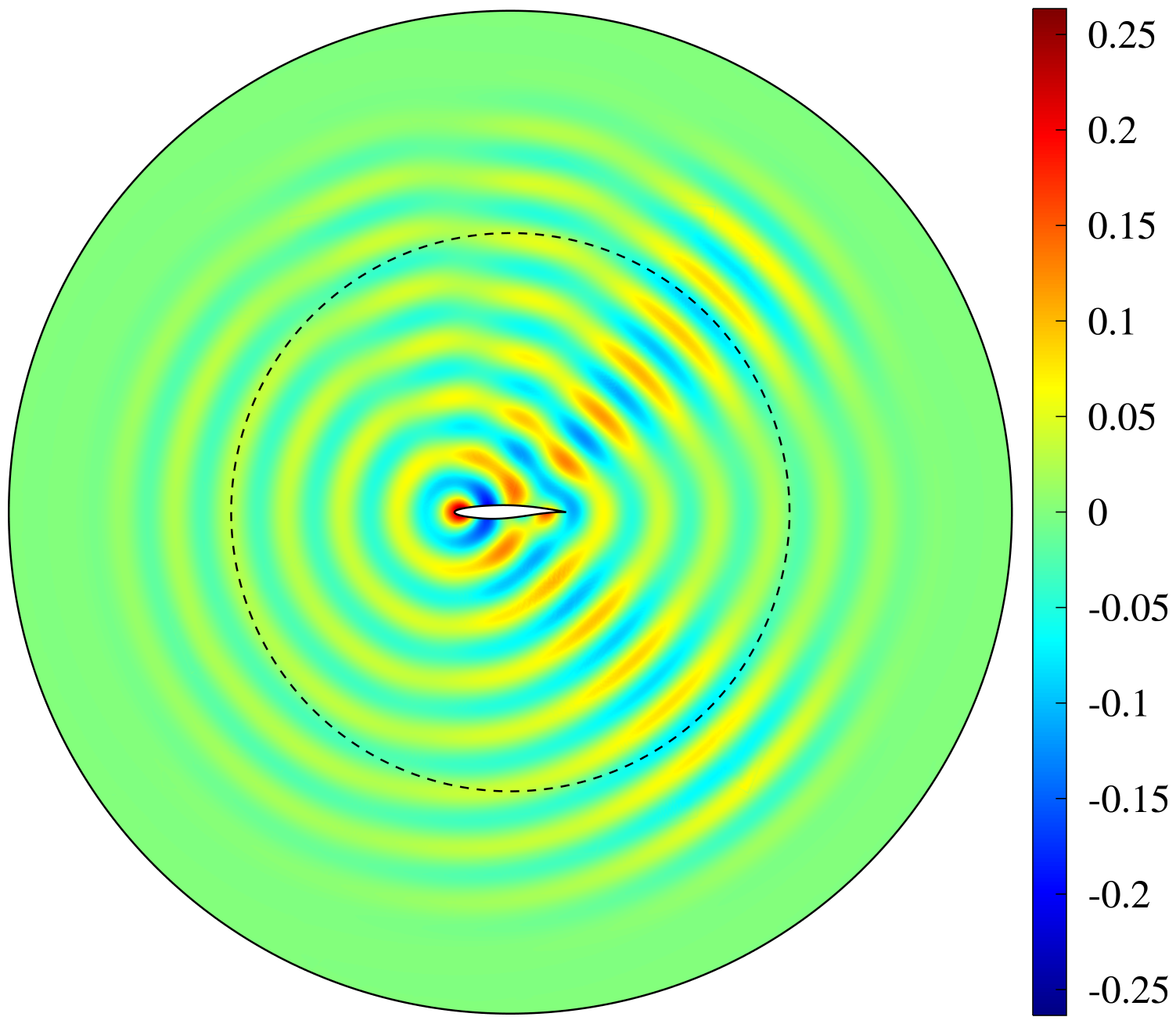}}
	\subfigure[Im($u$)]{\includegraphics[width=0.33\textwidth]{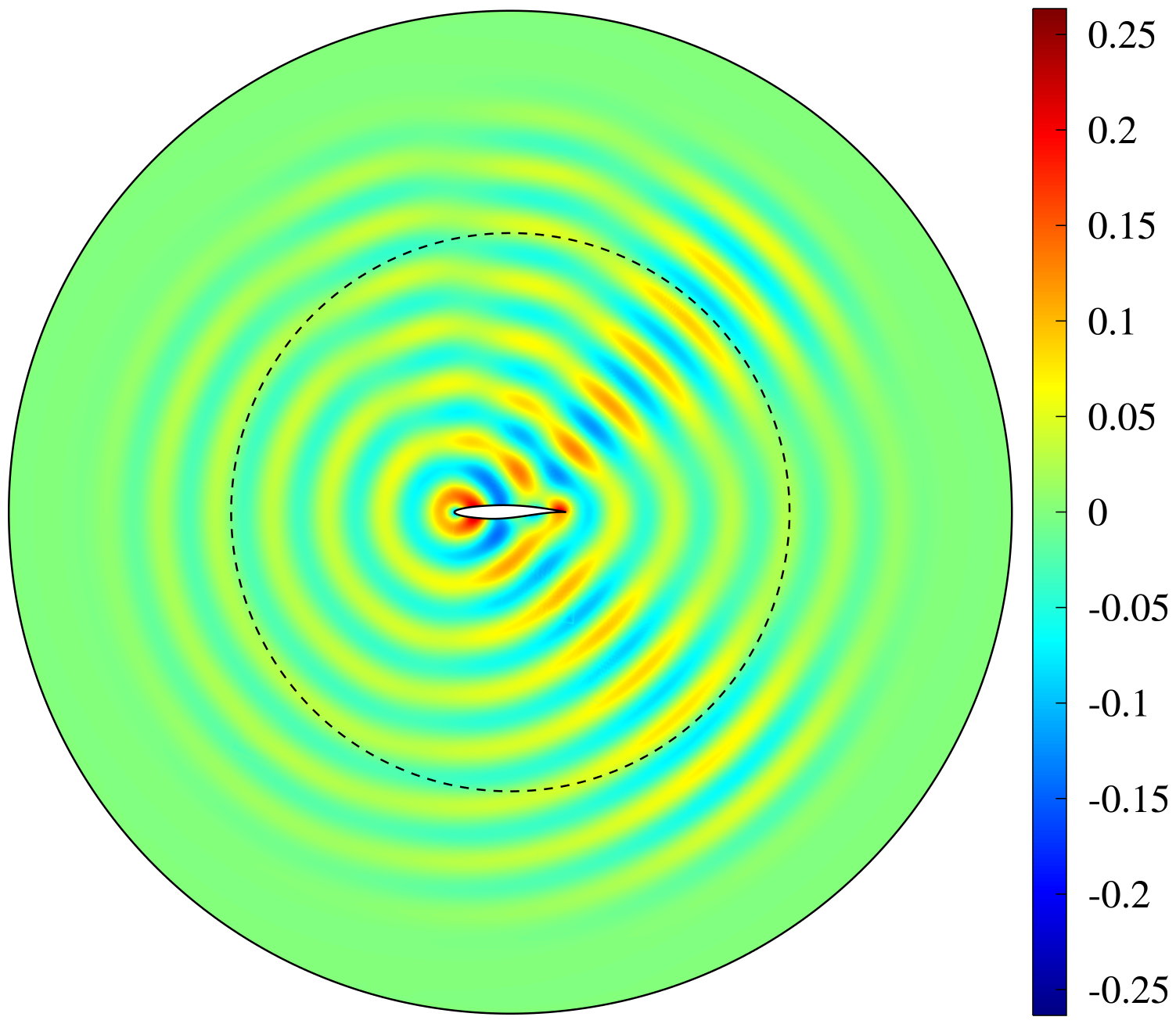}}
	\caption{Scattering by a sound-hard RAE2822 aerofoil of chord length $\chord$ with $\lambda=\chord/2$ - Real and imaginary parts of the scattered field using HDG--NEFEM with $p=6$.}
	\label{fig:rae solutionsHF}
\end{figure}

A sound-hard scatterer is considered, with two incident waves, both travelling in the $x$ direction. The first case involves an incident wavelength equal to the chord length of the aerofoil, whereas the second case considers a wavelength equal to half of the chord length. The real and imaginary parts of the scattered field for the second case are displayed in Figure~\ref{fig:rae solutionsHF} for a computation using HDG--NEFEM and $p=6$.

\begin{figure}[!tb]
	\centering
	\subfigure[$\lambda=\chord$] {\includegraphics[width=0.32\textwidth]{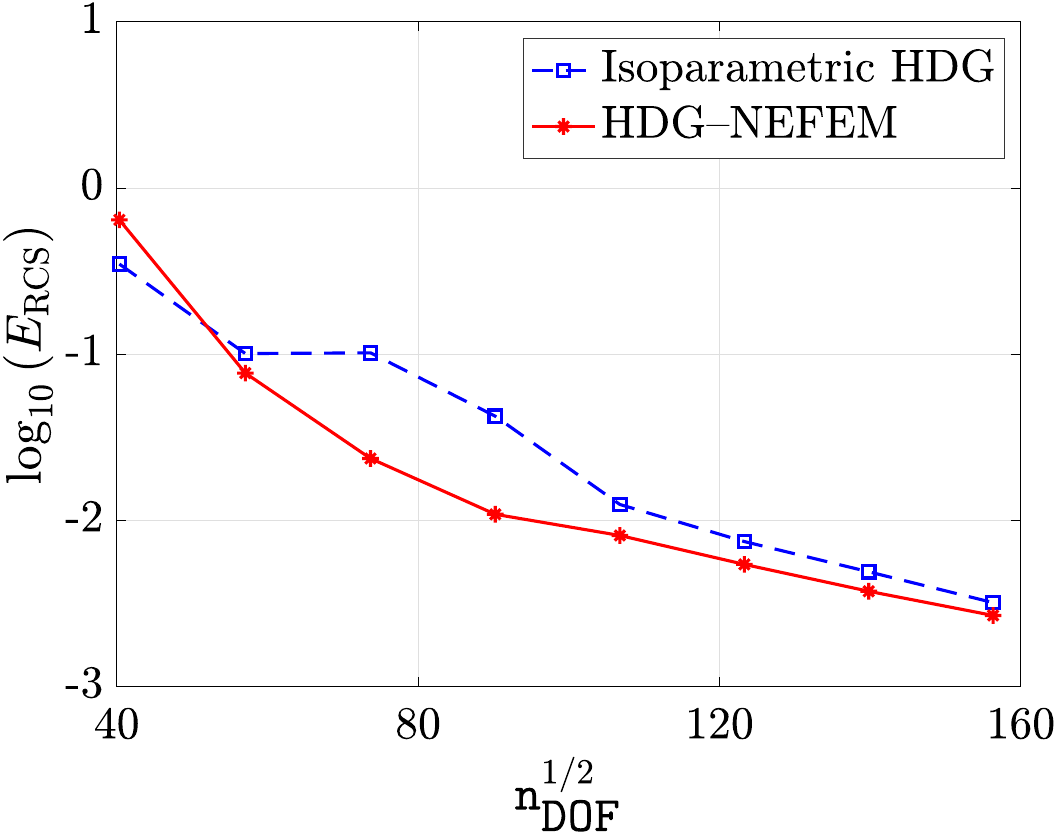}}
	\subfigure[$\lambda=\chord/2$]{\includegraphics[width=0.32\textwidth]{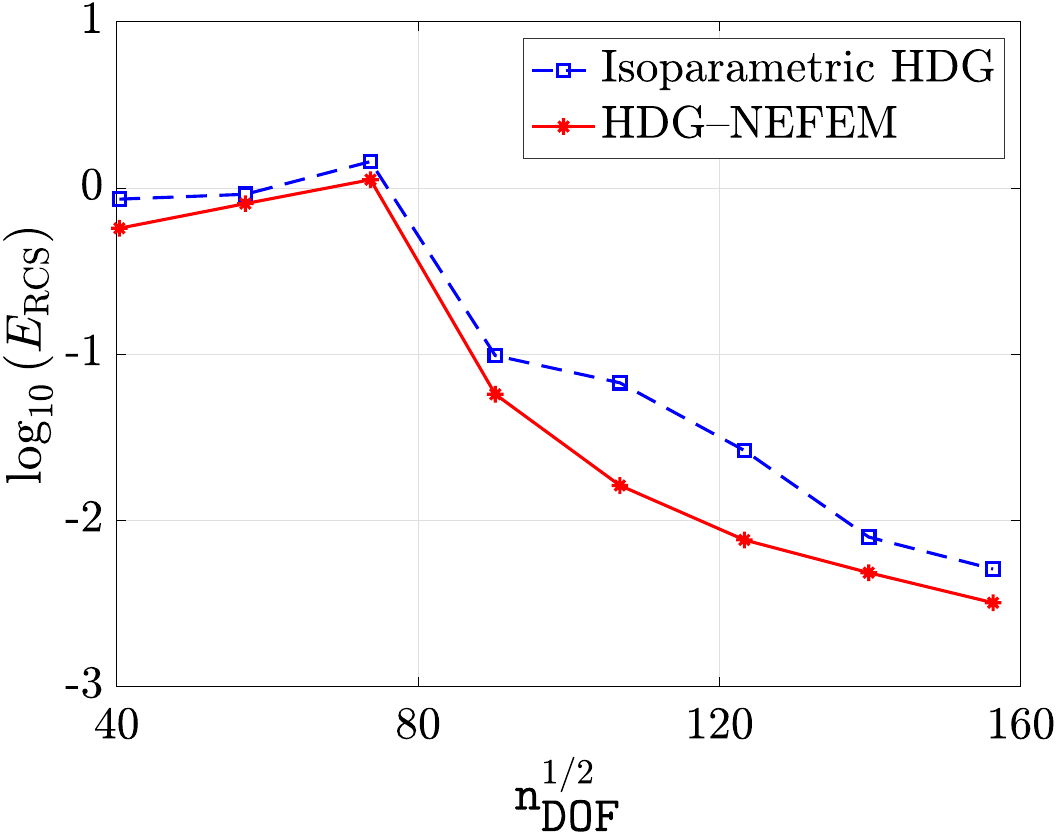}}
	\caption{Scattering by a sound-hard RAE2822 aerofoil of chord length $\chord$ - Relative $\eltwo(-\pi,\pi)$ error of the RCS as a function of the number of degrees of freedom $\nDOF$, from $p=1$ to $p=8$.}
	\label{fig:RAE_pConv}
\end{figure}

Figure~\ref{fig:RAE_pConv} reports the relative $\eltwo(-\pi,\pi)$ norm of the RCS error for $\lambda=\chord$ and $\lambda=\chord/2$, as the degree of approximation is increased from $p=1$ up to $p=8$.
The results of both studies show that there is a region where the error of isoparametric HDG is dominated by the geometric approximation. More precisely, for the case of $\lambda=\chord$, the error with $p=3$ and $p=4$ seems to be dominated by the geometric approximation as HDG--NEFEM is capable of providing much more accurate results using the same mesh and degree of approximation. In this example, HDG--NEFEM with $p=3$ is able to deliver more accurate results than isoparametric HDG with $p=4$. The conclusions are similar for the higher-frequency experiment with $\lambda=\chord/2$: in this case, the region where HDG--NEFEM clearly outperforms HDG with isoparametric elements is around $p=5$ and $p=6$.

\begin{figure}[!ht]
	\centering
	\subfigure[$p=3$]      {\includegraphics[width=0.32\textwidth]{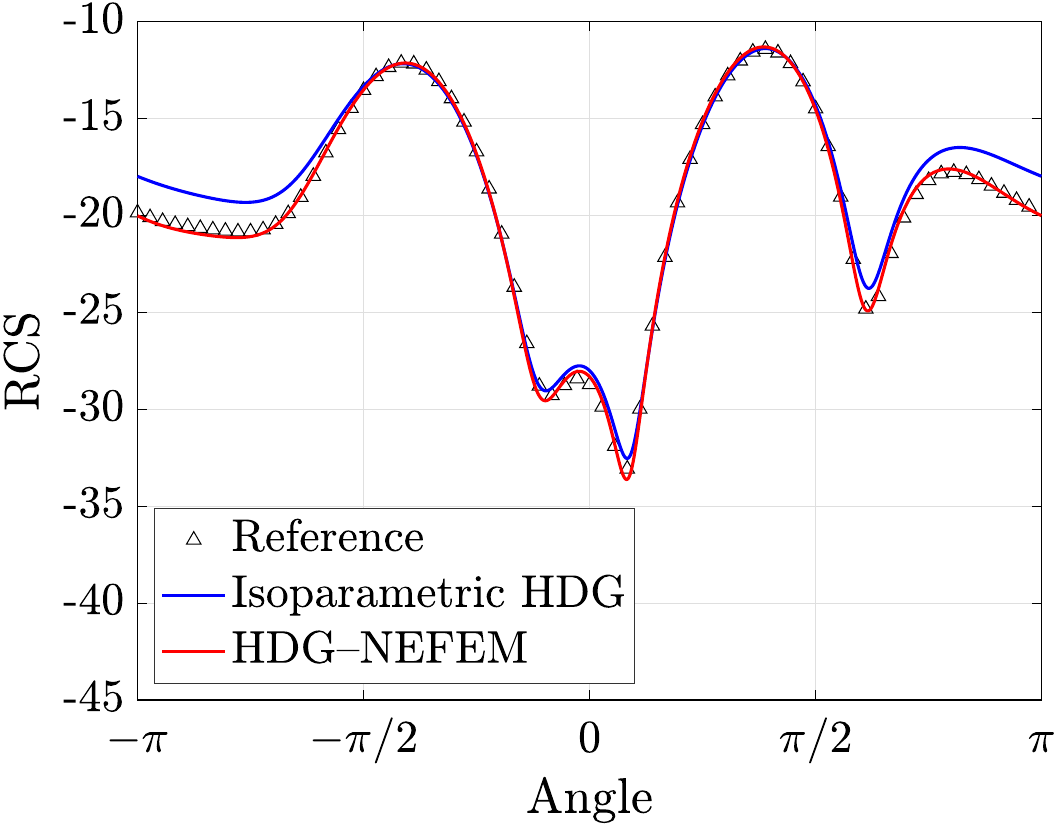}}
	\subfigure[$p=4$]      {\includegraphics[width=0.32\textwidth]{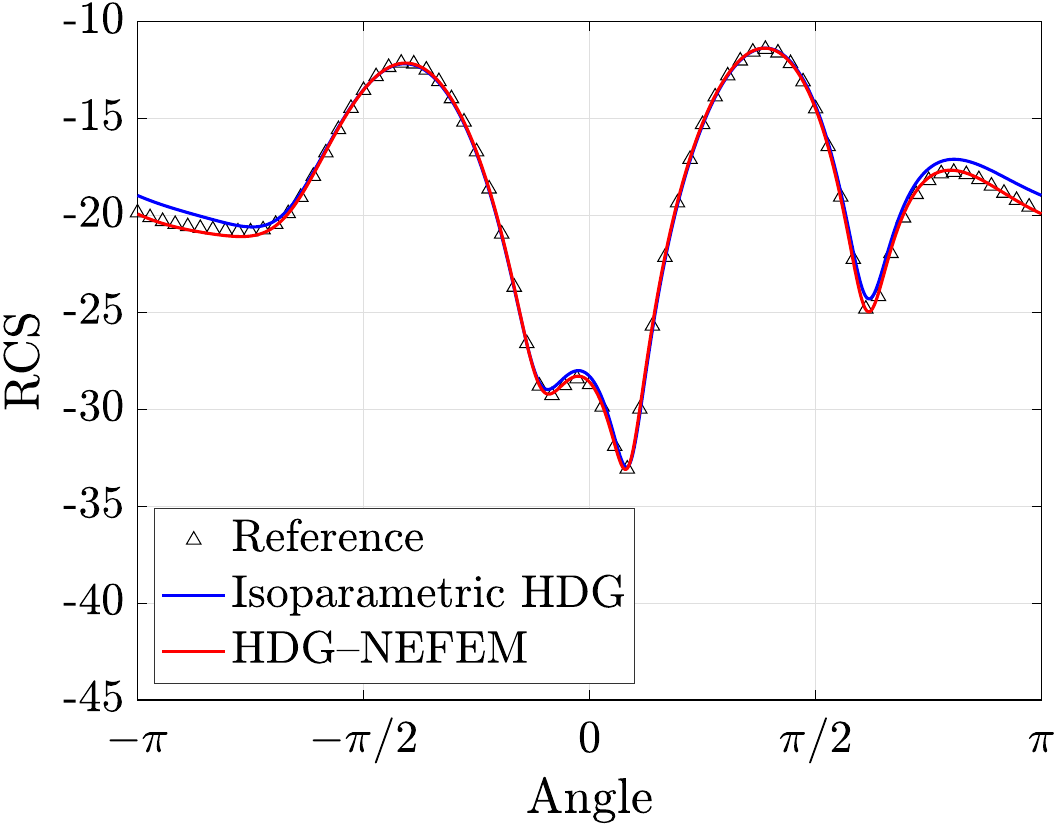}}
	\caption{Scattering by a sound-hard RAE2822 aerofoil of chord length $\chord$ with $\lambda=\chord$ - RCS using isoparametric HDG and HDG--NEFEM.}
	\label{fig:RAE_Lambda1_RCS}
\end{figure}

To further illustrate the differences, Figure~\ref{fig:RAE_Lambda1_RCS} compares the RCS computed with isoparametric HDG and HDG--NEFEM against the reference solution for the case of $\lambda=\chord$.
The results for both $p=3$ and $p=4$ clearly show how the isoparametric solution deviates from the reference near the observation angles $-\pi$ and $\pi$, which correspond to the leading edge of the aerofoil. In this region of high curvature, the geometric approximation errors with isoparametric elements are critical. It is worth noting that the isoparametric approach not only introduces a geometric error but also a non-smooth description of the geometry, because its piecewise approximation leads to a non-smooth representation of the outward unit normal across element faces. In contrast, with HDG--NEFEM, the original geometry is exactly preserved and, consequently, the smoothness of the normal as well~\cite{RS-19-elast}. For scattering computations, the outward unit normal enters directly into the RCS computation, see equation~\eqref{eq:Ufarfield}, and therefore discontinuities in the normal introduce additional numerical inaccuracies, beyond purely geometric approximation errors.
\begin{figure}[!ht]
	\centering
	\subfigure[$p=5$]      {\includegraphics[width=0.32\textwidth]{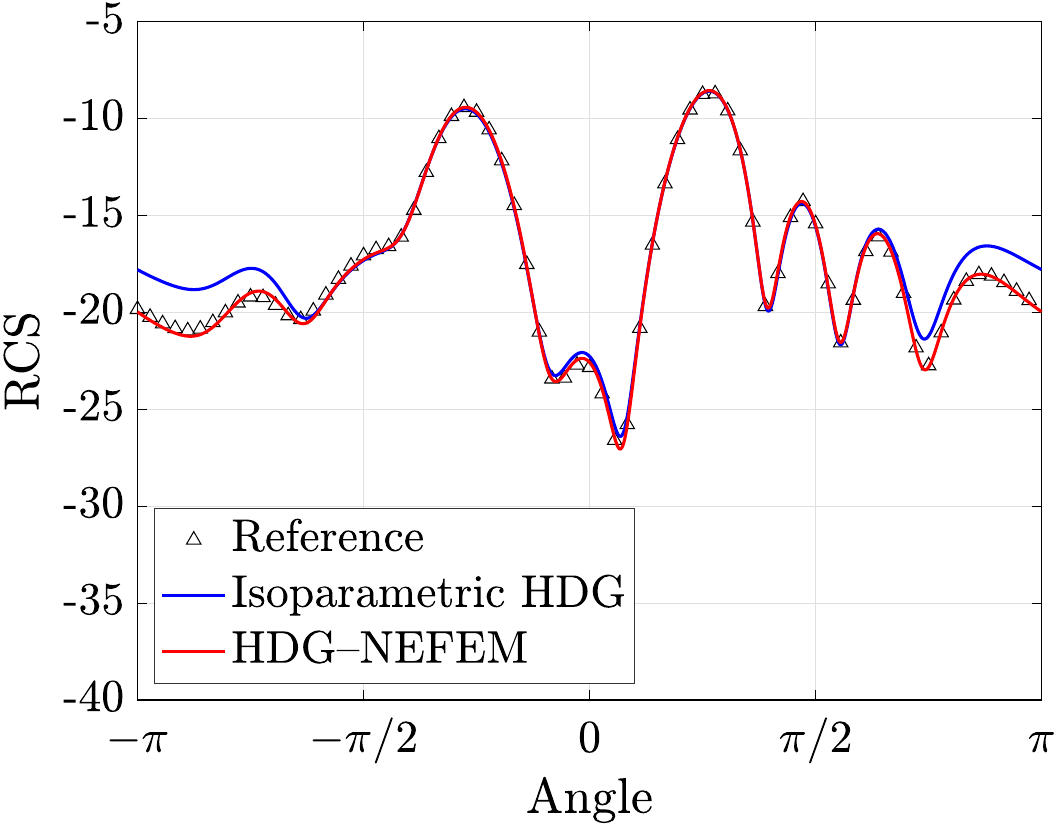}}
	\subfigure[$p=6$]      {\includegraphics[width=0.32\textwidth]{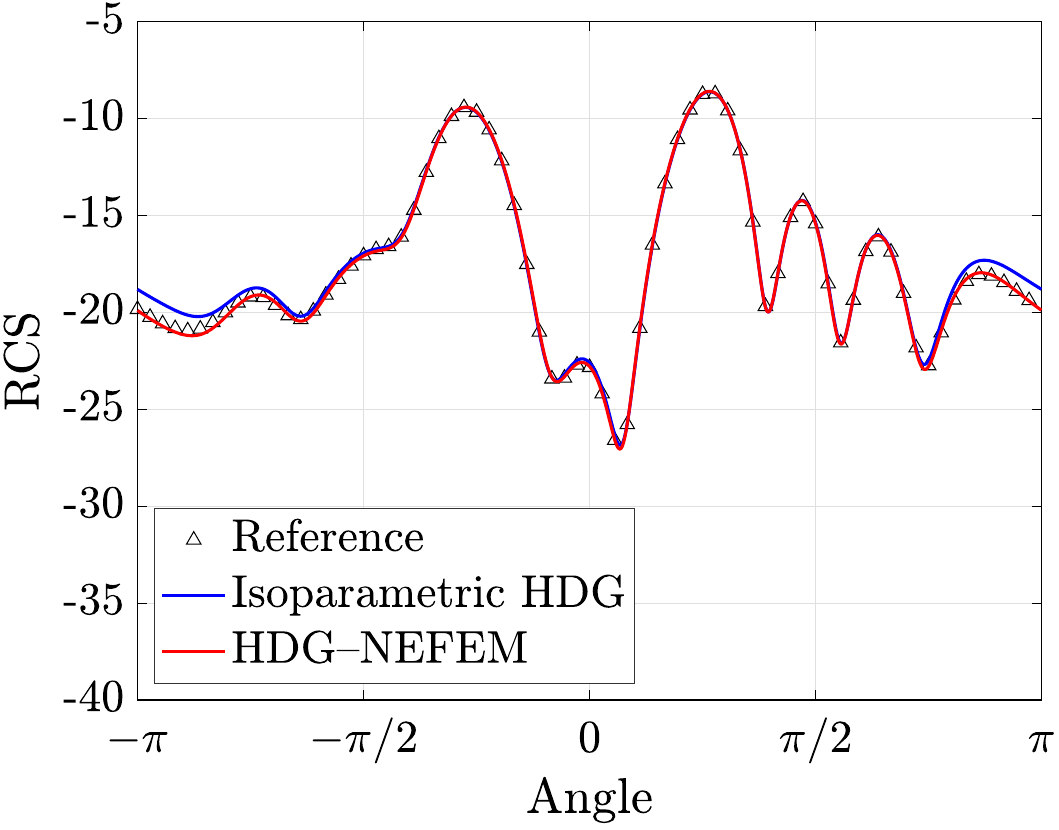}}
	\caption{Scattering by a sound-hard RAE2822 aerofoil of chord length $\chord$ with $\lambda=\chord/2$ - RCS using isoparametric HDG and HDG--NEFEM.}
	\label{fig:RAE_Lambda0p5_RCS}
\end{figure}

Finally, Figure~\ref{fig:RAE_Lambda0p5_RCS} compares the RCS computed using isoparametric HDG and HDG--NEFEM against the reference solution for the case of $\lambda=\chord/2$.
The results confirm the observed behaviour, with the isoparametric solution deviating from the reference at the observation angles corresponding to the leading edge of the aerofoil.

%%%%%%%%%%%%%%%%%%%%%%%%%%%%%%%%%%%%%%%%%%%%%%%%%%%%%%%%%%%%%%%%%%%%%%%%%%
\subsection{Scattering by a satellite profile}\label{sc:satellite}
%%%%%%%%%%%%%%%%%%%%%%%%%%%%%%%%%%%%%%%%%%%%%%%%%%%%%%%%%%%%%%%%%%%%%%%%%%

The final example considers the scattering by a sound-soft satellite profile of a horizontal incident wave, with $\bd=(1,0)^\top$ and wavelength $\lambda=1/5$.
This test is designed to illustrate one of the main advantages of NEFEM when dealing with engineering CAD models. Unlike the previous examples, the geometry contains a large number of NURBS entities of widely varying sizes, making it challenging to generate coarse meshes using conventional high-order meshing strategies. This example demonstrates that the exact geometric representation provided by NEFEM enables the use of meshes whose resolution is driven by the physical regime of the solution rather than by the complexity of the CAD model.
\begin{figure}[!p]
	\centering
	\includegraphics[width=0.5\textwidth]{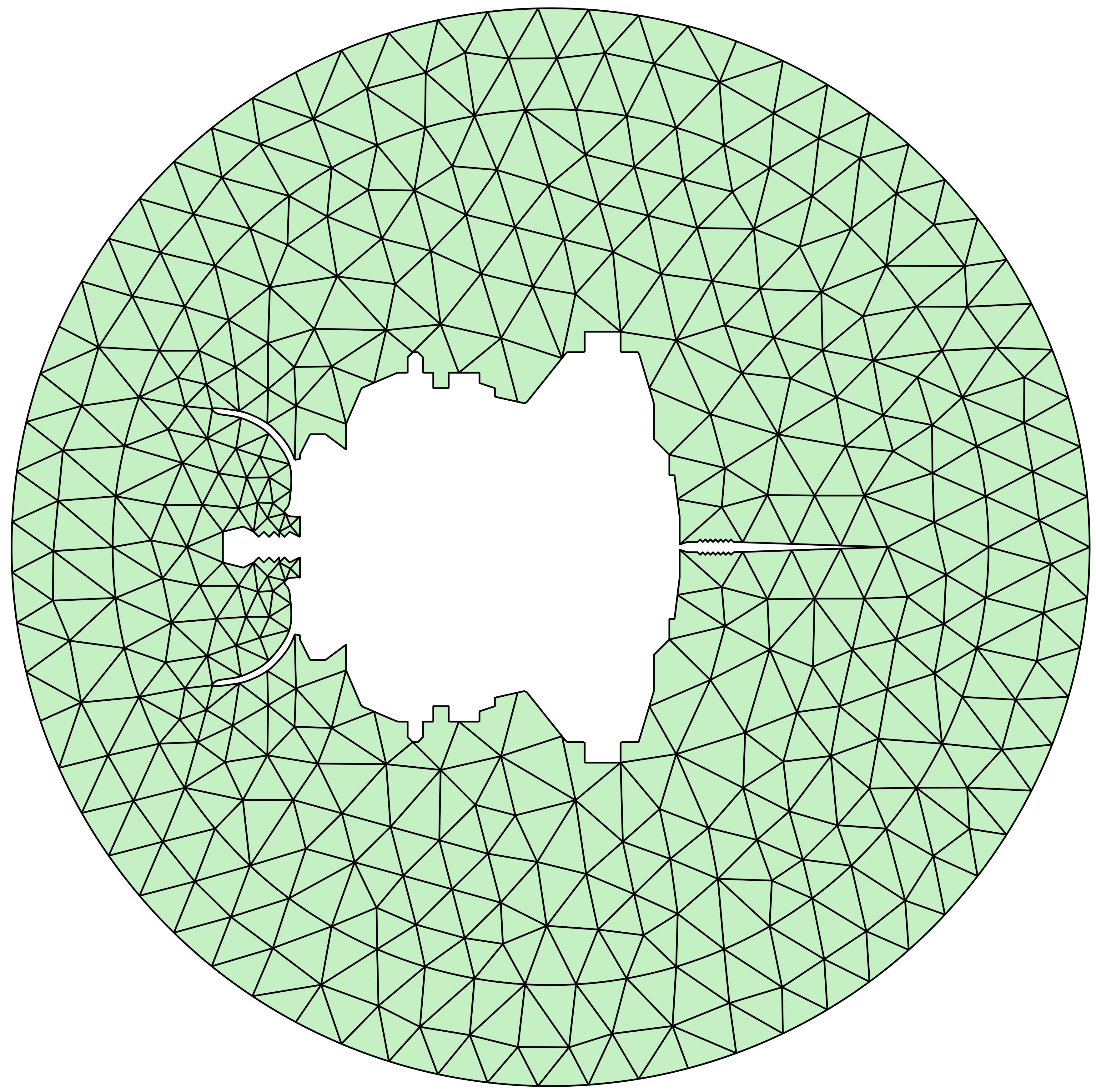}
	\caption{Scattering by a satellite profile - Computational mesh.}
	\label{fig:satellite_mesh}
\end{figure}
\begin{figure}[!p]
	\centering
	\includegraphics[width=0.3\textwidth]{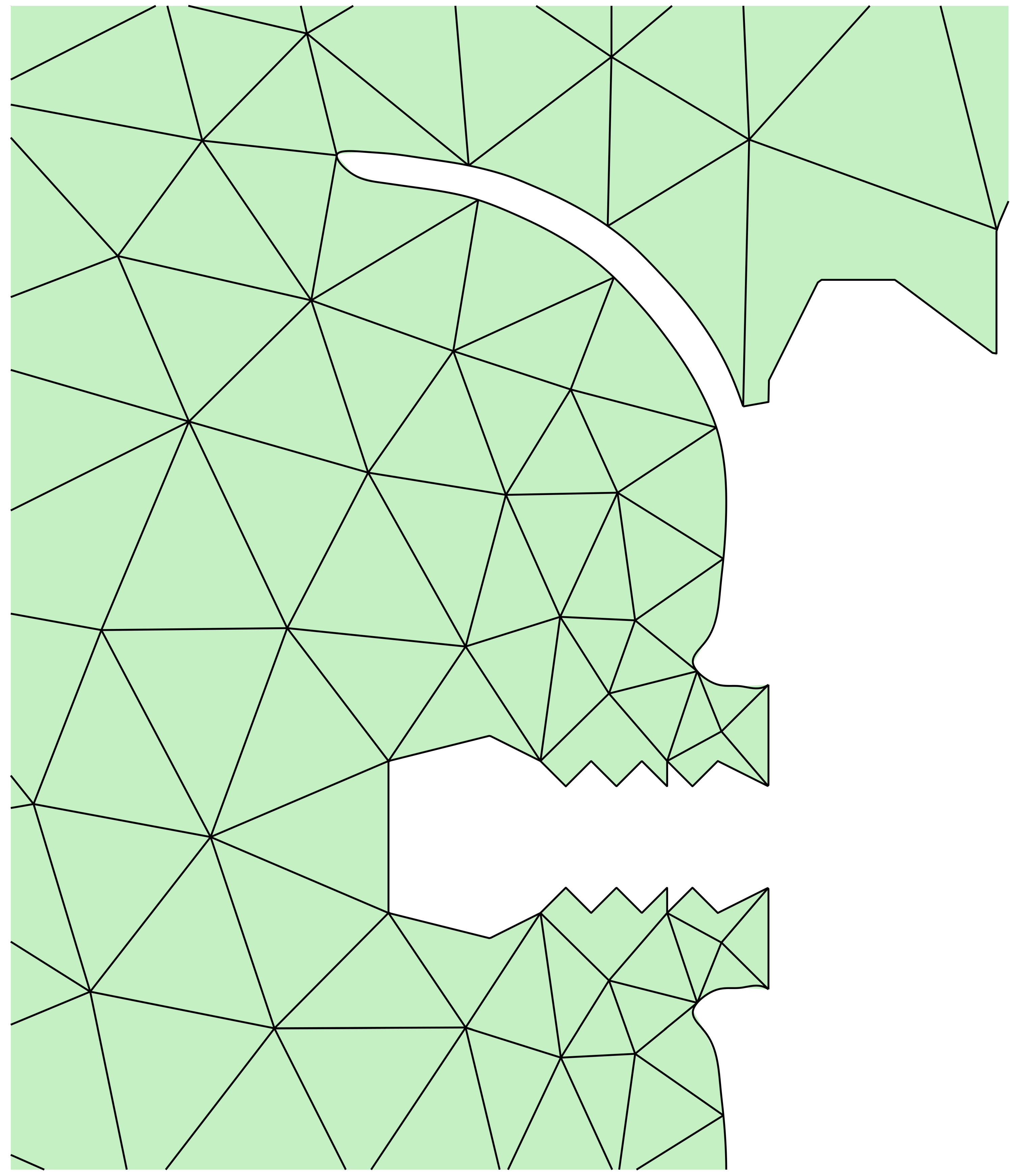}
	\includegraphics[width=0.3\textwidth]{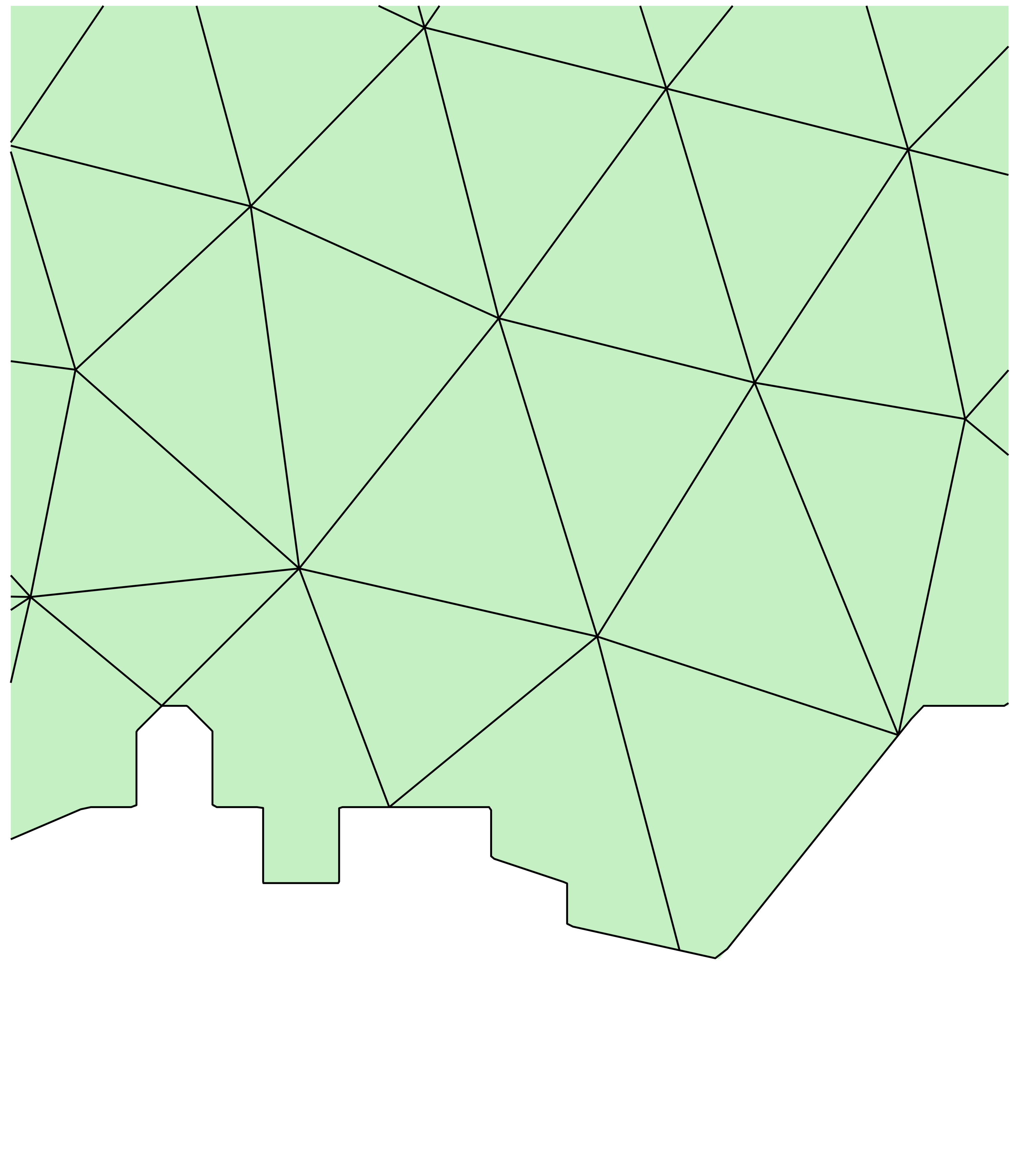}
	\includegraphics[width=0.3\textwidth]{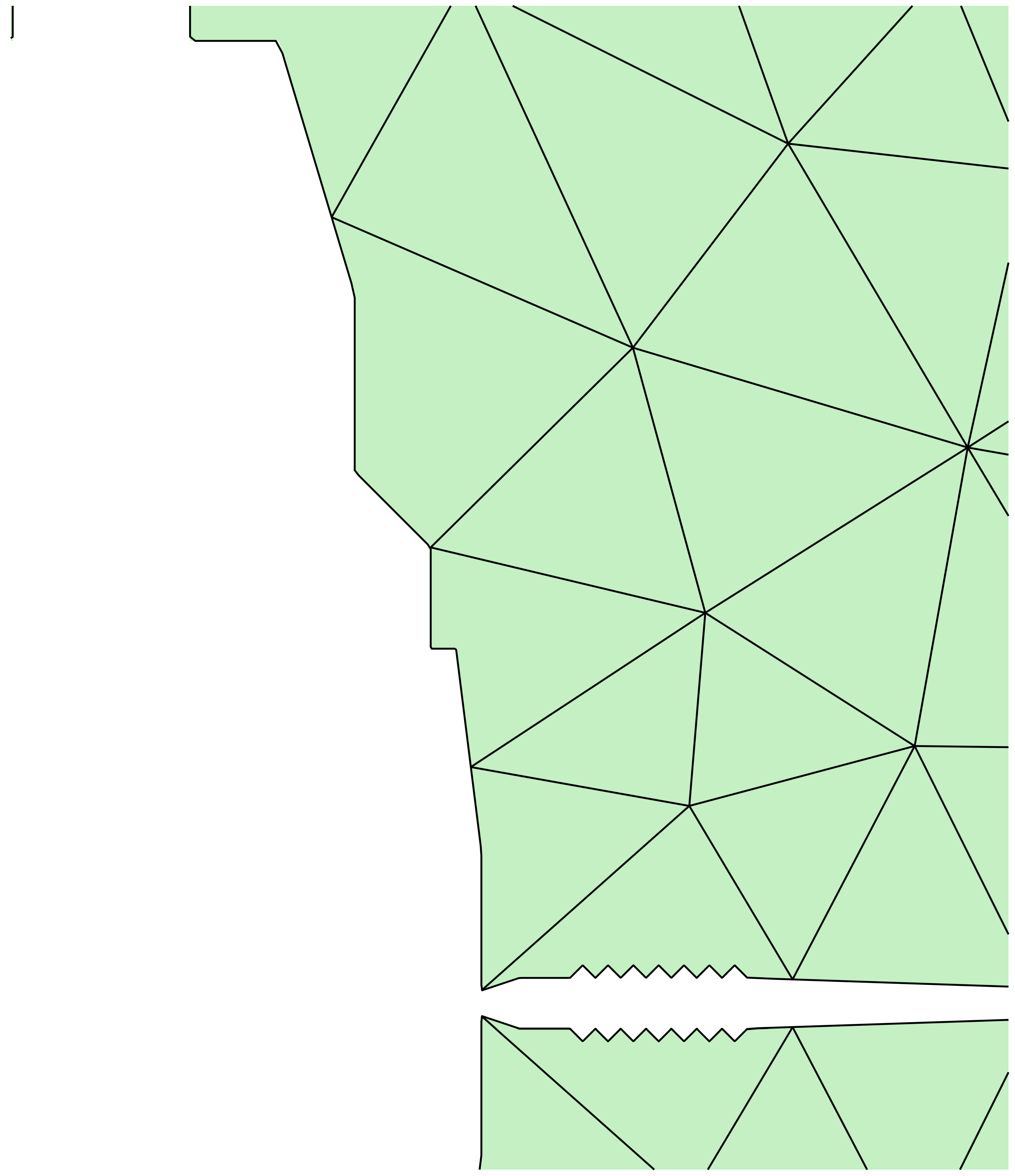}
	\caption{Scattering by a satellite profile - Detailed views of the computational mesh.}
	\label{fig:satellite_meshZoom}
\end{figure}
\begin{figure}[!p]
	\centering
	\includegraphics[width=0.3\textwidth]{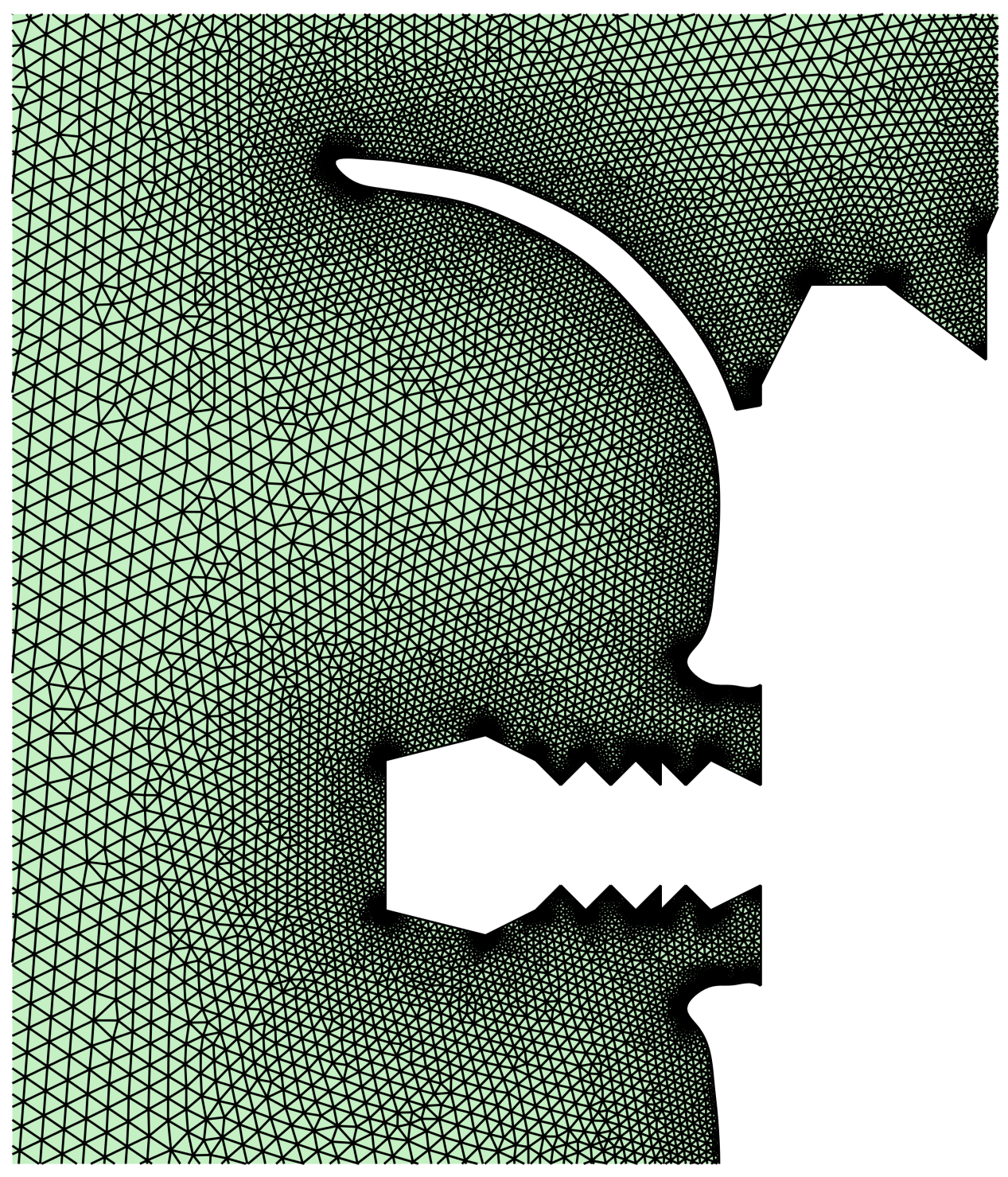}
	\includegraphics[width=0.3\textwidth]{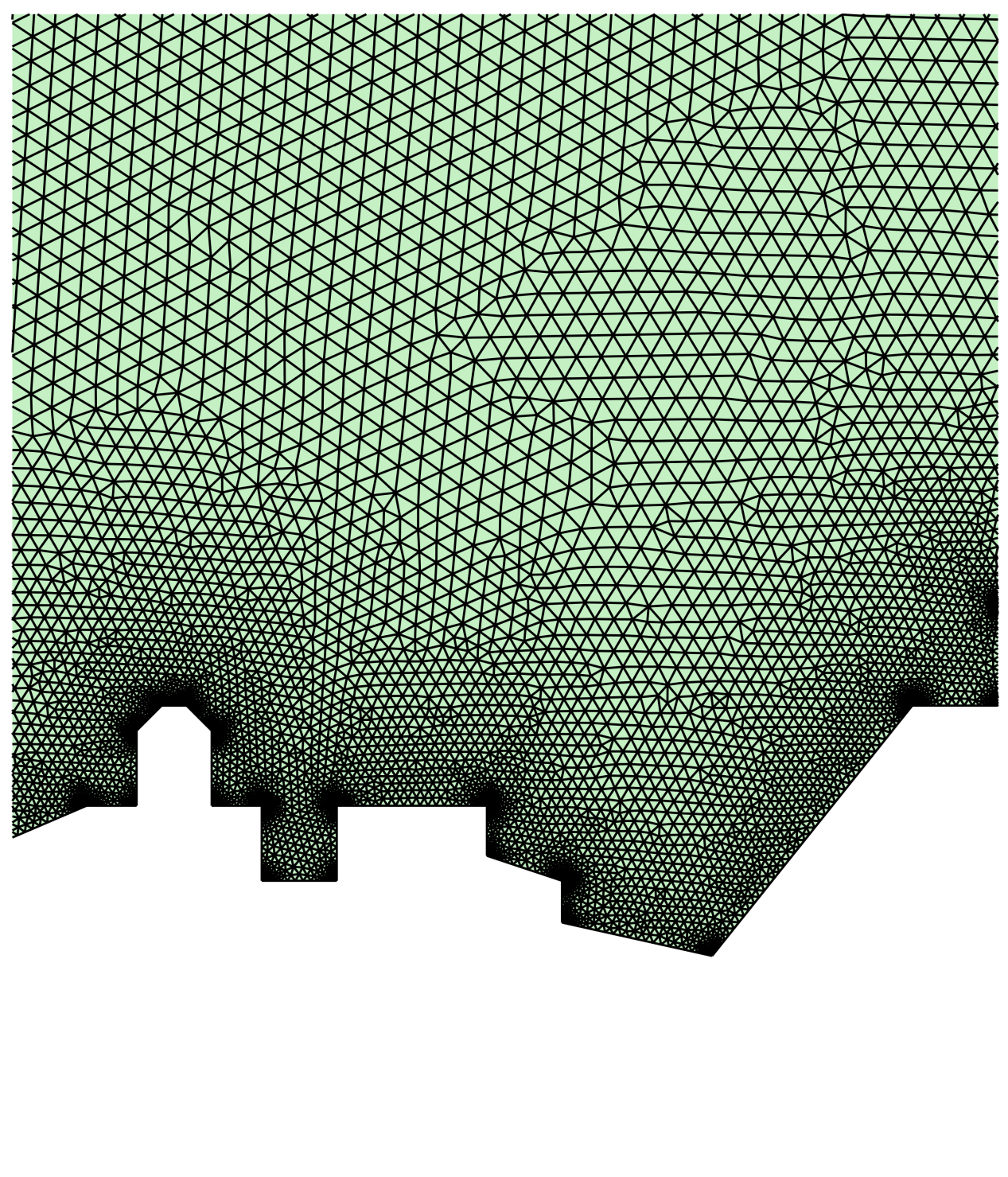}
	\includegraphics[width=0.3\textwidth]{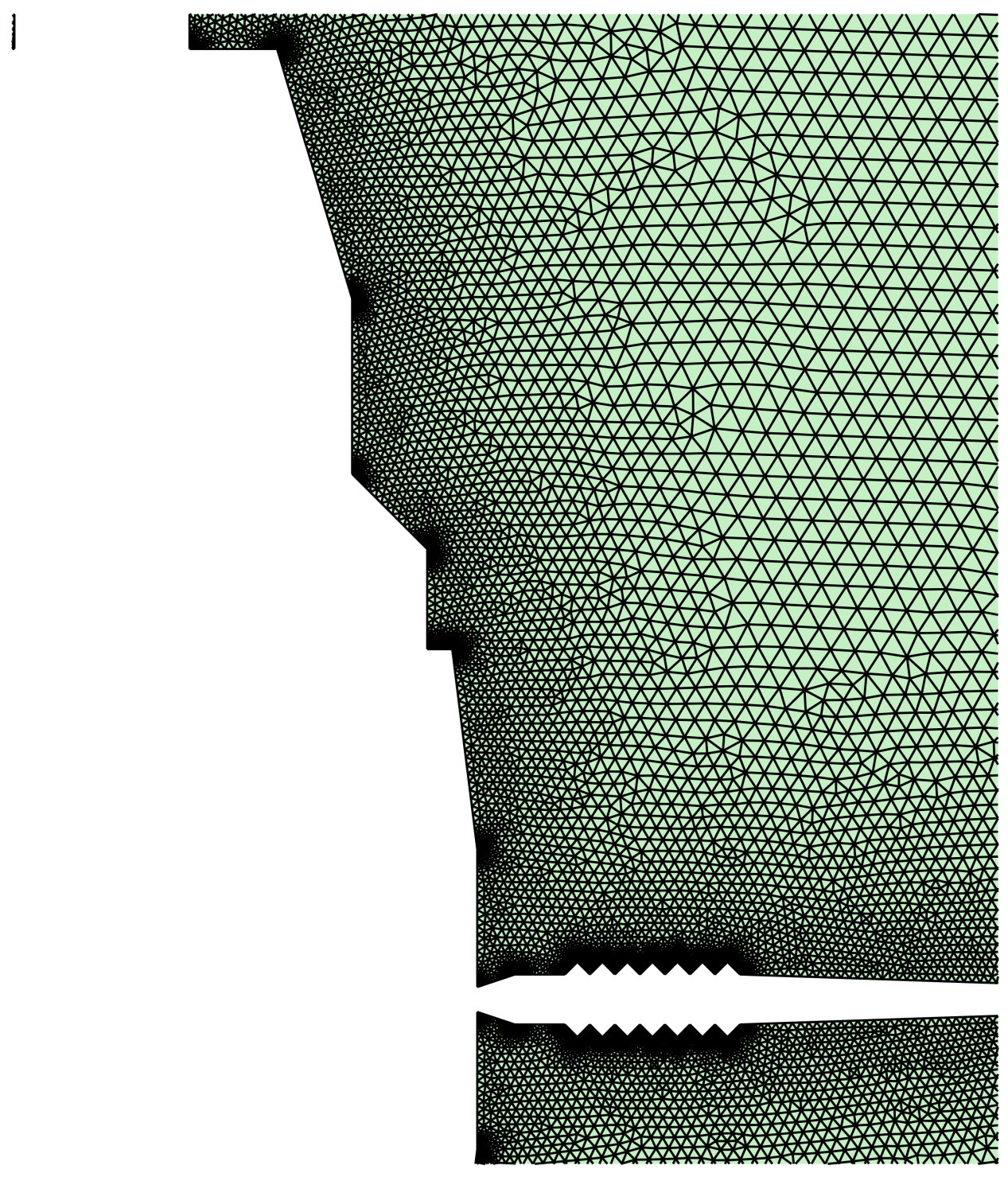}
	\caption{Scattering by a satellite profile - Detailed views of the reference mesh.}
	\label{fig:satellite_refMeshZoom}
\end{figure}

The model has 139 NURBS curves and generating a coarse mesh is challenging due to the significant variation between the minimum and maximum lengths of the NURBS curves, respectively, 0.01 and 2.4. An unstructured triangular NEFEM mesh, shown in Figure~\ref{fig:satellite_mesh}, has been generated using the strategy presented in~\cite{RS-SRH-16}.
The mesh contains only 706 elements and, despite the geometry being described by 139 NURBS curves, the satellite boundary is discretised using only 57 curved edges. Consequently, several NEFEM edges traverse multiple CAD entities without introducing any geometric approximation. This feature is particularly attractive for complex industrial geometries because mesh refinement is no longer dictated by the size of geometric entities. Instead, the discretisation can be tailored exclusively to the resolution requirements of the physical solution.

Three detailed views of the mesh are shown in Figure~\ref{fig:satellite_meshZoom}, illustrating how the generated mesh avoids refinement based on small geometric features while capturing the exact geometric description of the boundary. 
As there is no analytical solution for this example, a fine reference mesh is introduced. The mesh is generated using a desired element size of $5 \times 10^{-3}$ in the satellite curves and $5 \times 10^{-4}$ in the boundary corners. The reference mesh contains 135,092 elements and 3,414 edges on the satellite profile. Three detailed views of the reference mesh are shown in Figure~\ref{fig:satellite_refMeshZoom}. 
The corresponding reference solution is computed using isoparametric elements of degree $p=1$, with a total of 409,362 degrees of freedom.

The degree-adaptive strategy described in Section~\ref{sc:adaptivity} is employed to illustrate the potential of the HDG--NEFEM solver. Since the NEFEM geometric representation is independent of the approximation degree, adaptivity can be performed without any modification of the underlying mesh or CAD representation. This property considerably simplifies the implementation of degree-adaptive procedures because geometry regeneration, high-order node projection and mesh-validity checks are avoided throughout the adaptive cycle. This is in contrast with traditional isoparametric elements, where the adaptive procedure requires regenerating the mesh at each iteration, as discussed in~\cite{RS-SH-18,RS-19-elast,MG-GS-19}.

\begin{figure}[!tb]
	\centering
	\subfigure[Iteration 1]{\includegraphics[width=0.32\textwidth]{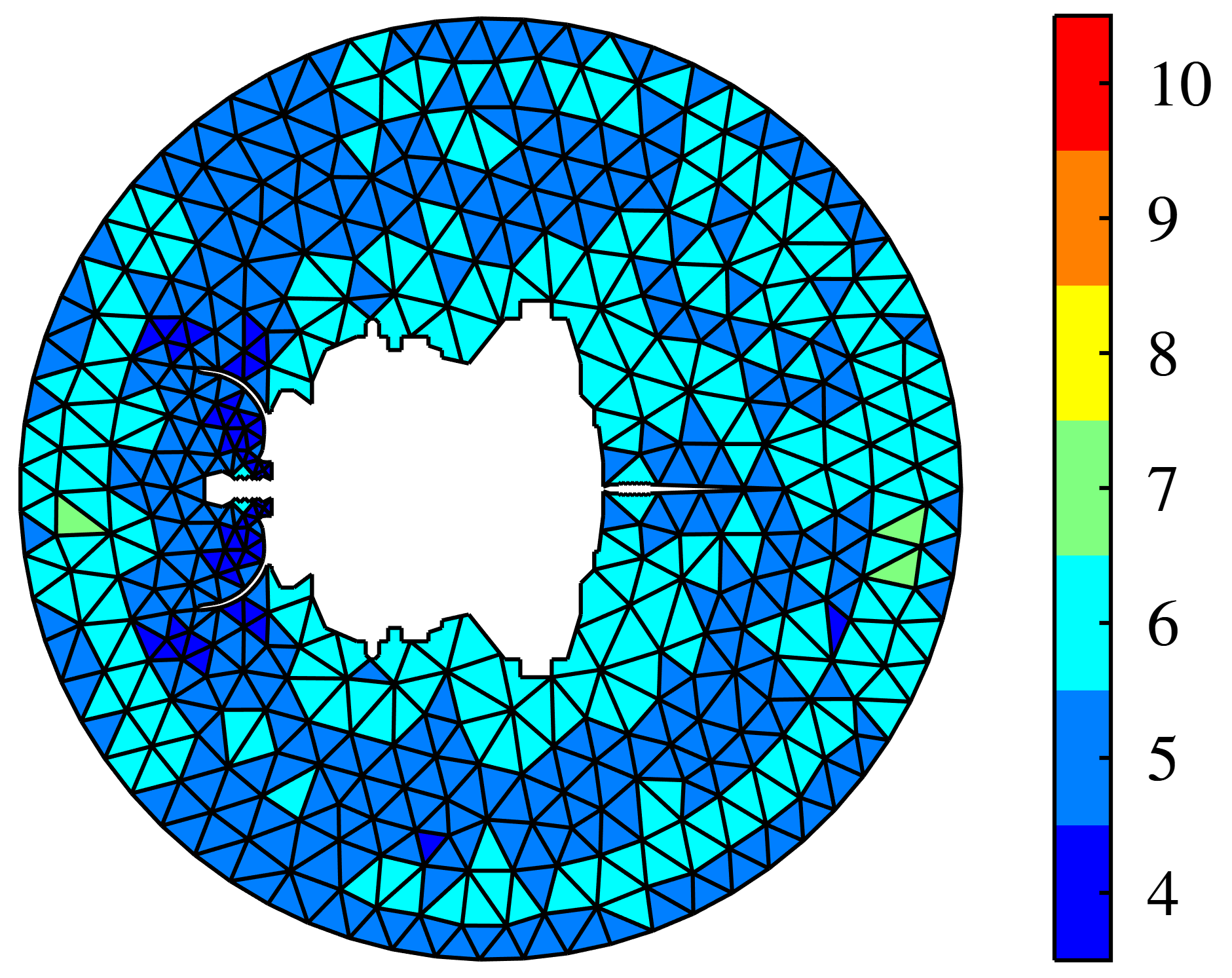}}
	\subfigure[Iteration 2]{\includegraphics[width=0.32\textwidth]{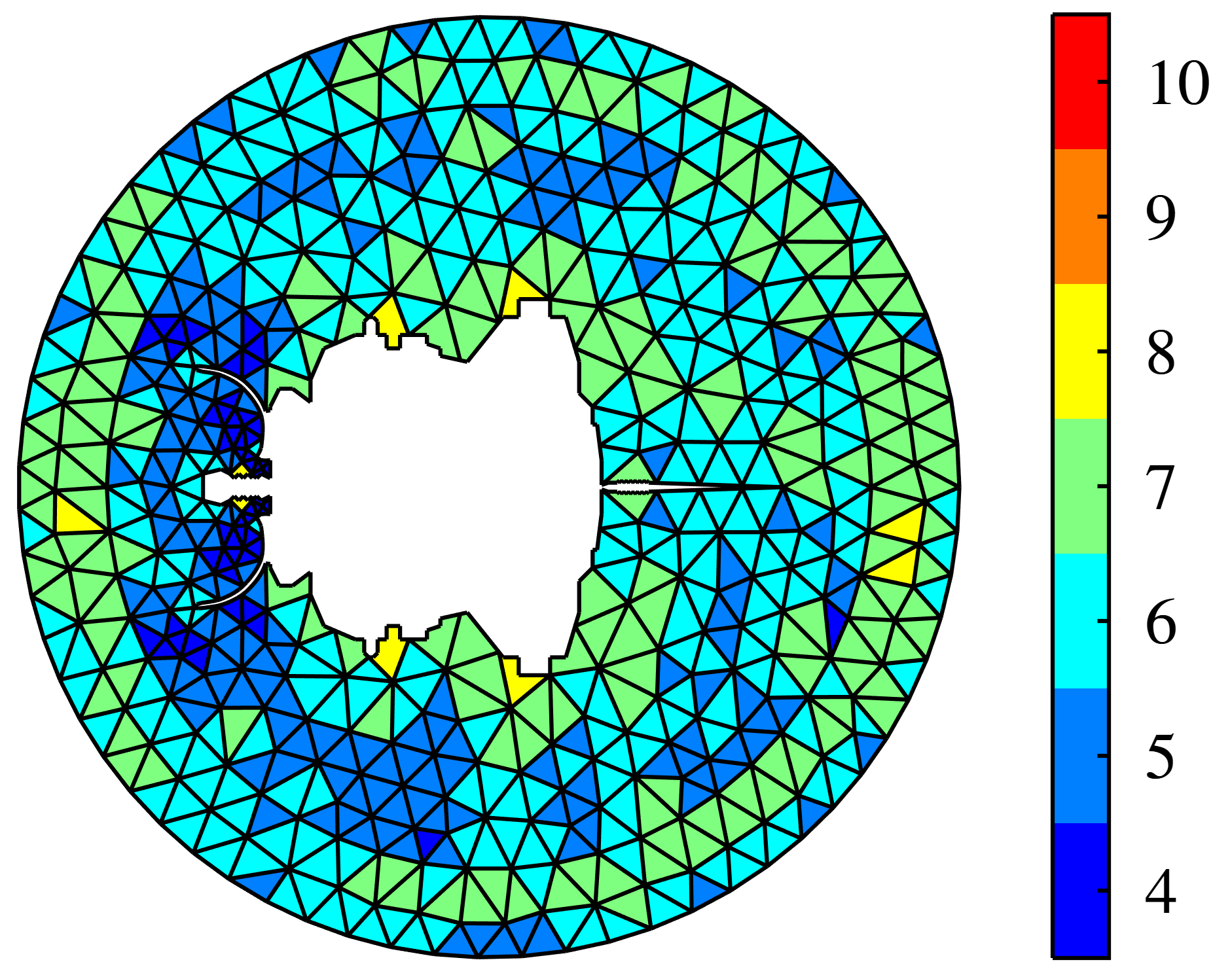}}
	\subfigure[Iteration 3]{\includegraphics[width=0.32\textwidth]{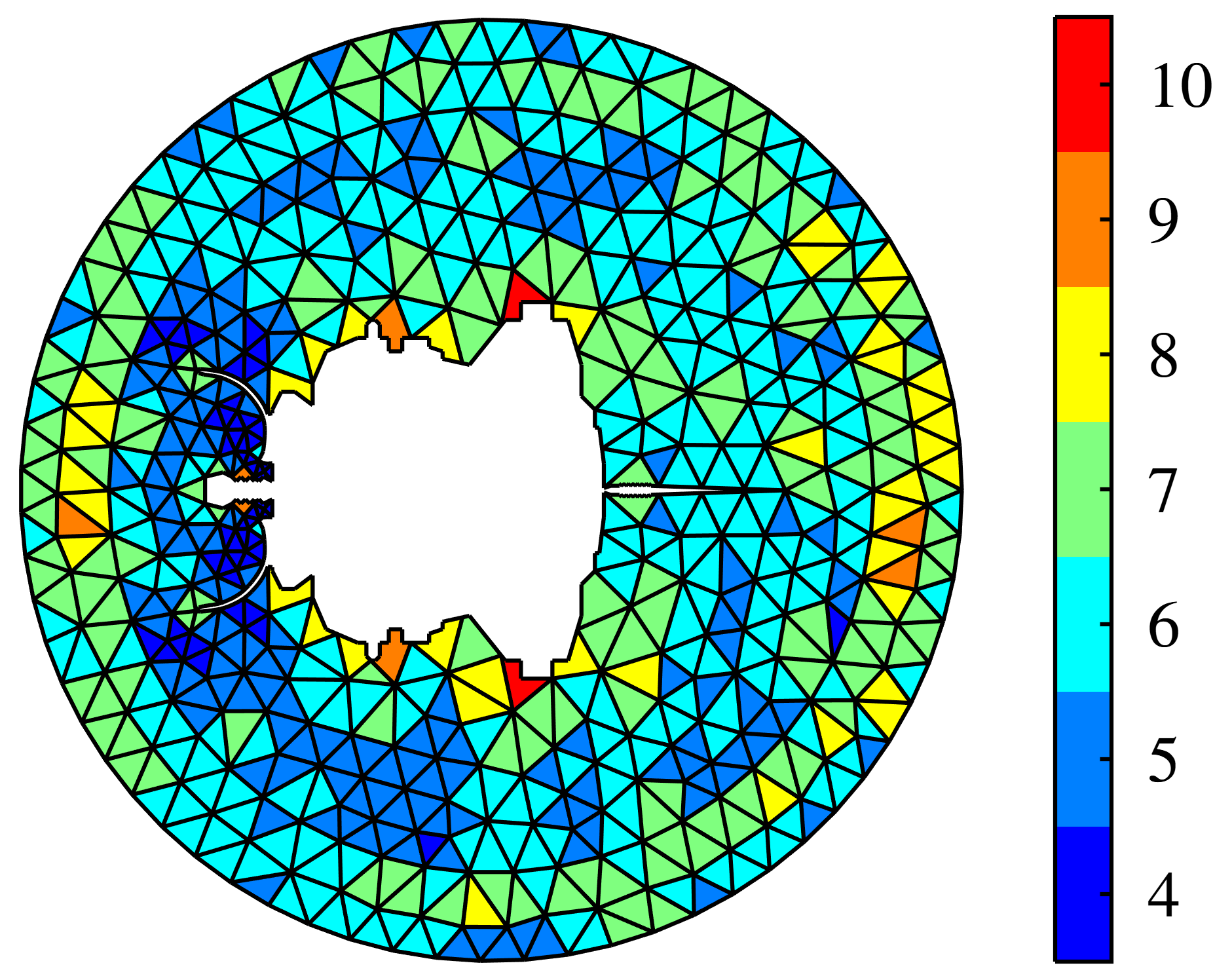}}
	\caption{Scattering by a sound-soft satellite profile - $p$-map during the three iterations of the degree-adaptive process.}
	\label{fig:pMapSatellite}
\end{figure}

The degree-adaptive process with HDG--NEFEM starts using $p=4$ in all elements. This simulation produces an RCS with relative error of 0.22 in the $\eltwo(-\pi,\pi)$ norm. To drive adaptivity, the error indicator~\eqref{eq:ErrInd} is computed and the degree of each element is thus updated according to~\eqref{eq:degUpdate}. After three iterations, the adaptive process converges to the tolerance $\varepsilon=10^{-4}$, corresponding to an RCS error of 8\% with respect to the reference solution.
It is worth noting that this accuracy is achieved using a mesh of 706 elements with a non-uniform polynomial degree distribution ranging from $p=4$ to $p=10$ for a total of 8,210 degrees of freedom, instead of the 409,362 required by the computation on the 135,092 elements of the reference mesh.
In each iteration, the degree is allowed to increase only by two with respect to the original value on each element. The maximum degree of approximation used in the final iteration is therefore $p=p_{\max}=10$. Figure~\ref{fig:pMapSatellite} reports the $p$-maps for each iteration of the HDG--NEFEM adaptive process.
The $p$-maps reveal that the adaptive procedure concentrates additional resources in a relatively small portion of the computational domain. This indicates that the complexity of the scattered field is highly localised and demonstrates the ability of the error estimator to identify regions where additional resolution is required while avoiding unnecessary enrichment elsewhere.

\begin{figure}[!tb]
	\centering
	\subfigure[Re($u$)]{\includegraphics[width=0.45\textwidth]{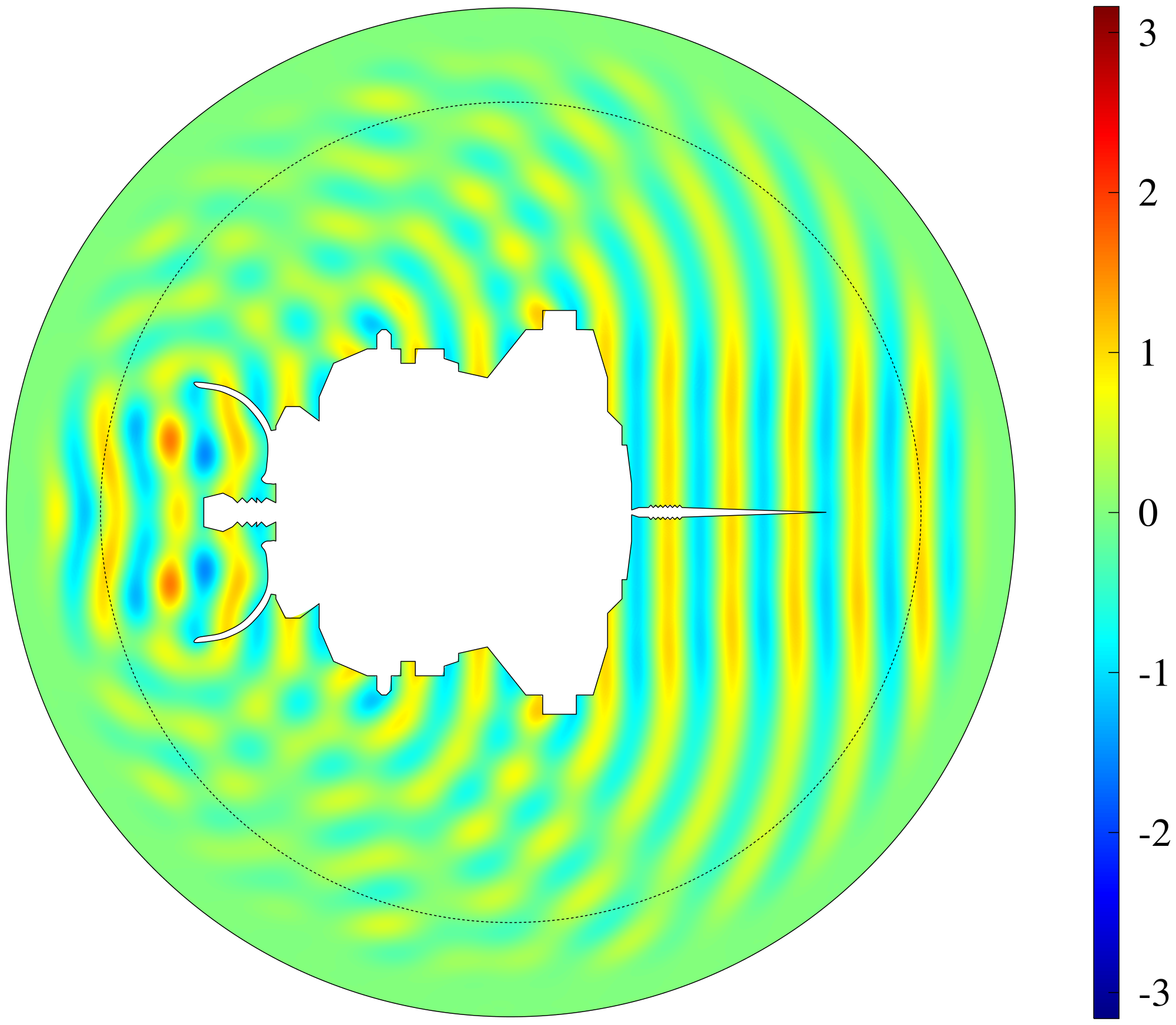}}
	\subfigure[Im($u$)]{\includegraphics[width=0.45\textwidth]{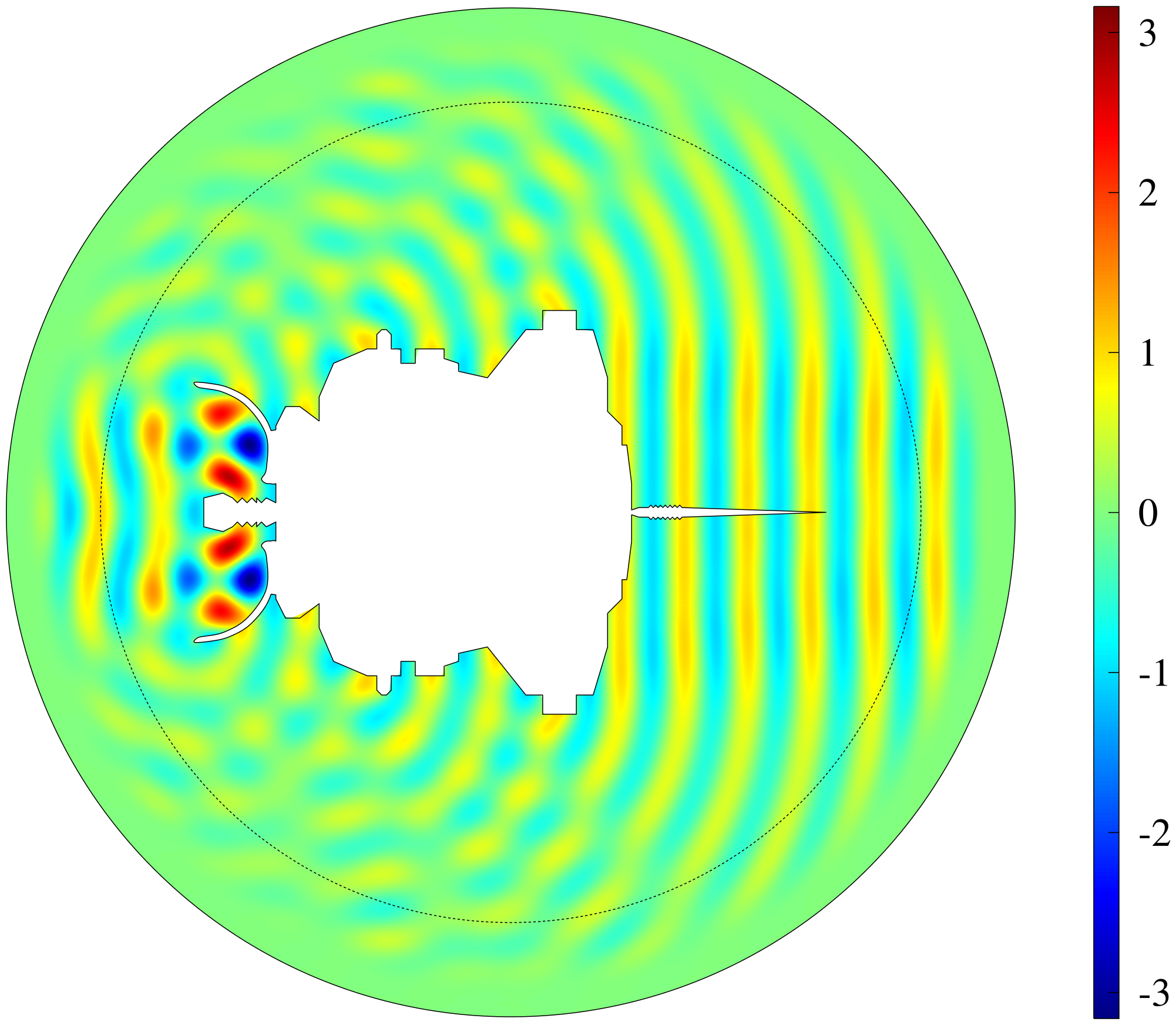}}
	\caption{Scattering by a sound-soft satellite profile - Real and imaginary parts of the scattered field using HDG--NEFEM in the last iteration of the adaptive process.}
	\label{fig:satellite_solution}
\end{figure}

The real and imaginary parts of the computed field at the final iteration are displayed in Figure~\ref{fig:satellite_solution}, showing the complex pattern of the scattered field.

\begin{figure}[!tb]
	\centering
	\includegraphics[width=0.8\textwidth]{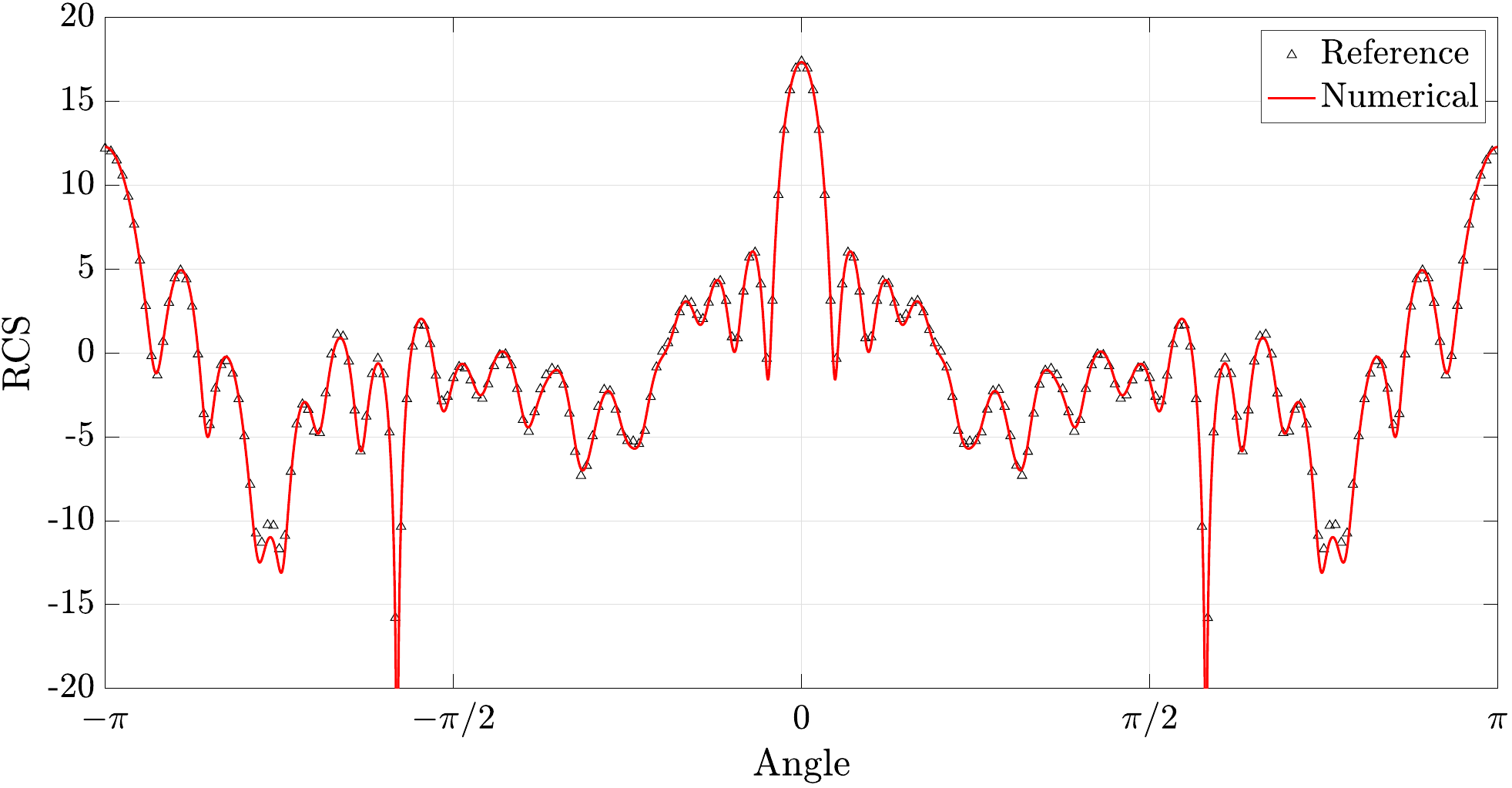}
	\caption{Scattering by a sound-soft satellite profile - RCS in the last iteration of the adaptive process of HDG--NEFEM.}
	\label{fig:satellite_RCS}
\end{figure}

Finally, the computed RCS is compared to the reference value in Figure~\ref{fig:satellite_RCS}.
The results show excellent agreement between the adaptive HDG--NEFEM solution and the reference RCS over the complete range of observation angles. 
This example highlights the suitability of HDG--NEFEM for large-scale scattering simulations involving complex CAD models and adaptive high-order approximations.
Using a very coarse mesh designed exclusively according to the physical regime under analysis, HDG--NEFEM represents the NURBS boundary exactly, while the degree-adaptive approximation achieves the resolution needed to accurately predict the far-field response.

%%%%%%%%%%%%%%%%%%%%%%%%%%%%%%%%%%%%%%%%%%%%%%%%%%%%%%%%%%%%%%%%%%%%%%%%%%
\section{Concluding remarks}\label{sc:conclusion}
%%%%%%%%%%%%%%%%%%%%%%%%%%%%%%%%%%%%%%%%%%%%%%%%%%%%%%%%%%%%%%%%%%%%%%%%%%

This work presented an HDG--NEFEM formulation for the simulation of two-dimensional electromagnetic scattering problems governed by the Helmholtz equation. Particular attention has been devoted to assessing the influence of the HDG stabilisation parameter and the parameters defining the PML. The numerical experiments demonstrate that the choice of the stabilisation has a significant impact on the accuracy of the RCS, even when the corresponding errors in the field variables remain small. For the examples considered, the best overall performance is obtained using a purely imaginary stabilisation parameter with $\tau/\kappa \approx 0.6i$. In contrast, the proposed formulation exhibits a comparatively low sensitivity to the PML parameters, providing accurate solutions over a wide range of values and simplifying the practical application of the method.

The comparison between isoparametric HDG and HDG--NEFEM shows that geometric approximation errors can play a role for both low- and high-order discretisations. For low-order approximations, the use of an approximate geometry can destroy the superconvergent behaviour of the HDG postprocessed solution. The results also demonstrate that geometric approximation can remain a limiting factor even when high-order polynomial approximations are used. In this regime, the benefits of increasing the approximation degree can only be fully realised when the geometry is represented exactly. By employing the CAD description, HDG--NEFEM preserves the superconvergent properties of the postprocessed variable for low-order approximations while simultaneously delivering improved accuracy in the RCS for high-order simulations. 

The benefits of the proposed HDG--NEFEM approach become particularly evident when dealing with complex CAD models. The last example demonstrates that HDG--NEFEM can operate on meshes whose complexity is largely independent of the underlying geometric description, allowing the discretisation to be driven by the characteristics of the solution rather than by the complexity of the CAD model. Combined with the superconvergence of the postprocessed field, this feature provides a local error estimator enabling an efficient degree-adaptive strategy: the HDG--NEFEM approximation is thus locally enriched only where the resolution of the physical fields is insufficient, while preserving the exact geometry and a fixed computational mesh throughout the adaptive process.

%%%%%%%%%%%%%%%%%%%%%%%%%%%%%%%%%%%%%%%%%%%%%%%%%%%%%%%%%%%%%%%%%%%%%%%%%%
\section*{Declarations}
%%%%%%%%%%%%%%%%%%%%%%%%%%%%%%%%%%%%%%%%%%%%%%%%%%%%%%%%%%%%%%%%%%%%%%%%%%
\begin{itemize}
\item Funding: Spanish Ministry of Science, Innovation, and Universities and Spanish State Research Agency MICIU/AEI/10.13039/501100011033 (Grant agreement No. PID2023-149979OB-I00 to MG); Generalitat de Catalunya (Grant agreement No. 2025-SGR-00796 to MG). 
\item Acknowledgements: MF was partially supported by a fellowship of IMTech, the Institute of Mathematics of UPC--BarcelonaTech; MG is Fellow of the Serra H\'unter Programme of the Generalitat de Catalunya. 
\item Data availability. The numerical data of the simulations of the RAE2822 and satellite are available in the Zenodo repository at \url{https://doi.org/10.5281/zenodo.25613251}.
\item Author contributions.
MF: Data curation, Formal analysis, Investigation, Methodology, Software, Validation, Visualization.
AF: Methodology, Software, Supervision.
MG: Conceptualization, Formal analysis, Funding acquisition, Methodology, Project administration, Resources, Supervision, Writing -- original draft.
RS: Conceptualization, Formal analysis, Funding acquisition, Methodology, Project administration, Resources, Supervision, Writing -- original draft.
\end{itemize}

%%%%%%%%%%%%%%%%%%%%%%%%%%%%%%%%%%%%%%%%%%%%%%%%%%%%%%%%%%%%%%%%%%%%%%%%%%
\bibliographystyle{unsrt}
\bibliography{HDG-NEFEM_Helmhotz}
%%%%%%%%%%%%%%%%%%%%%%%%%%%%%%%%%%%%%%%%%%%%%%%%%%%%%%%%%%%%%%%%%%%%%%%%%%

\end{document}